\documentclass[aps,prx,reprint,amssymb,superscriptaddress,longbibliography,noeprint,nobalancelastpage]{revtex4-2}

\usepackage{graphicx}
\usepackage{amsmath}
\usepackage{braket}
\usepackage[colorlinks,linkcolor=black,citecolor=black,urlcolor=black,filecolor=black]{hyperref}
\usepackage{pifont}

\usepackage[export]{adjustbox}
\usepackage{xcolor}
\usepackage{tabularx}
\definecolor{checkcolor}{RGB}{0,90,170}    
\definecolor{addcolor}{RGB}{200,30,30}     
\definecolor{tbdcolor}{RGB}{230,120,0}

\newif\ifsmnotes \smnotestrue
\definecolor{bobcolor}{RGB}{0,140,60}

\definecolor{plancolor}{RGB}{0,128,128}

\makeatletter

\def\section{\@startsection{section}{1}{\z@}%
  {14pt \@plus 4pt \@minus 2pt}{7pt}%
  {\normalfont\small\bfseries\centering}}
\def\subsection{\@startsection{subsection}{2}{\z@}%
  {10pt \@plus 3pt \@minus 2pt}{5pt}%
  {\normalfont\small\bfseries\centering}}
\def\subsubsection{\@startsection{subsubsection}{3}{\z@}%
  {8pt \@plus 2pt \@minus 1pt}{4pt}%
  {\normalfont\small\itshape\centering}}

\def\@hangfrom@appendix#1#2#3{%
  #1%
  \@if@empty{#2}{\MakeTextUppercase{#3}}{%
    \MakeTextUppercase{#2}\@if@empty{#3}{}{:\ \MakeTextUppercase{#3}}}}
\makeatother

\begin{document}
\raggedbottom

\title{A Continuously Reloaded Alkali–Alkaline-Earth Atom Array}

\author{Yi J. Zhu}
\affiliation{Quantum Science and Engineering, Harvard Griffin Graduate School of Arts and Sciences, Harvard University, Cambridge, Massachusetts 02138, USA}

\author{Haley M. Nguyen}
\affiliation{Quantum Science and Engineering, Harvard Griffin Graduate School of Arts and Sciences, Harvard University, Cambridge, Massachusetts 02138, USA}

\author{Bob Bao}
\affiliation{Quantum Science and Engineering, Harvard Griffin Graduate School of Arts and Sciences, Harvard University, Cambridge, Massachusetts 02138, USA}

\author{Charles Etienne Staub}
\affiliation{John A. Paulson School of Engineering and Applied Sciences, Harvard University, Cambridge, Massachusetts 02138, USA}

\author{Giulia Semeghini}
\email{semeghini@g.harvard.edu}
\affiliation{John A. Paulson School of Engineering and Applied Sciences, Harvard University, Cambridge, Massachusetts 02138, USA}

\begin{abstract}
Emerging applications of neutral-atom arrays require continuous operation and atoms serving distinct roles, such as data and ancilla qubits.
We realize a continuously reloaded $^{171}$Yb--$^{87}$Rb array, combining atoms well suited to each role, where Rb replenishment and imaging preserve Yb nuclear-spin coherence without shielding or shelving.
Both species are delivered from a separate chamber at tunable relative rates.
Electromagnetically induced transparency enables Rb cooling and imaging at a shared, static 18.7-G field.
The Yb coherence time is $T_2 = 15.7(11)$~s with Rb loading and imaging, but 18-fold shorter with scattered Yb magneto-optical trap light, motivating metastable qubit encoding.
This work lays the foundation for quantum architectures combining long-lived coherence with repeated measurement and feedback, from quantum error correction to quantum-computing-enhanced clocks.
\end{abstract}
 
\maketitle 

\section{Introduction}

\begin{figure*}[t]
\centering
\includegraphics[width=0.95\textwidth]{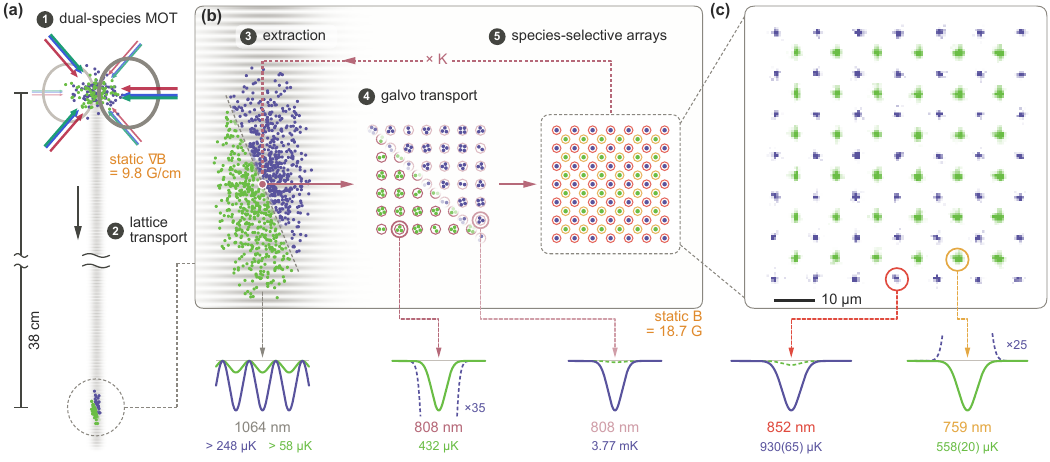}
\caption{\textbf{Architecture for continuous reloading of a Yb--Rb atom array.} Numbers indicate the main steps of the sequence. (a) Yb (green) and Rb (purple) atoms are collected in a dual-species 3D MOT, formed by beams at 399~nm and 556~nm for Yb and at 780~nm for Rb. A 1064-nm optical lattice transports atoms over 38~cm into the glass cell. (b)~Objective field of view (FOV), not to scale. Atoms arrive at the edge of the FOV, one species at a time, where an 808-nm extraction array captures several atoms per tweezer. A galvo mirror translates the loaded array across the FOV, where the atoms are transferred into species-selective arrays at 759~nm (Yb) and 852~nm (Rb). We perform $K$ extractions per transported cloud. Bottom: trap potentials at each stage for the trapped species (solid lines) and the other species (dashed lines). Yb requires more power per extraction tweezer (dark shading) than Rb (light shading). Depths are calculated for the lattice and the 808-nm array, and measured for the species-selective arrays. (c) Average fluorescence image of Yb and Rb in the interleaved species-selective arrays.}
\label{fig:architecture}
\end{figure*}

Many quantum protocols rely on two registers of atoms with distinct roles: a primary register that stores quantum information and an auxiliary register that is repeatedly measured and reset. Auxiliary atoms serve as ancillas for quantum error correction~\cite{Shor1995,Steane1996}, as probes and resettable reservoirs for quantum simulation~\cite{Verstraete2009,Weimer2010,Tsai2026GateReadout}, and as readout qubits for optical clocks~\cite{Schmidt2005,Finkelstein2024TweezerClocks}. Sustained operation of these protocols requires not only replenishing atoms lost during measurement and gates, but also doing so in parallel with coherent operations on the primary register.

In single-species atom arrays, the light used to load, cool, and image auxiliary atoms is nearly resonant with transitions in the primary qubits. Protecting these qubits through spatial separation, light shifts, or shelving in decoupled states has enabled mid-circuit measurement~\cite{Bluvstein2024LogicalProcessor,Lis2023,Norcia2023,Graham2023,Huie2023,Ma2023} and, more recently, coherence-preserving reloading~\cite{chiu2025continuous,Muniz2025AncillaReuse,li2025fastcontinuouscoherentatom}. However, these approaches impose additional operations or constraints on the qubit encoding and restrict the extent to which the two registers can operate independently.

An alternative is to encode the two registers in different atomic species. Their distinct optical spectra enable independent optical control~\cite{Singh2022}, while Rydberg interactions provide a mechanism for coupling the registers~\cite{Beterov2015,Anand2024}. This approach has been explored in dual-isotope arrays~\cite{zeng2017,nakamura2024} and in arrays of two alkali species, enabling spectator-qubit error correction, interspecies gates, and syndrome measurements~\cite{Singh2023,Anand2024,SaffmanRbCsDualSpeciesGates,Wang2026DualSpeciesStabilizerReadout}. Continuous reloading of one species while preserving the other has also been demonstrated in Rb--Cs arrays~\cite{Singh2022,Singh2023}. In these experiments, however, atoms are loaded directly in the science region, constraining the timing of qubit operations and tying their magnetic-field requirements to those of atom loading.

Pairing an alkali with an alkaline-earth-like atom~\cite{weber2026} offers an additional advantage: the properties of each species can be matched to the role of its register. The long-lived nuclear-spin qubit~\cite{Jenkins2022,ma2022universal} and optical clock transition~\cite{Ludlow2015} of $^{171}$Yb make it particularly attractive for the primary register. Auxiliary qubits, by contrast, hold quantum information only briefly and benefit instead from fast preparation and readout. The large polarizability of $^{87}$Rb at convenient near-infrared wavelengths and its well-established techniques for rapid loading, cooling, and readout make it a natural choice for this role~\cite{Pause2024Supercharged,chiu2025continuous,Zeng2026FNDR}. Importantly, the most frequently repeated optical operations---preparation, readout, and replenishment of the auxiliary register---require no protection of the Yb ground-state qubits from near-resonant light.

Here we realize a continuously reloaded alkali--alkaline-earth atom array of $^{87}$Rb and $^{171}$Yb. We combine the spectral isolation of the two species with spatial separation of atom collection and qubit operations, transporting both species from a separate chamber using a common optical lattice. All magnetic fields remain static throughout the sequence, enabled in particular by a regime of Rb cooling and imaging via electromagnetically induced transparency on $\Delta m_F=2$ $\Lambda$ systems at 18.7~G~\cite{Chow2024EIT,Qiu2025EIT}. An interleaved reloading schedule delivers atoms of both species at rates that can be tailored to the requirements of a given protocol. Under dynamical decoupling, Yb nuclear-spin qubits retain a coherence time of 15.7(11)~s in the presence of the Rb MOT and imaging light, indistinguishable from 15.7(9)~s in the dark. We also observe no degradation of coherence during the full Rb reloading sequence, without synchronizing the dynamical decoupling to the reloading cycle. In contrast, light scattered by the Yb MOT reduces the coherence time 18-fold, calling for additional intra-species protection if coherent reloading of the primary register is required~\cite{Lis2023,li2025fastcontinuouscoherentatom}.

\section{Interleaved reloading of a Yb-Rb array}
\label{sec:reloading}

Our architecture combines spatial separation of atom collection and qubit operations with species-selective optical control, while sharing hardware and maintaining common operating conditions for the two species wherever possible (Fig.~\ref{fig:architecture}). Atoms collected in a dual-species three-dimensional magneto-optical trap (3D MOT) are carried by a running-wave optical lattice into a separate glass cell. There, a single array of 808-nm tweezers extracts atoms from the lattice, and a galvanometer mirror (galvo) translates them across the field of view (FOV) into species-selective arrays, where they are cooled, imaged, and used as qubits.

\begin{figure*}[t]
\centering
\includegraphics[width=0.9\textwidth]{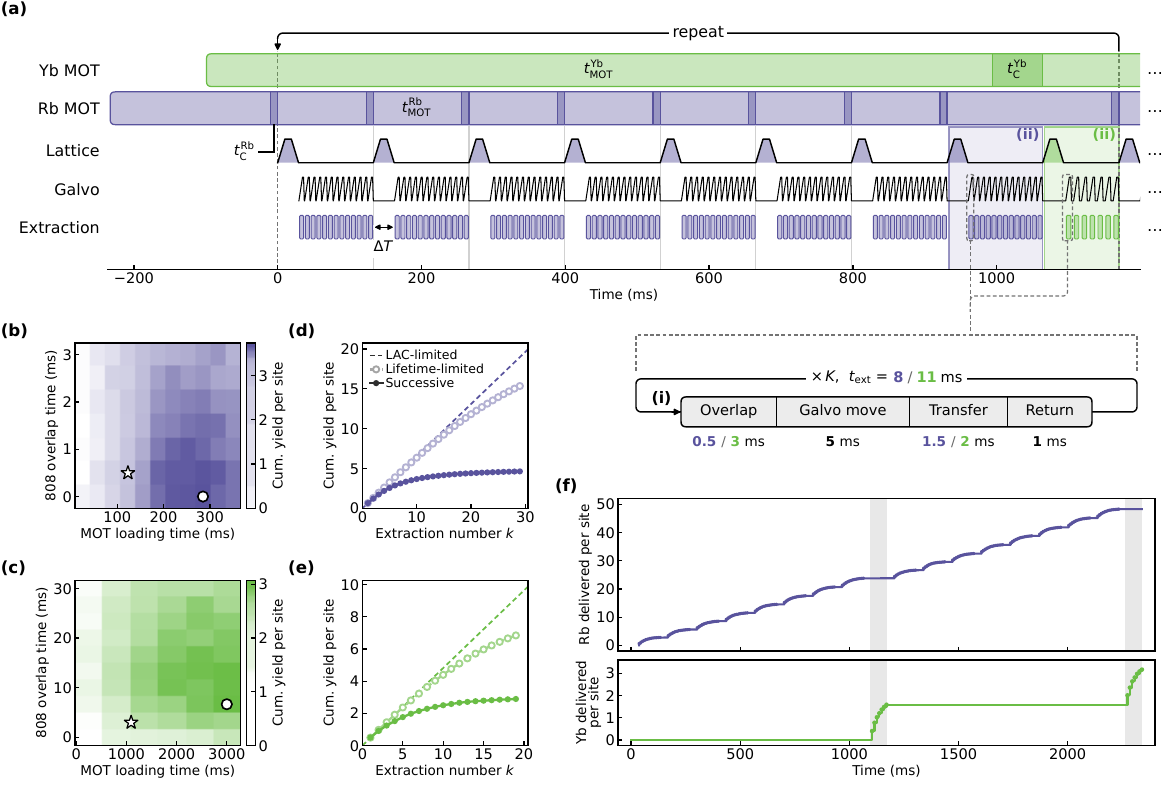}
\caption{\textbf{Repeated reloading of the dual-species array.} (a)~Interleaved schedule for atom delivery, with two nested cycles: (i)~single extraction (inset, with durations for Rb/Yb) and (ii)~delivery of a new cloud (shaded blocks). $K_\mathrm{Rb}=13$ extractions from each Rb cloud are followed by a gap $\Delta T$ during transport from the MOT. The Yb MOT loads in the background, and a Yb cloud is inserted after $M=8$ Rb clouds and extracted $K_\mathrm{Yb}=7$ times. Each repeating unit lasts $T=1.17$~s. $t_\mathrm{MOT}$ and $t_\mathrm{C}$: MOT loading and compression times. (b,c)~Cumulative yield of Rb (b) and Yb (c) after 15 extractions. Stars: parameters used in the schedule (Table~\ref{tab:sm_schedule}); circles: maximum cumulative yield. (d,e)~Cumulative yield of Rb (d) and Yb (e) over successive extractions, and lifetime-limited reference (with 200~ms (2.5~s) Rb (Yb) MOT loading and 1~$\mu$s (13~ms) Rb (Yb) overlap time). Dashed lines: linear extrapolation of the initial slope of the lifetime-limited reference, corresponding to the LAC-limited yield. (f)~Number of atoms delivered per extraction site over two repeating units of the schedule. Gray bands: Yb extraction windows.}
\label{fig:reloading}
\end{figure*}

\subsection{MOT, lattice transport and species-selective arrays}
\label{sec:mot}

The two MOTs operate simultaneously in a common static field gradient. For Yb, we use a bichromatic MOT on the broad 399-nm and narrow 556-nm transitions~\cite{Kawasaki2015}, which, unlike single-color Yb MOTs, operates at gradients compatible with Rb. We load one species at a time into a vertical 1064-nm lattice by compressing its MOT without changing the gradient. A frequency difference between the two lattice beams then moves the interference pattern of the lattice~\cite{Klostermann2022}, and carries the atoms into the glass cell in $\Delta T=29$~ms.

The lattice brings the cloud to rest at one edge of the FOV, where we switch on a two-dimensional array of 808-nm tweezers (Fig.~\ref{fig:architecture}b), generated by crossed acousto-optic deflectors (AODs). Because the two species are transported one at a time, each lattice cloud contains a single species, and the same array extracts Yb and Rb in turn (Sec.~\ref{sec:schedule}). Light at 808~nm traps both species, but the polarizability of Yb is 35 times lower than that of Rb at this wavelength, and the available power limits the extraction array to $6\times6$ sites for Yb, compared with $7\times21$ for Rb. Without cooling light, each tweezer captures several atoms during this overlap. The galvo mirror then carries the loaded array to the opposite edge of the FOV, where the atoms are transferred into separate tweezer arrays generated by spatial light modulators (SLMs): 759-nm tweezers for Yb, near the magic wavelength of the $^1S_0$--$^3P_0$ clock transition, and 852-nm tweezers for Rb. Each SLM array has the same number of sites as the respective extraction array, and both SLM arrays are species-selective: 759-nm light repels Rb, whereas 852-nm light traps Rb strongly and Yb only weakly (Fig.~\ref{fig:architecture}b). After the transfer, the galvo returns the empty array to the lattice for the next extraction. Overlap, move, transfer, and return form one extraction cycle (Fig.~\ref{fig:reloading}a, inset). Light-assisted collisions (LAC) in the species-selective arrays finally reduce each tweezer to at most one atom (Sec.~\ref{sec:imaging}).

\subsection{Repeated extraction from a single cloud}
\label{sec:single-cloud}

Reloading proceeds in two nested cycles: (i)~the extraction array draws atoms repeatedly from the same lattice cloud, and (ii)~a new cloud is brought in from the MOT when needed (Fig. \ref{fig:reloading}a). We quantify each extraction by its yield: the number of atoms per 808-nm tweezer, or extraction site, that remain in the species-selective arrays after LAC. We normalize yields and rates by the number of extraction sites, which can be scaled independently of the rest of the apparatus. Because the species-selective arrays cannot hold all the atoms extracted from a cloud, we measure each extraction in a separate run and discard atoms from earlier extractions.

Figures~\ref{fig:reloading}b,c show the cumulative yield of the first 15 extractions from a cloud, as a function of the MOT loading time (which sets the atom density in the lattice) and the overlap time. 
For Rb, the yield peaks at MOT loading times of a few hundred milliseconds and does not increase with the overlap time, consistent with stochastic loading, where the tweezers capture the atoms within their volume when switched on~\cite{chiu2025continuous}.
For Yb, whose MOT loads 40 times more slowly (Fig.~\ref{fig:mot-loading}), the yield keeps increasing for MOT loading times beyond 1~s and for overlap times up to about 10~ms, indicating that an additional loading mechanism contributes during the overlap~\cite{SM}.

Over successive extractions (Fig.~\ref{fig:reloading}d,e), the cumulative yield follows the limit set by LAC (dashed lines) only for the first few extractions, after which the yield per extraction decreases. To separate the effect of earlier extractions from that of the finite lattice lifetime (210~ms for Yb and 65~ms for Rb), we compare the measured yield with a reference obtained by summing single extractions from fresh clouds, each held in the lattice until the time of the corresponding extraction (open circles). For both species, the yields fall well below this reference, which we attribute to a local depletion of the lattice cloud by earlier extractions.

\subsection{Interleaved schedule and delivery rates}
\label{sec:schedule}

To accommodate the different loading and extraction timescales of Yb and Rb, we transport one species at a time and deliver $M$ Rb clouds between successive Yb clouds while the Yb MOT loads in the background (Fig.~\ref{fig:reloading}a). Because the gradient is static and the two MOTs have little effect on each other (Fig.~\ref{fig:mot-loading}), each MOT begins reloading as soon as the previous cloud leaves the chamber.

We choose the MOT loading and overlap times to maximize the delivery rate, the cumulative yield divided by the time between successive clouds (Fig.~\ref{fig:sm_supply}), rather than the yield per cloud. We prioritize Rb, which forms the auxiliary register and must be replenished more often. We set the number of extractions per Rb cloud such that transport and extraction take as long as loading and compressing the next MOT, so that the extraction array is idle only during transport.

\begin{figure*}[ht]
\centering
\includegraphics[width=0.85\textwidth]{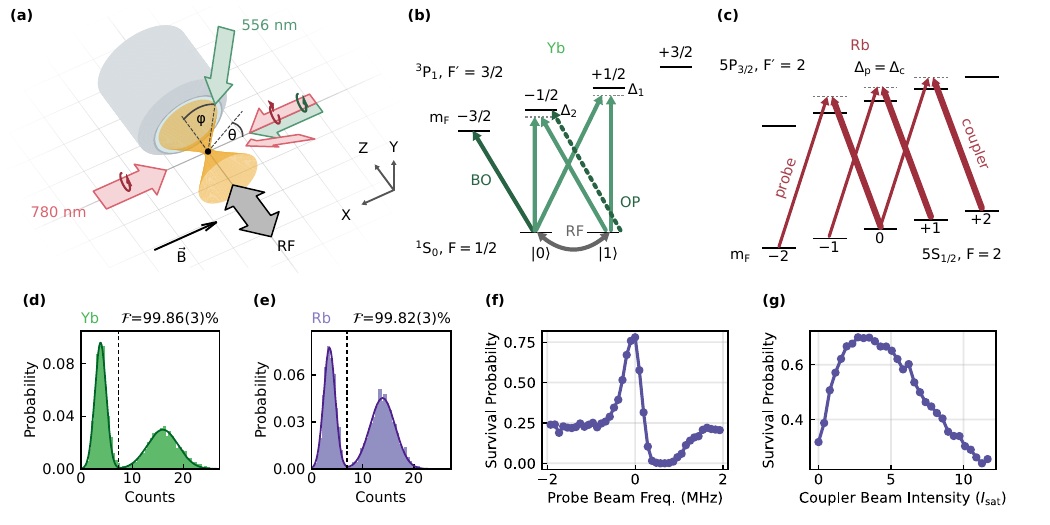}
\caption{\textbf{Cooling and imaging of Yb and Rb at 18.7~G.} (a)~Beam geometry. The bias field $\vec{B}$ along $-x$ sets the quantization axis. Beams at a compound angle are specified by their polar and azimuthal angles $\varphi$ and $\theta$. For Rb, the EIT coupler and a repump propagate along $+x$, a second repump along $-x$, and the EIT probe at $(\varphi,\theta)=(130^\circ,45^\circ)$. For Yb, the two-tone cooling and imaging beam propagates at $(\varphi,\theta)=(50^\circ,45^\circ)$, and a beam along $-x$ provides optical pumping (OP) and blowout (BO). An RF field along $z$ drives the Yb qubit. (b)~Yb level scheme. Two tones, detuned by $\Delta_1$ and $\Delta_2$ from the transitions to the $m_F'=\pm1/2$ sublevels of $^3P_1$, $F'=3/2$, provide cooling, light-assisted collisions, and imaging; OP, BO, and the RF field initialize, read out, and drive the nuclear-spin qubit. (c)~Rb level scheme. The $\sigma^-$ coupler and the $\sigma^+$ component of the probe, with equal single-photon detunings $\Delta_c=\Delta_p$, form $\Lambda$ systems between $F=2$ sublevels.  (d,e)~Fluorescence histograms of Yb (d) and Rb (e), with their respective discrimination thresholds (dashed lines). (f,g)~Rb survival after a fixed 13~$\mu$s drop and recapture following EIT cooling, as a function of the probe frequency (relative to the survival maximum, which we identify with the two-photon resonance) (f), and of the coupler intensity (g).}
\label{fig:imaging}
\end{figure*}

The number $M$ of Rb clouds per Yb cloud sets the Yb MOT loading time and thus the ratio of the two delivery rates. With $M=8$ and a short Yb overlap time, both of which favor Rb, we obtain delivery rates of 20.5 Rb and 1.4 Yb atoms per extraction site per second (Fig.~\ref{fig:reloading}f), or 3,000 Rb and 50 Yb atoms per second with the present extraction arrays. 
We estimate that varying $M$ from 2 to 20 allows the ratio of the delivery rates per extraction site to be tuned from about 7 to 30.

\section{Cooling and imaging at a common bias field}
\label{sec:imaging}

In the species-selective arrays, both species are cooled, reduced to at most one atom per site by LAC, and imaged at a common static bias field of 18.7~G, which sets the quantization axis (Fig.~\ref{fig:imaging}a). We choose this field for Yb cooling and imaging in the 759-nm tweezers, where the large $^3P_1$ Zeeman splitting suppresses mixing between sublevels by the tweezer light and facilitates near-magic trapping for the imaging transition~\cite{Huie2023,Lis2023,Song2026YbImaging}. However, this field is substantially larger than those typically used for polarization-gradient cooling of Rb~\cite{Bluvstein2025,chiu2025continuous}. To cool Rb at this field, we use electromagnetically induced transparency (EIT) cooling~\cite{Chow2024EIT,Qiu2025EIT}.

For Yb, the bias field splits the $^3P_1$, $F'=3/2$ Zeeman sublevels by 26~MHz, far more than both the $2\pi\times182$-kHz linewidth and the tweezer light shift after we set the tweezer polarization close to the magic condition for the $|m_F'|=1/2$ sublevels (Fig.~\ref{fig:imaging}b).
A single beam from the side of the imaging objective, with two tones that address the transitions to both sublevels (Fig.~\ref{fig:imaging}a)~\cite{li2025fastcontinuouscoherentatom,Song2026YbImaging}, provides cooling and imaging. After 20~ms of molasses cooling, which also induces LAC, 50\% of the sites hold a single atom, at a temperature of 23.6(23)~$\mu$K in tweezers with a depth of 558(20)~$\mu$K. For imaging, we use a 20-ms exposure, which discriminates occupied from empty sites with 99.86(3)\% fidelity and a survival probability of 99.45(1)\% (Fig.~\ref{fig:imaging}d).

For Rb, EIT cooling in tweezers has been demonstrated at fields of up to about 14~G, on $\Delta m_F=1$ $\Lambda$ systems~\cite{Chow2024EIT,Qiu2025EIT}. Here, we find a regime where, using $\Delta m_F=2$ $\Lambda$ systems at 18.7~G, EIT cooling alone cools atoms directly from about 80~$\mu$K, well outside the Lamb--Dicke regime, without a preceding polarization-gradient cooling stage. A $\sigma^-$-polarized coupler beam along the bias field and the $\sigma^+$ component of a weaker probe beam from the side of the tweezer objective (Fig.~\ref{fig:imaging}a) form these $\Lambda$ systems between $F=2$ ground-state sublevels, via the $5P_{3/2}$, $F'=2$ manifold (Fig.~\ref{fig:imaging}c). Both beams are blue-detuned by the same single-photon detuning, and their frequency difference of 26~MHz, twice the Zeeman splitting of adjacent sublevels, sets the two-photon resonance. Within 10~ms, the cooling light induces LAC that leave 56\% of the sites singly occupied, slightly above the 50\% expected for pairwise loss, as observed with blue-detuned light~\cite{Grunzweig2010,Brown2019,Qiu2025EIT}. For single atoms, EIT cooling saturates at a temperature of 13.9(12)~$\mu$K, measured after adiabatically lowering the tweezer depth from 930 to 310~$\mu$K~\cite{SM}.

EIT cooling relies on pumping into a dark state which suppresses carrier scattering, while a light-shifted bright resonance enhances absorption on the red motional sideband, removing motional quanta~\cite{Morigi2000EIT}. Using the survival after drop and recapture as a proxy for temperature, we optimize the coupler intensity (Fig.~\ref{fig:imaging}g). Scanning the probe frequency at this intensity, we observe an asymmetric cooling resonance consistent with the Fano absorption profile characteristic of EIT cooling (Fig.~\ref{fig:imaging}f)~\cite{Morigi2000EIT,Chow2024EIT}.

During EIT cooling, we expect population to accumulate in the dark state, limiting the fluorescence available for imaging. We nevertheless observe sustained scattering, which we attribute to additional polarization components of the probe beam that transfer population out of the dark state. With these EIT parameters~\cite{SM}, a 20-ms fluorescence exposure distinguishes occupied from empty sites with a fidelity of 99.82(3)\% and an atom survival probability of 99.97(1)\% (Fig.~\ref{fig:imaging}e).

\section{Yb qubit coherence during reloading}
\label{sec:coherence}

For continuous operation, reloading must leave the qubits already stored in the array unaffected. We test this requirement on the Yb nuclear-spin qubits, which form the primary register.

\begin{figure}[t]
\centering
\includegraphics[width=\columnwidth]{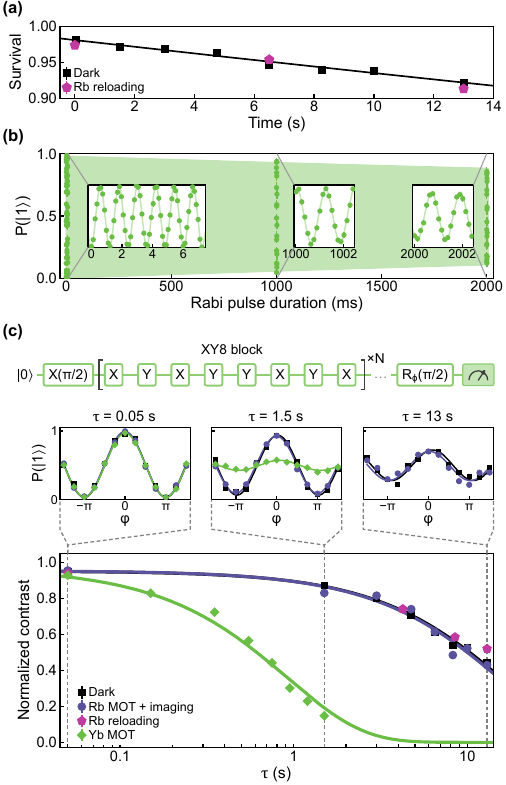}
\caption{\textbf{Yb qubit coherence during reloading.} (a)~Survival of Yb atoms as a function of time, in the dark and during Rb reloading. The line is an exponential fit to the data, with a lifetime of 210(16)~s. (b)~Rabi oscillations of the Yb nuclear-spin qubit, normalized by the survival probability. The fitted $1/e$ decay time is 8.3(8)~s. (c)~Ramsey contrast with XY8 dynamical decoupling as a function of the free-evolution time $\tau$, in the dark, with the Rb MOT and the Rb cooling/imaging light on, during Rb reloading, and with the Yb MOT on, normalized by the survival probability in (a). Insets show the pulse sequence and Ramsey fringes at three values of $\tau$. Lines are exponential fits, with $T_2=15.7(9)$~s in the dark, 15.7(11)~s with the Rb MOT and light on, and 0.886(15)~s with the Yb MOT on.}
\label{fig:coherence}
\end{figure}

We encode the Yb qubit in the nuclear-spin states $|0\rangle\equiv|m_F=-1/2\rangle$ and $|1\rangle\equiv|m_F=+1/2\rangle$ of the $^1S_0$ ground state, which are split by 14.06~kHz. We initialize and read out the qubit using optical pumping and spin-selective blowout, achieving a combined fidelity of 97.1(3)\% (Fig.~\ref{fig:imaging}b)~\cite{SM}. An RF magnetic field drives Rabi oscillations of the qubit with a Rabi frequency of $2\pi\times0.83$~kHz (Fig.~\ref{fig:coherence}b).

We characterize the coherence with a Ramsey sequence that contains repeated XY8 dynamical-decoupling cycles (Fig.~\ref{fig:coherence}c). We normalize the contrast by the atom survival, which decays with a lifetime of 210(16)~s (Fig.~\ref{fig:coherence}a). Without any reloading operation, we measure $T_2=15.7(9)$~s.

We test the effect of Rb reloading by keeping the Rb MOT, the transport lattice, and the Rb cooling and imaging light in the glass cell on throughout the free evolution. For the longest free-evolution time of 13~s, 
the accumulated exposure to Rb imaging light is equivalent to 650 imaging pulses of 20~ms each and about 108 Rb MOT loading cycles, a stronger exposure than in the schedule of Sec.~\ref{sec:schedule}. The coherence time in this case is $T_2=15.7(11)$~s, indistinguishable from the reference in the dark (Fig.~\ref{fig:coherence}c). 
To test the effect of the remaining reloading steps---motion of the extraction array and loading of nearby Rb tweezers---we run the full Rb reloading sequence during Yb free evolution.
The reloading and dynamical-decoupling sequences are not synchronized.
At the four free-evolution times measured, the contrast agrees with the reference (Fig.~\ref{fig:coherence}c), and the atom survival is also unchanged (Fig.~\ref{fig:coherence}a).

For comparison, we repeat the Ramsey measurement with the bichromatic Yb MOT running continuously. The coherence time then falls to 0.886(15)~s, which is 18 times shorter than the reference. We attribute this decoherence mainly to 399-nm photons scattered by the atoms in the Yb MOT with direct line-of-sight to the glass cell. At the glass-cell bias field, the narrow 556-nm transitions are shifted by about 70 linewidths, which suppresses the absorption of scattered 556-nm photons, whereas the broad 399-nm transition remains near-resonant. This comparison shows that spectral isolation, rather than the geometry of the apparatus, protects the Yb qubits from Rb reloading. Yb reloading, which requires continuously operating the Yb MOT, therefore calls for a different way of protecting the Yb qubits. One approach is to encode the qubit in the metastable $^3P_0$ clock state, which is decoupled from both MOT transitions, as recently demonstrated in single-species Yb arrays~\cite{li2025fastcontinuouscoherentatom}.

\section{Discussion and outlook}
\label{sec:outlook}

Our choice of Rb as a fast-loading auxiliary species and Yb as a long-lived primary qubit is particularly advantageous when auxiliary atoms require more frequent replenishment than primary atoms.
As an example, we estimate the atom replacement rates required for a surface code, using demonstrated atom-loss rates and circuit timescales~\cite{SM}.
Ancillas require replenishment a few times more often than data qubits if most ancillas survive readout, and a few hundred times more often if readout is fully destructive.
With our present delivery rates of 20.5 Rb and 1.4 Yb atoms per extraction site per second, we estimate that science arrays comparable in size to the extraction arrays can be sustained on average with both loss-resolving readout~\cite{Bluvstein2025,Muniz2025AncillaReuse} and state-selective blowout with feedforward~\cite{Bluvstein2024LogicalProcessor,SaffmanRbCsDualSpeciesGates}.
Fully destructive readout, which can be advantageous for fast syndrome extraction, would require about an order-of-magnitude increase in Rb delivery for the same array sizes.
We can increase delivery rates by reducing the galvo transport time, which is currently limited by technical constraints~\cite{li2025fastcontinuouscoherentatom}. Furthermore, separate extraction arrays optimized for each species would allow more Yb extraction sites and enable parallel extraction of both species.

The asymmetry between the two registers extends to measures needed to preserve qubit coherence.
The intrinsic spectral isolation of the two species eliminates the need to shield, shelve, or move the Yb data qubits throughout repeated cycles of Rb preparation, readout, and replenishment.
Techniques developed for single-species arrays~\cite{chiu2025continuous} are still required to preserve the coherence of Rb ancillas during reloading, but only while they carry quantum information.
If coherent reloading of the primary register is required, we plan to encode the Yb qubit in the metastable clock state~\cite{li2025fastcontinuouscoherentatom}.

The next step is to coherently couple the two registers via Rydberg interactions.
An attractive feature of heterogeneous atomic arrays is the possibility of engineering the relative strengths of inter- and intraspecies interactions.
Strong interspecies interactions combined with weak interactions between data qubits are particularly desirable for multiqubit gates in which a single ancilla couples simultaneously to several data qubits~\cite{Saffman2009,Petrosyan2024DualSpecies}.
Such gates have recently been demonstrated with two alkali species~\cite{SaffmanRbCsDualSpeciesGates,Wang2026DualSpeciesStabilizerReadout}. The rich Rydberg spectrum of Yb~\cite{Peper2025} offers opportunities to realize regimes with stronger interaction asymmetries through F\"orster resonances~\cite{Beterov2015}, thus enabling higher-fidelity multiqubit gates.
Together with the ability to measure and replenish ancillas without disturbing the data qubits, multiqubit gates offer a route to lower overhead syndrome extraction~\cite{Pecorari2025LowDepth,Locher2026MultiqubitQEC}, particularly for quantum low-density-parity-check codes with high-weight stabilizers~\cite{Breuckmann2021}.
For quantum simulation, the same tunability of Rydberg interactions broadens the classes of accessible Hamiltonians~\cite{Warman2025}, while the auxiliary register enables nondestructive measurement of observables~\cite{Tsai2026GateReadout} or engineered dissipation through a continuously replenished reservoir~\cite{Verstraete2009,Weimer2010}.

Optical clocks are a particularly natural application of the alkali--alkaline-earth combination.
Spectral separation enables Rb ancillas to be prepared and read out during the Yb clock interrogation.
Interspecies gates can map information about the Yb clock state onto the ancillas~\cite{Schmidt2005,Rosenband2008,Finkelstein2024TweezerClocks}, enabling real-time feedback on the clock laser~\cite{Borregaard2013,Shaw2024MultiEnsemble} and reduced dead time~\cite{Schioppo2017}.
Beyond readout, our platform could enable ancilla-assisted detection and correction of errors~\cite{Kessler2014QECMetrology,Arrad2014QECSensing} on entangled states of Yb~\cite{Finkelstein2024TweezerClocks,Cao2024CatClock}, opening the door to optical clocks enhanced by quantum computation~\cite{Kaubruegger2021VariationalClocks,Allen2025QCSensing}.
More broadly, by combining the complementary properties of Yb and Rb with independent reloading and coherent interspecies interactions, this platform will enable continuously operated quantum architectures that support long-lived coherence alongside repeated measurement, feedback, and control.

\section*{Acknowledgments}
We gratefully acknowledge Tzu-Ken Shen, Fang Fang, Marcin Kalinowski, Nicholas Lyu, Pavel Stroganov, and James MacArthur, for contributing to the construction of the experimental apparatus and control system. We thank Yicheng Bao, Elias Trapp, Luke Stewart, Jinen Guo, Alexandra Geim, Simon Evered, Sepehr Ebadi, Dewei Gong, Youqi Gang, Lev Kendrick, Lysander Christakis, Tout Wang, Joanna Lis, Adam Kaufman, Jeff Thompson and Jacob Covey, for helpful discussions, and Jakob Prettenthaler and Harry Levine, for their careful reading and feedback on the manuscript. 
We acknowledge financial support from the Center for Ultracold Atoms (an NSF Physics Frontier Center, grant no. PHY-2317134), the US Department of Energy (DOE Quantum Systems Accelerator Center, award no. DE-AC02-05CH11231), the National Science Foundation (NQVL grant no. PHY-2533041 and QLCI-CI grant no. OMA2120757), the Aramont Foundation, and QuEra Computing. Y.J.Z. acknowledges support from the Rogers Family Frontier Graduate Fellowship and the AWS Generation Q Fund at the Harvard Quantum Initiative. H.M.N. acknowledges support from the NSF Graduate Research Fellowship Program (NSF grant no. DGE 2140743). C.E.S. acknowledges support from the Harvard Quantum Initiative Postdoctoral Fellowship in Science and Engineering.

\let\oldaddcontentsline\addcontentsline
\renewcommand{\addcontentsline}[3]{}
\bibliographystyle{apsrev4-2}
\bibliography{cleanYbRb_v2}

\begin{thebibliography}{68}%
\makeatletter
\providecommand \@ifxundefined [1]{%
 \@ifx{#1\undefined}
}%
\providecommand \@ifnum [1]{%
 \ifnum #1\expandafter \@firstoftwo
 \else \expandafter \@secondoftwo
 \fi
}%
\providecommand \@ifx [1]{%
 \ifx #1\expandafter \@firstoftwo
 \else \expandafter \@secondoftwo
 \fi
}%
\providecommand \natexlab [1]{#1}%
\providecommand \enquote  [1]{``#1''}%
\providecommand \bibnamefont  [1]{#1}%
\providecommand \bibfnamefont [1]{#1}%
\providecommand \citenamefont [1]{#1}%
\providecommand \href@noop [0]{\@secondoftwo}%
\providecommand \href [0]{\begingroup \@sanitize@url \@href}%
\providecommand \@href[1]{\@@startlink{#1}\@@href}%
\providecommand \@@href[1]{\endgroup#1\@@endlink}%
\providecommand \@sanitize@url [0]{\catcode `\\12\catcode `\$12\catcode
  `\&12\catcode `\#12\catcode `\^12\catcode `\_12\catcode `\%12\relax}%
\providecommand \@@startlink[1]{}%
\providecommand \@@endlink[0]{}%
\providecommand \url  [0]{\begingroup\@sanitize@url \@url }%
\providecommand \@url [1]{\endgroup\@href {#1}{\urlprefix }}%
\providecommand \urlprefix  [0]{URL }%
\providecommand \Eprint [0]{\href }%
\providecommand \doibase [0]{https://doi.org/}%
\providecommand \selectlanguage [0]{\@gobble}%
\providecommand \bibinfo  [0]{\@secondoftwo}%
\providecommand \bibfield  [0]{\@secondoftwo}%
\providecommand \translation [1]{[#1]}%
\providecommand \BibitemOpen [0]{}%
\providecommand \bibitemStop [0]{}%
\providecommand \bibitemNoStop [0]{.\EOS\space}%
\providecommand \EOS [0]{\spacefactor3000\relax}%
\providecommand \BibitemShut  [1]{\csname bibitem#1\endcsname}%
\let\auto@bib@innerbib\@empty
\bibitem [{\citenamefont {Shor}(1995)}]{Shor1995}%
  \BibitemOpen
  \bibfield  {author} {\bibinfo {author} {\bibfnamefont {P.~W.}\ \bibnamefont
  {Shor}},\ }\href {https://doi.org/10.1103/PhysRevA.52.R2493} {\bibfield
  {journal} {\bibinfo  {journal} {Phys. Rev. A}\ }\textbf {\bibinfo {volume}
  {52}},\ \bibinfo {pages} {R2493} (\bibinfo {year} {1995})}\BibitemShut
  {NoStop}%
\bibitem [{\citenamefont {Steane}(1996)}]{Steane1996}%
  \BibitemOpen
  \bibfield  {author} {\bibinfo {author} {\bibfnamefont {A.~M.}\ \bibnamefont
  {Steane}},\ }\href {https://doi.org/10.1103/PhysRevLett.77.793} {\bibfield
  {journal} {\bibinfo  {journal} {Phys. Rev. Lett.}\ }\textbf {\bibinfo
  {volume} {77}},\ \bibinfo {pages} {793} (\bibinfo {year} {1996})}\BibitemShut
  {NoStop}%
\bibitem [{\citenamefont {Verstraete}\ \emph {et~al.}(2009)\citenamefont
  {Verstraete}, \citenamefont {Wolf},\ and\ \citenamefont
  {Cirac}}]{Verstraete2009}%
  \BibitemOpen
  \bibfield  {author} {\bibinfo {author} {\bibfnamefont {F.}~\bibnamefont
  {Verstraete}}, \bibinfo {author} {\bibfnamefont {M.~M.}\ \bibnamefont
  {Wolf}},\ and\ \bibinfo {author} {\bibfnamefont {J.~I.}\ \bibnamefont
  {Cirac}},\ }\href {https://doi.org/10.1038/nphys1342} {\bibfield  {journal}
  {\bibinfo  {journal} {Nat. Phys.}\ }\textbf {\bibinfo {volume} {5}},\
  \bibinfo {pages} {633} (\bibinfo {year} {2009})}\BibitemShut {NoStop}%
\bibitem [{\citenamefont {Weimer}\ \emph {et~al.}(2010)\citenamefont {Weimer},
  \citenamefont {M{\"u}ller}, \citenamefont {Lesanovsky}, \citenamefont
  {Zoller},\ and\ \citenamefont {B{\"u}chler}}]{Weimer2010}%
  \BibitemOpen
  \bibfield  {author} {\bibinfo {author} {\bibfnamefont {H.}~\bibnamefont
  {Weimer}}, \bibinfo {author} {\bibfnamefont {M.}~\bibnamefont {M{\"u}ller}},
  \bibinfo {author} {\bibfnamefont {I.}~\bibnamefont {Lesanovsky}}, \bibinfo
  {author} {\bibfnamefont {P.}~\bibnamefont {Zoller}},\ and\ \bibinfo {author}
  {\bibfnamefont {H.~P.}\ \bibnamefont {B{\"u}chler}},\ }\href
  {https://doi.org/10.1038/nphys1614} {\bibfield  {journal} {\bibinfo
  {journal} {Nat. Phys.}\ }\textbf {\bibinfo {volume} {6}},\ \bibinfo {pages}
  {382} (\bibinfo {year} {2010})}\BibitemShut {NoStop}%
\bibitem [{\citenamefont {Tsai}\ \emph {et~al.}(2026)\citenamefont {Tsai},
  \citenamefont {Picard}, \citenamefont {Sun}, \citenamefont {Le},
  \citenamefont {Leung},\ and\ \citenamefont {Endres}}]{Tsai2026GateReadout}%
  \BibitemOpen
  \bibfield  {author} {\bibinfo {author} {\bibfnamefont {R.~B.-S.}\
  \bibnamefont {Tsai}}, \bibinfo {author} {\bibfnamefont {L.~R.~B.}\
  \bibnamefont {Picard}}, \bibinfo {author} {\bibfnamefont {X.}~\bibnamefont
  {Sun}}, \bibinfo {author} {\bibfnamefont {Y.}~\bibnamefont {Le}}, \bibinfo
  {author} {\bibfnamefont {K.~H.}\ \bibnamefont {Leung}},\ and\ \bibinfo
  {author} {\bibfnamefont {M.}~\bibnamefont {Endres}},\ }\href
  {https://doi.org/10.1103/8ncv-2mcx} {\bibfield  {journal} {\bibinfo
  {journal} {Phys. Rev. Lett.}\ } (\bibinfo {year} {2026})}\BibitemShut
  {NoStop}%
\bibitem [{\citenamefont {Schmidt}\ \emph {et~al.}(2005)\citenamefont
  {Schmidt}, \citenamefont {Rosenband}, \citenamefont {Langer}, \citenamefont
  {Itano}, \citenamefont {Bergquist},\ and\ \citenamefont
  {Wineland}}]{Schmidt2005}%
  \BibitemOpen
  \bibfield  {author} {\bibinfo {author} {\bibfnamefont {P.~O.}\ \bibnamefont
  {Schmidt}}, \bibinfo {author} {\bibfnamefont {T.}~\bibnamefont {Rosenband}},
  \bibinfo {author} {\bibfnamefont {C.}~\bibnamefont {Langer}}, \bibinfo
  {author} {\bibfnamefont {W.~M.}\ \bibnamefont {Itano}}, \bibinfo {author}
  {\bibfnamefont {J.~C.}\ \bibnamefont {Bergquist}},\ and\ \bibinfo {author}
  {\bibfnamefont {D.~J.}\ \bibnamefont {Wineland}},\ }\href
  {https://doi.org/10.1126/science.1114375} {\bibfield  {journal} {\bibinfo
  {journal} {Science}\ }\textbf {\bibinfo {volume} {309}},\ \bibinfo {pages}
  {749} (\bibinfo {year} {2005})}\BibitemShut {NoStop}%
\bibitem [{\citenamefont {Finkelstein}\ \emph {et~al.}(2024)\citenamefont
  {Finkelstein}, \citenamefont {Tsai}, \citenamefont {Sun}, \citenamefont
  {Scholl}, \citenamefont {Direkci}, \citenamefont {Gefen}, \citenamefont
  {Choi}, \citenamefont {Shaw},\ and\ \citenamefont
  {Endres}}]{Finkelstein2024TweezerClocks}%
  \BibitemOpen
  \bibfield  {author} {\bibinfo {author} {\bibfnamefont {R.}~\bibnamefont
  {Finkelstein}}, \bibinfo {author} {\bibfnamefont {R.~B.-S.}\ \bibnamefont
  {Tsai}}, \bibinfo {author} {\bibfnamefont {X.}~\bibnamefont {Sun}}, \bibinfo
  {author} {\bibfnamefont {P.}~\bibnamefont {Scholl}}, \bibinfo {author}
  {\bibfnamefont {S.}~\bibnamefont {Direkci}}, \bibinfo {author} {\bibfnamefont
  {T.}~\bibnamefont {Gefen}}, \bibinfo {author} {\bibfnamefont
  {J.}~\bibnamefont {Choi}}, \bibinfo {author} {\bibfnamefont {A.~L.}\
  \bibnamefont {Shaw}},\ and\ \bibinfo {author} {\bibfnamefont
  {M.}~\bibnamefont {Endres}},\ }\href
  {https://doi.org/10.1038/s41586-024-08005-8} {\bibfield  {journal} {\bibinfo
  {journal} {Nature}\ }\textbf {\bibinfo {volume} {634}},\ \bibinfo {pages}
  {321} (\bibinfo {year} {2024})}\BibitemShut {NoStop}%
\bibitem [{\citenamefont {Bluvstein}\ \emph {et~al.}(2024)\citenamefont
  {Bluvstein}, \citenamefont {Evered}, \citenamefont {Geim}, \citenamefont
  {Li}, \citenamefont {Zhou}, \citenamefont {Manovitz}, \citenamefont {Ebadi},
  \citenamefont {Cain}, \citenamefont {Kalinowski}, \citenamefont {Hangleiter},
  \citenamefont {Bonilla~Ataides}, \citenamefont {Maskara}, \citenamefont
  {Cong}, \citenamefont {Gao}, \citenamefont {Sales~Rodriguez}, \citenamefont
  {Karolyshyn}, \citenamefont {Semeghini}, \citenamefont {Gullans},
  \citenamefont {Greiner}, \citenamefont {Vuleti{\'c}},\ and\ \citenamefont
  {Lukin}}]{Bluvstein2024LogicalProcessor}%
  \BibitemOpen
  \bibfield  {author} {\bibinfo {author} {\bibfnamefont {D.}~\bibnamefont
  {Bluvstein}}, \bibinfo {author} {\bibfnamefont {S.~J.}\ \bibnamefont
  {Evered}}, \bibinfo {author} {\bibfnamefont {A.~A.}\ \bibnamefont {Geim}},
  \bibinfo {author} {\bibfnamefont {S.~H.}\ \bibnamefont {Li}}, \bibinfo
  {author} {\bibfnamefont {H.}~\bibnamefont {Zhou}}, \bibinfo {author}
  {\bibfnamefont {T.}~\bibnamefont {Manovitz}}, \bibinfo {author}
  {\bibfnamefont {S.}~\bibnamefont {Ebadi}}, \bibinfo {author} {\bibfnamefont
  {M.}~\bibnamefont {Cain}}, \bibinfo {author} {\bibfnamefont {M.}~\bibnamefont
  {Kalinowski}}, \bibinfo {author} {\bibfnamefont {D.}~\bibnamefont
  {Hangleiter}}, \bibinfo {author} {\bibfnamefont {J.~P.}\ \bibnamefont
  {Bonilla~Ataides}}, \bibinfo {author} {\bibfnamefont {N.}~\bibnamefont
  {Maskara}}, \bibinfo {author} {\bibfnamefont {I.}~\bibnamefont {Cong}},
  \bibinfo {author} {\bibfnamefont {X.}~\bibnamefont {Gao}}, \bibinfo {author}
  {\bibfnamefont {P.}~\bibnamefont {Sales~Rodriguez}}, \bibinfo {author}
  {\bibfnamefont {T.}~\bibnamefont {Karolyshyn}}, \bibinfo {author}
  {\bibfnamefont {G.}~\bibnamefont {Semeghini}}, \bibinfo {author}
  {\bibfnamefont {M.~J.}\ \bibnamefont {Gullans}}, \bibinfo {author}
  {\bibfnamefont {M.}~\bibnamefont {Greiner}}, \bibinfo {author} {\bibfnamefont
  {V.}~\bibnamefont {Vuleti{\'c}}},\ and\ \bibinfo {author} {\bibfnamefont
  {M.~D.}\ \bibnamefont {Lukin}},\ }\href
  {https://doi.org/10.1038/s41586-023-06927-3} {\bibfield  {journal} {\bibinfo
  {journal} {Nature}\ }\textbf {\bibinfo {volume} {626}},\ \bibinfo {pages}
  {58} (\bibinfo {year} {2024})}\BibitemShut {NoStop}%
\bibitem [{\citenamefont {Lis}\ \emph {et~al.}(2023)\citenamefont {Lis},
  \citenamefont {Senoo}, \citenamefont {McGrew}, \citenamefont {R{\"o}nchen},
  \citenamefont {Jenkins},\ and\ \citenamefont {Kaufman}}]{Lis2023}%
  \BibitemOpen
  \bibfield  {author} {\bibinfo {author} {\bibfnamefont {J.~W.}\ \bibnamefont
  {Lis}}, \bibinfo {author} {\bibfnamefont {A.}~\bibnamefont {Senoo}}, \bibinfo
  {author} {\bibfnamefont {W.~F.}\ \bibnamefont {McGrew}}, \bibinfo {author}
  {\bibfnamefont {F.}~\bibnamefont {R{\"o}nchen}}, \bibinfo {author}
  {\bibfnamefont {A.}~\bibnamefont {Jenkins}},\ and\ \bibinfo {author}
  {\bibfnamefont {A.~M.}\ \bibnamefont {Kaufman}},\ }\href
  {https://doi.org/10.1103/PhysRevX.13.041035} {\bibfield  {journal} {\bibinfo
  {journal} {Phys. Rev. X}\ }\textbf {\bibinfo {volume} {13}},\ \bibinfo
  {pages} {041035} (\bibinfo {year} {2023})}\BibitemShut {NoStop}%
\bibitem [{\citenamefont {Norcia}\ \emph {et~al.}(2023)\citenamefont {Norcia},
  \citenamefont {Cairncross}, \citenamefont {Barnes}, \citenamefont
  {Battaglino}, \citenamefont {Brown}, \citenamefont {Brown}, \citenamefont
  {Cassella}, \citenamefont {Chen}, \citenamefont {Coxe}, \citenamefont {Crow},
  \citenamefont {Epstein}, \citenamefont {Griger}, \citenamefont {Jones},
  \citenamefont {Kim}, \citenamefont {Kindem}, \citenamefont {King},
  \citenamefont {Kondov}, \citenamefont {Kotru}, \citenamefont {Lauigan},
  \citenamefont {Li}, \citenamefont {Lu}, \citenamefont {Megidish},
  \citenamefont {Marjanovic}, \citenamefont {McDonald}, \citenamefont
  {Mittiga}, \citenamefont {Muniz}, \citenamefont {Narayanaswami},
  \citenamefont {Nishiguchi}, \citenamefont {Notermans}, \citenamefont {Paule},
  \citenamefont {Pawlak}, \citenamefont {Peng}, \citenamefont {Ryou},
  \citenamefont {Smull}, \citenamefont {Stack}, \citenamefont {Stone},
  \citenamefont {Sucich}, \citenamefont {Urbanek}, \citenamefont {van~de
  Veerdonk}, \citenamefont {Vendeiro}, \citenamefont {Wilkason}, \citenamefont
  {Wu}, \citenamefont {Xie}, \citenamefont {Zhang},\ and\ \citenamefont
  {Bloom}}]{Norcia2023}%
  \BibitemOpen
  \bibfield  {author} {\bibinfo {author} {\bibfnamefont {M.~A.}\ \bibnamefont
  {Norcia}}, \bibinfo {author} {\bibfnamefont {W.~B.}\ \bibnamefont
  {Cairncross}}, \bibinfo {author} {\bibfnamefont {K.}~\bibnamefont {Barnes}},
  \bibinfo {author} {\bibfnamefont {P.}~\bibnamefont {Battaglino}}, \bibinfo
  {author} {\bibfnamefont {A.}~\bibnamefont {Brown}}, \bibinfo {author}
  {\bibfnamefont {M.~O.}\ \bibnamefont {Brown}}, \bibinfo {author}
  {\bibfnamefont {K.}~\bibnamefont {Cassella}}, \bibinfo {author}
  {\bibfnamefont {C.-A.}\ \bibnamefont {Chen}}, \bibinfo {author}
  {\bibfnamefont {R.}~\bibnamefont {Coxe}}, \bibinfo {author} {\bibfnamefont
  {D.}~\bibnamefont {Crow}}, \bibinfo {author} {\bibfnamefont {J.}~\bibnamefont
  {Epstein}}, \bibinfo {author} {\bibfnamefont {C.}~\bibnamefont {Griger}},
  \bibinfo {author} {\bibfnamefont {A.~M.~W.}\ \bibnamefont {Jones}}, \bibinfo
  {author} {\bibfnamefont {H.}~\bibnamefont {Kim}}, \bibinfo {author}
  {\bibfnamefont {J.~M.}\ \bibnamefont {Kindem}}, \bibinfo {author}
  {\bibfnamefont {J.}~\bibnamefont {King}}, \bibinfo {author} {\bibfnamefont
  {S.~S.}\ \bibnamefont {Kondov}}, \bibinfo {author} {\bibfnamefont
  {K.}~\bibnamefont {Kotru}}, \bibinfo {author} {\bibfnamefont
  {J.}~\bibnamefont {Lauigan}}, \bibinfo {author} {\bibfnamefont
  {M.}~\bibnamefont {Li}}, \bibinfo {author} {\bibfnamefont {M.}~\bibnamefont
  {Lu}}, \bibinfo {author} {\bibfnamefont {E.}~\bibnamefont {Megidish}},
  \bibinfo {author} {\bibfnamefont {J.}~\bibnamefont {Marjanovic}}, \bibinfo
  {author} {\bibfnamefont {M.}~\bibnamefont {McDonald}}, \bibinfo {author}
  {\bibfnamefont {T.}~\bibnamefont {Mittiga}}, \bibinfo {author} {\bibfnamefont
  {J.~A.}\ \bibnamefont {Muniz}}, \bibinfo {author} {\bibfnamefont
  {S.}~\bibnamefont {Narayanaswami}}, \bibinfo {author} {\bibfnamefont
  {C.}~\bibnamefont {Nishiguchi}}, \bibinfo {author} {\bibfnamefont
  {R.}~\bibnamefont {Notermans}}, \bibinfo {author} {\bibfnamefont
  {T.}~\bibnamefont {Paule}}, \bibinfo {author} {\bibfnamefont {K.~A.}\
  \bibnamefont {Pawlak}}, \bibinfo {author} {\bibfnamefont {L.~S.}\
  \bibnamefont {Peng}}, \bibinfo {author} {\bibfnamefont {A.}~\bibnamefont
  {Ryou}}, \bibinfo {author} {\bibfnamefont {A.}~\bibnamefont {Smull}},
  \bibinfo {author} {\bibfnamefont {D.}~\bibnamefont {Stack}}, \bibinfo
  {author} {\bibfnamefont {M.}~\bibnamefont {Stone}}, \bibinfo {author}
  {\bibfnamefont {A.}~\bibnamefont {Sucich}}, \bibinfo {author} {\bibfnamefont
  {M.}~\bibnamefont {Urbanek}}, \bibinfo {author} {\bibfnamefont {R.~J.~M.}\
  \bibnamefont {van~de Veerdonk}}, \bibinfo {author} {\bibfnamefont
  {Z.}~\bibnamefont {Vendeiro}}, \bibinfo {author} {\bibfnamefont
  {T.}~\bibnamefont {Wilkason}}, \bibinfo {author} {\bibfnamefont {T.-Y.}\
  \bibnamefont {Wu}}, \bibinfo {author} {\bibfnamefont {X.}~\bibnamefont
  {Xie}}, \bibinfo {author} {\bibfnamefont {X.}~\bibnamefont {Zhang}},\ and\
  \bibinfo {author} {\bibfnamefont {B.~J.}\ \bibnamefont {Bloom}},\ }\href
  {https://doi.org/10.1103/PhysRevX.13.041034} {\bibfield  {journal} {\bibinfo
  {journal} {Phys. Rev. X}\ }\textbf {\bibinfo {volume} {13}},\ \bibinfo
  {pages} {041034} (\bibinfo {year} {2023})}\BibitemShut {NoStop}%
\bibitem [{\citenamefont {Graham}\ \emph {et~al.}(2023)\citenamefont {Graham},
  \citenamefont {Phuttitarn}, \citenamefont {Chinnarasu}, \citenamefont {Song},
  \citenamefont {Poole}, \citenamefont {Jooya}, \citenamefont {Scott},
  \citenamefont {Scott}, \citenamefont {Eichler},\ and\ \citenamefont
  {Saffman}}]{Graham2023}%
  \BibitemOpen
  \bibfield  {author} {\bibinfo {author} {\bibfnamefont {T.~M.}\ \bibnamefont
  {Graham}}, \bibinfo {author} {\bibfnamefont {L.}~\bibnamefont {Phuttitarn}},
  \bibinfo {author} {\bibfnamefont {R.}~\bibnamefont {Chinnarasu}}, \bibinfo
  {author} {\bibfnamefont {Y.}~\bibnamefont {Song}}, \bibinfo {author}
  {\bibfnamefont {C.}~\bibnamefont {Poole}}, \bibinfo {author} {\bibfnamefont
  {K.}~\bibnamefont {Jooya}}, \bibinfo {author} {\bibfnamefont
  {J.}~\bibnamefont {Scott}}, \bibinfo {author} {\bibfnamefont
  {A.}~\bibnamefont {Scott}}, \bibinfo {author} {\bibfnamefont
  {P.}~\bibnamefont {Eichler}},\ and\ \bibinfo {author} {\bibfnamefont
  {M.}~\bibnamefont {Saffman}},\ }\href
  {https://doi.org/10.1103/PhysRevX.13.041051} {\bibfield  {journal} {\bibinfo
  {journal} {Phys. Rev. X}\ }\textbf {\bibinfo {volume} {13}},\ \bibinfo
  {pages} {041051} (\bibinfo {year} {2023})}\BibitemShut {NoStop}%
\bibitem [{\citenamefont {Huie}\ \emph {et~al.}(2023)\citenamefont {Huie},
  \citenamefont {Li}, \citenamefont {Chen}, \citenamefont {Hu}, \citenamefont
  {Jia}, \citenamefont {Sun},\ and\ \citenamefont {Covey}}]{Huie2023}%
  \BibitemOpen
  \bibfield  {author} {\bibinfo {author} {\bibfnamefont {W.}~\bibnamefont
  {Huie}}, \bibinfo {author} {\bibfnamefont {L.}~\bibnamefont {Li}}, \bibinfo
  {author} {\bibfnamefont {N.}~\bibnamefont {Chen}}, \bibinfo {author}
  {\bibfnamefont {X.}~\bibnamefont {Hu}}, \bibinfo {author} {\bibfnamefont
  {Z.}~\bibnamefont {Jia}}, \bibinfo {author} {\bibfnamefont {W.~K.~C.}\
  \bibnamefont {Sun}},\ and\ \bibinfo {author} {\bibfnamefont {J.~P.}\
  \bibnamefont {Covey}},\ }\href {https://doi.org/10.1103/PRXQuantum.4.030337}
  {\bibfield  {journal} {\bibinfo  {journal} {PRX Quantum}\ }\textbf {\bibinfo
  {volume} {4}},\ \bibinfo {pages} {030337} (\bibinfo {year}
  {2023})}\BibitemShut {NoStop}%
\bibitem [{\citenamefont {Ma}\ \emph {et~al.}(2023)\citenamefont {Ma},
  \citenamefont {Liu}, \citenamefont {Peng}, \citenamefont {Zhang},
  \citenamefont {Jandura}, \citenamefont {Claes}, \citenamefont {Burgers},
  \citenamefont {Pupillo}, \citenamefont {Puri},\ and\ \citenamefont
  {Thompson}}]{Ma2023}%
  \BibitemOpen
  \bibfield  {author} {\bibinfo {author} {\bibfnamefont {S.}~\bibnamefont
  {Ma}}, \bibinfo {author} {\bibfnamefont {G.}~\bibnamefont {Liu}}, \bibinfo
  {author} {\bibfnamefont {P.}~\bibnamefont {Peng}}, \bibinfo {author}
  {\bibfnamefont {B.}~\bibnamefont {Zhang}}, \bibinfo {author} {\bibfnamefont
  {S.}~\bibnamefont {Jandura}}, \bibinfo {author} {\bibfnamefont
  {J.}~\bibnamefont {Claes}}, \bibinfo {author} {\bibfnamefont {A.~P.}\
  \bibnamefont {Burgers}}, \bibinfo {author} {\bibfnamefont {G.}~\bibnamefont
  {Pupillo}}, \bibinfo {author} {\bibfnamefont {S.}~\bibnamefont {Puri}},\ and\
  \bibinfo {author} {\bibfnamefont {J.~D.}\ \bibnamefont {Thompson}},\ }\href
  {https://doi.org/10.1038/s41586-023-06438-1} {\bibfield  {journal} {\bibinfo
  {journal} {Nature}\ }\textbf {\bibinfo {volume} {622}},\ \bibinfo {pages}
  {279} (\bibinfo {year} {2023})}\BibitemShut {NoStop}%
\bibitem [{\citenamefont {Chiu}\ \emph {et~al.}(2025)\citenamefont {Chiu},
  \citenamefont {Trapp}, \citenamefont {Guo}, \citenamefont {Abobeih},
  \citenamefont {Stewart}, \citenamefont {Hollerith}, \citenamefont
  {Stroganov}, \citenamefont {Kalinowski}, \citenamefont {Geim}, \citenamefont
  {Evered}, \citenamefont {Li}, \citenamefont {Lyu}, \citenamefont {Peters},
  \citenamefont {Bluvstein}, \citenamefont {Wang}, \citenamefont {Greiner},
  \citenamefont {Vuletić},\ and\ \citenamefont {Lukin}}]{chiu2025continuous}%
  \BibitemOpen
  \bibfield  {author} {\bibinfo {author} {\bibfnamefont {N.-C.}\ \bibnamefont
  {Chiu}}, \bibinfo {author} {\bibfnamefont {E.~C.}\ \bibnamefont {Trapp}},
  \bibinfo {author} {\bibfnamefont {J.}~\bibnamefont {Guo}}, \bibinfo {author}
  {\bibfnamefont {M.~H.}\ \bibnamefont {Abobeih}}, \bibinfo {author}
  {\bibfnamefont {L.~M.}\ \bibnamefont {Stewart}}, \bibinfo {author}
  {\bibfnamefont {S.}~\bibnamefont {Hollerith}}, \bibinfo {author}
  {\bibfnamefont {P.~L.}\ \bibnamefont {Stroganov}}, \bibinfo {author}
  {\bibfnamefont {M.}~\bibnamefont {Kalinowski}}, \bibinfo {author}
  {\bibfnamefont {A.~A.}\ \bibnamefont {Geim}}, \bibinfo {author}
  {\bibfnamefont {S.~J.}\ \bibnamefont {Evered}}, \bibinfo {author}
  {\bibfnamefont {S.~H.}\ \bibnamefont {Li}}, \bibinfo {author} {\bibfnamefont
  {X.}~\bibnamefont {Lyu}}, \bibinfo {author} {\bibfnamefont {L.~M.}\
  \bibnamefont {Peters}}, \bibinfo {author} {\bibfnamefont {D.}~\bibnamefont
  {Bluvstein}}, \bibinfo {author} {\bibfnamefont {T.~T.}\ \bibnamefont {Wang}},
  \bibinfo {author} {\bibfnamefont {M.}~\bibnamefont {Greiner}}, \bibinfo
  {author} {\bibfnamefont {V.}~\bibnamefont {Vuletić}},\ and\ \bibinfo
  {author} {\bibfnamefont {M.~D.}\ \bibnamefont {Lukin}},\ }\href
  {https://doi.org/10.1038/s41586-025-09596-6} {\bibfield  {journal} {\bibinfo
  {journal} {Nature}\ }\textbf {\bibinfo {volume} {646}},\ \bibinfo {pages}
  {1075} (\bibinfo {year} {2025})}\BibitemShut {NoStop}%
\bibitem [{\citenamefont {Muniz}\ \emph
  {et~al.}(2025{\natexlab{a}})\citenamefont {Muniz}, \citenamefont {Crow},
  \citenamefont {Kim}, \citenamefont {Kindem}, \citenamefont {Cairncross},
  \citenamefont {Ryou}, \citenamefont {Bohdanowicz}, \citenamefont {Chen},
  \citenamefont {Ji}, \citenamefont {Jones}, \citenamefont {Megidish},
  \citenamefont {Nishiguchi}, \citenamefont {Urbanek}, \citenamefont
  {Wadleigh}, \citenamefont {Wilkason}, \citenamefont {Aasen}, \citenamefont
  {Barnes}, \citenamefont {Bello-Rivas}, \citenamefont {Bloomfield},
  \citenamefont {Booth}, \citenamefont {Brown}, \citenamefont {Brown},
  \citenamefont {Cassella}, \citenamefont {Cowan}, \citenamefont {Epstein},
  \citenamefont {Feldkamp}, \citenamefont {Griger}, \citenamefont {Hassan},
  \citenamefont {Heinz}, \citenamefont {Halperin}, \citenamefont {Hofler},
  \citenamefont {Hummel}, \citenamefont {Jaffe}, \citenamefont {Kapit},
  \citenamefont {Kotru}, \citenamefont {Lauigan}, \citenamefont {Marjanovic},
  \citenamefont {Meredith}, \citenamefont {McDonald}, \citenamefont {Morshead},
  \citenamefont {Narayanaswami}, \citenamefont {Pawlak}, \citenamefont
  {Pudenz}, \citenamefont {Rodr{\'\i}guez~P{\'e}rez}, \citenamefont
  {Sabharwal}, \citenamefont {Simon}, \citenamefont {Smull}, \citenamefont
  {Sorensen}, \citenamefont {Stack}, \citenamefont {Stone}, \citenamefont
  {Taneja}, \citenamefont {van~de Veerdonk}, \citenamefont {Vendeiro},
  \citenamefont {Weverka}, \citenamefont {White}, \citenamefont {Wu},
  \citenamefont {Xie}, \citenamefont {Zalys-Geller}, \citenamefont {Zhang},
  \citenamefont {King}, \citenamefont {Bloom},\ and\ \citenamefont
  {Norcia}}]{Muniz2025AncillaReuse}%
  \BibitemOpen
  \bibfield  {author} {\bibinfo {author} {\bibfnamefont {J.~A.}\ \bibnamefont
  {Muniz}}, \bibinfo {author} {\bibfnamefont {D.}~\bibnamefont {Crow}},
  \bibinfo {author} {\bibfnamefont {H.}~\bibnamefont {Kim}}, \bibinfo {author}
  {\bibfnamefont {J.~M.}\ \bibnamefont {Kindem}}, \bibinfo {author}
  {\bibfnamefont {W.~B.}\ \bibnamefont {Cairncross}}, \bibinfo {author}
  {\bibfnamefont {A.}~\bibnamefont {Ryou}}, \bibinfo {author} {\bibfnamefont
  {T.~C.}\ \bibnamefont {Bohdanowicz}}, \bibinfo {author} {\bibfnamefont
  {C.-A.}\ \bibnamefont {Chen}}, \bibinfo {author} {\bibfnamefont
  {Y.}~\bibnamefont {Ji}}, \bibinfo {author} {\bibfnamefont {A.~M.~W.}\
  \bibnamefont {Jones}}, \bibinfo {author} {\bibfnamefont {E.}~\bibnamefont
  {Megidish}}, \bibinfo {author} {\bibfnamefont {C.}~\bibnamefont
  {Nishiguchi}}, \bibinfo {author} {\bibfnamefont {M.}~\bibnamefont {Urbanek}},
  \bibinfo {author} {\bibfnamefont {L.}~\bibnamefont {Wadleigh}}, \bibinfo
  {author} {\bibfnamefont {T.}~\bibnamefont {Wilkason}}, \bibinfo {author}
  {\bibfnamefont {D.}~\bibnamefont {Aasen}}, \bibinfo {author} {\bibfnamefont
  {K.}~\bibnamefont {Barnes}}, \bibinfo {author} {\bibfnamefont {J.~M.}\
  \bibnamefont {Bello-Rivas}}, \bibinfo {author} {\bibfnamefont
  {I.}~\bibnamefont {Bloomfield}}, \bibinfo {author} {\bibfnamefont
  {G.}~\bibnamefont {Booth}}, \bibinfo {author} {\bibfnamefont
  {A.}~\bibnamefont {Brown}}, \bibinfo {author} {\bibfnamefont {M.~O.}\
  \bibnamefont {Brown}}, \bibinfo {author} {\bibfnamefont {K.}~\bibnamefont
  {Cassella}}, \bibinfo {author} {\bibfnamefont {G.}~\bibnamefont {Cowan}},
  \bibinfo {author} {\bibfnamefont {J.}~\bibnamefont {Epstein}}, \bibinfo
  {author} {\bibfnamefont {M.}~\bibnamefont {Feldkamp}}, \bibinfo {author}
  {\bibfnamefont {C.}~\bibnamefont {Griger}}, \bibinfo {author} {\bibfnamefont
  {Y.}~\bibnamefont {Hassan}}, \bibinfo {author} {\bibfnamefont
  {A.}~\bibnamefont {Heinz}}, \bibinfo {author} {\bibfnamefont
  {E.}~\bibnamefont {Halperin}}, \bibinfo {author} {\bibfnamefont
  {T.}~\bibnamefont {Hofler}}, \bibinfo {author} {\bibfnamefont
  {F.}~\bibnamefont {Hummel}}, \bibinfo {author} {\bibfnamefont
  {M.}~\bibnamefont {Jaffe}}, \bibinfo {author} {\bibfnamefont
  {E.}~\bibnamefont {Kapit}}, \bibinfo {author} {\bibfnamefont
  {K.}~\bibnamefont {Kotru}}, \bibinfo {author} {\bibfnamefont
  {J.}~\bibnamefont {Lauigan}}, \bibinfo {author} {\bibfnamefont
  {J.}~\bibnamefont {Marjanovic}}, \bibinfo {author} {\bibfnamefont
  {M.}~\bibnamefont {Meredith}}, \bibinfo {author} {\bibfnamefont
  {M.}~\bibnamefont {McDonald}}, \bibinfo {author} {\bibfnamefont
  {R.}~\bibnamefont {Morshead}}, \bibinfo {author} {\bibfnamefont
  {S.}~\bibnamefont {Narayanaswami}}, \bibinfo {author} {\bibfnamefont {K.~A.}\
  \bibnamefont {Pawlak}}, \bibinfo {author} {\bibfnamefont {K.~L.}\
  \bibnamefont {Pudenz}}, \bibinfo {author} {\bibfnamefont {D.}~\bibnamefont
  {Rodr{\'\i}guez~P{\'e}rez}}, \bibinfo {author} {\bibfnamefont
  {P.}~\bibnamefont {Sabharwal}}, \bibinfo {author} {\bibfnamefont
  {J.}~\bibnamefont {Simon}}, \bibinfo {author} {\bibfnamefont
  {A.}~\bibnamefont {Smull}}, \bibinfo {author} {\bibfnamefont
  {M.}~\bibnamefont {Sorensen}}, \bibinfo {author} {\bibfnamefont {D.~T.}\
  \bibnamefont {Stack}}, \bibinfo {author} {\bibfnamefont {M.}~\bibnamefont
  {Stone}}, \bibinfo {author} {\bibfnamefont {L.}~\bibnamefont {Taneja}},
  \bibinfo {author} {\bibfnamefont {R.~J.~M.}\ \bibnamefont {van~de Veerdonk}},
  \bibinfo {author} {\bibfnamefont {Z.}~\bibnamefont {Vendeiro}}, \bibinfo
  {author} {\bibfnamefont {R.~T.}\ \bibnamefont {Weverka}}, \bibinfo {author}
  {\bibfnamefont {K.}~\bibnamefont {White}}, \bibinfo {author} {\bibfnamefont
  {T.-Y.}\ \bibnamefont {Wu}}, \bibinfo {author} {\bibfnamefont
  {X.}~\bibnamefont {Xie}}, \bibinfo {author} {\bibfnamefont {E.}~\bibnamefont
  {Zalys-Geller}}, \bibinfo {author} {\bibfnamefont {X.}~\bibnamefont {Zhang}},
  \bibinfo {author} {\bibfnamefont {J.}~\bibnamefont {King}}, \bibinfo {author}
  {\bibfnamefont {B.~J.}\ \bibnamefont {Bloom}},\ and\ \bibinfo {author}
  {\bibfnamefont {M.~A.}\ \bibnamefont {Norcia}},\ }\href
  {https://doi.org/10.1103/v7ny-fg31} {\bibfield  {journal} {\bibinfo
  {journal} {Phys. Rev. X}\ }\textbf {\bibinfo {volume} {15}},\ \bibinfo
  {pages} {041040} (\bibinfo {year} {2025}{\natexlab{a}})}\BibitemShut
  {NoStop}%
\bibitem [{\citenamefont {Li}\ \emph {et~al.}(2026)\citenamefont {Li},
  \citenamefont {Bao}, \citenamefont {Peper}, \citenamefont {Li},\ and\
  \citenamefont {Thompson}}]{li2025fastcontinuouscoherentatom}%
  \BibitemOpen
  \bibfield  {author} {\bibinfo {author} {\bibfnamefont {Y.}~\bibnamefont
  {Li}}, \bibinfo {author} {\bibfnamefont {Y.}~\bibnamefont {Bao}}, \bibinfo
  {author} {\bibfnamefont {M.}~\bibnamefont {Peper}}, \bibinfo {author}
  {\bibfnamefont {C.}~\bibnamefont {Li}},\ and\ \bibinfo {author}
  {\bibfnamefont {J.~D.}\ \bibnamefont {Thompson}},\ }\href
  {https://doi.org/10.1126/science.adz9952} {\bibfield  {journal} {\bibinfo
  {journal} {Science}\ }\textbf {\bibinfo {volume} {393}},\ \bibinfo {pages}
  {1213} (\bibinfo {year} {2026})}\BibitemShut {NoStop}%
\bibitem [{\citenamefont {Singh}\ \emph {et~al.}(2022)\citenamefont {Singh},
  \citenamefont {Anand}, \citenamefont {Pocklington}, \citenamefont {Kemp},\
  and\ \citenamefont {Bernien}}]{Singh2022}%
  \BibitemOpen
  \bibfield  {author} {\bibinfo {author} {\bibfnamefont {K.}~\bibnamefont
  {Singh}}, \bibinfo {author} {\bibfnamefont {S.}~\bibnamefont {Anand}},
  \bibinfo {author} {\bibfnamefont {A.}~\bibnamefont {Pocklington}}, \bibinfo
  {author} {\bibfnamefont {J.~T.}\ \bibnamefont {Kemp}},\ and\ \bibinfo
  {author} {\bibfnamefont {H.}~\bibnamefont {Bernien}},\ }\href
  {https://doi.org/10.1103/PhysRevX.12.011040} {\bibfield  {journal} {\bibinfo
  {journal} {Phys. Rev. X}\ }\textbf {\bibinfo {volume} {12}},\ \bibinfo
  {pages} {011040} (\bibinfo {year} {2022})}\BibitemShut {NoStop}%
\bibitem [{\citenamefont {Beterov}\ and\ \citenamefont
  {Saffman}(2015)}]{Beterov2015}%
  \BibitemOpen
  \bibfield  {author} {\bibinfo {author} {\bibfnamefont {I.~I.}\ \bibnamefont
  {Beterov}}\ and\ \bibinfo {author} {\bibfnamefont {M.}~\bibnamefont
  {Saffman}},\ }\href {https://doi.org/10.1103/PhysRevA.92.042710} {\bibfield
  {journal} {\bibinfo  {journal} {Phys. Rev. A}\ }\textbf {\bibinfo {volume}
  {92}},\ \bibinfo {pages} {042710} (\bibinfo {year} {2015})}\BibitemShut
  {NoStop}%
\bibitem [{\citenamefont {Anand}\ \emph {et~al.}(2024)\citenamefont {Anand},
  \citenamefont {Bradley}, \citenamefont {White}, \citenamefont {Ramesh},
  \citenamefont {Singh},\ and\ \citenamefont {Bernien}}]{Anand2024}%
  \BibitemOpen
  \bibfield  {author} {\bibinfo {author} {\bibfnamefont {S.}~\bibnamefont
  {Anand}}, \bibinfo {author} {\bibfnamefont {C.~E.}\ \bibnamefont {Bradley}},
  \bibinfo {author} {\bibfnamefont {R.}~\bibnamefont {White}}, \bibinfo
  {author} {\bibfnamefont {V.}~\bibnamefont {Ramesh}}, \bibinfo {author}
  {\bibfnamefont {K.}~\bibnamefont {Singh}},\ and\ \bibinfo {author}
  {\bibfnamefont {H.}~\bibnamefont {Bernien}},\ }\href
  {https://doi.org/10.1038/s41567-024-02638-2} {\bibfield  {journal} {\bibinfo
  {journal} {Nat. Phys.}\ }\textbf {\bibinfo {volume} {20}},\ \bibinfo {pages}
  {1744} (\bibinfo {year} {2024})}\BibitemShut {NoStop}%
\bibitem [{\citenamefont {Zeng}\ \emph {et~al.}(2017)\citenamefont {Zeng},
  \citenamefont {Xu}, \citenamefont {He}, \citenamefont {Liu}, \citenamefont
  {Liu}, \citenamefont {Wang}, \citenamefont {Papoular}, \citenamefont
  {Shlyapnikov},\ and\ \citenamefont {Zhan}}]{zeng2017}%
  \BibitemOpen
  \bibfield  {author} {\bibinfo {author} {\bibfnamefont {Y.}~\bibnamefont
  {Zeng}}, \bibinfo {author} {\bibfnamefont {P.}~\bibnamefont {Xu}}, \bibinfo
  {author} {\bibfnamefont {X.}~\bibnamefont {He}}, \bibinfo {author}
  {\bibfnamefont {Y.}~\bibnamefont {Liu}}, \bibinfo {author} {\bibfnamefont
  {M.}~\bibnamefont {Liu}}, \bibinfo {author} {\bibfnamefont {J.}~\bibnamefont
  {Wang}}, \bibinfo {author} {\bibfnamefont {D.~J.}\ \bibnamefont {Papoular}},
  \bibinfo {author} {\bibfnamefont {G.~V.}\ \bibnamefont {Shlyapnikov}},\ and\
  \bibinfo {author} {\bibfnamefont {M.}~\bibnamefont {Zhan}},\ }\href
  {https://doi.org/10.1103/PhysRevLett.119.160502} {\bibfield  {journal}
  {\bibinfo  {journal} {Phys. Rev. Lett.}\ }\textbf {\bibinfo {volume} {119}},\
  \bibinfo {pages} {160502} (\bibinfo {year} {2017})}\BibitemShut {NoStop}%
\bibitem [{\citenamefont {Nakamura}\ \emph {et~al.}(2024)\citenamefont
  {Nakamura}, \citenamefont {Kusano}, \citenamefont {Yokoyama}, \citenamefont
  {Saito}, \citenamefont {Higashi}, \citenamefont {Ozawa}, \citenamefont
  {Takano}, \citenamefont {Takasu},\ and\ \citenamefont
  {Takahashi}}]{nakamura2024}%
  \BibitemOpen
  \bibfield  {author} {\bibinfo {author} {\bibfnamefont {Y.}~\bibnamefont
  {Nakamura}}, \bibinfo {author} {\bibfnamefont {T.}~\bibnamefont {Kusano}},
  \bibinfo {author} {\bibfnamefont {R.}~\bibnamefont {Yokoyama}}, \bibinfo
  {author} {\bibfnamefont {K.}~\bibnamefont {Saito}}, \bibinfo {author}
  {\bibfnamefont {K.}~\bibnamefont {Higashi}}, \bibinfo {author} {\bibfnamefont
  {N.}~\bibnamefont {Ozawa}}, \bibinfo {author} {\bibfnamefont
  {T.}~\bibnamefont {Takano}}, \bibinfo {author} {\bibfnamefont
  {Y.}~\bibnamefont {Takasu}},\ and\ \bibinfo {author} {\bibfnamefont
  {Y.}~\bibnamefont {Takahashi}},\ }\href
  {https://doi.org/10.1103/PhysRevX.14.041062} {\bibfield  {journal} {\bibinfo
  {journal} {Phys. Rev. X}\ }\textbf {\bibinfo {volume} {14}},\ \bibinfo
  {pages} {041062} (\bibinfo {year} {2024})}\BibitemShut {NoStop}%
\bibitem [{\citenamefont {Singh}\ \emph {et~al.}(2023)\citenamefont {Singh},
  \citenamefont {Bradley}, \citenamefont {Anand}, \citenamefont {Ramesh},
  \citenamefont {White},\ and\ \citenamefont {Bernien}}]{Singh2023}%
  \BibitemOpen
  \bibfield  {author} {\bibinfo {author} {\bibfnamefont {K.}~\bibnamefont
  {Singh}}, \bibinfo {author} {\bibfnamefont {C.~E.}\ \bibnamefont {Bradley}},
  \bibinfo {author} {\bibfnamefont {S.}~\bibnamefont {Anand}}, \bibinfo
  {author} {\bibfnamefont {V.}~\bibnamefont {Ramesh}}, \bibinfo {author}
  {\bibfnamefont {R.}~\bibnamefont {White}},\ and\ \bibinfo {author}
  {\bibfnamefont {H.}~\bibnamefont {Bernien}},\ }\href
  {https://doi.org/10.1126/science.ade5337} {\bibfield  {journal} {\bibinfo
  {journal} {Science}\ }\textbf {\bibinfo {volume} {380}},\ \bibinfo {pages}
  {1265} (\bibinfo {year} {2023})}\BibitemShut {NoStop}%
\bibitem [{\citenamefont {Miles}\ \emph {et~al.}(2026)\citenamefont {Miles},
  \citenamefont {Lichtman}, \citenamefont {Scott}, \citenamefont {Scott},
  \citenamefont {Norrell}, \citenamefont {Bedalov}, \citenamefont {Belknap},
  \citenamefont {Cole}, \citenamefont {Eubanks}, \citenamefont {Gillette},
  \citenamefont {Gokhale}, \citenamefont {Goldwin}, \citenamefont {Iliev},
  \citenamefont {Jones}, \citenamefont {Kuper}, \citenamefont {Mason},
  \citenamefont {Mitchell}, \citenamefont {Murphree}, \citenamefont
  {Neff-Mallon}, \citenamefont {Noel}, \citenamefont {Radnaev}, \citenamefont
  {Vinogradov},\ and\ \citenamefont {Saffman}}]{SaffmanRbCsDualSpeciesGates}%
  \BibitemOpen
  \bibfield  {author} {\bibinfo {author} {\bibfnamefont {J.}~\bibnamefont
  {Miles}}, \bibinfo {author} {\bibfnamefont {M.~T.}\ \bibnamefont {Lichtman}},
  \bibinfo {author} {\bibfnamefont {A.~M.}\ \bibnamefont {Scott}}, \bibinfo
  {author} {\bibfnamefont {J.}~\bibnamefont {Scott}}, \bibinfo {author}
  {\bibfnamefont {S.~A.}\ \bibnamefont {Norrell}}, \bibinfo {author}
  {\bibfnamefont {M.~J.}\ \bibnamefont {Bedalov}}, \bibinfo {author}
  {\bibfnamefont {D.~A.}\ \bibnamefont {Belknap}}, \bibinfo {author}
  {\bibfnamefont {D.~C.}\ \bibnamefont {Cole}}, \bibinfo {author}
  {\bibfnamefont {S.~Y.}\ \bibnamefont {Eubanks}}, \bibinfo {author}
  {\bibfnamefont {M.}~\bibnamefont {Gillette}}, \bibinfo {author}
  {\bibfnamefont {P.}~\bibnamefont {Gokhale}}, \bibinfo {author} {\bibfnamefont
  {J.}~\bibnamefont {Goldwin}}, \bibinfo {author} {\bibfnamefont
  {M.}~\bibnamefont {Iliev}}, \bibinfo {author} {\bibfnamefont {R.~A.}\
  \bibnamefont {Jones}}, \bibinfo {author} {\bibfnamefont {K.~W.}\ \bibnamefont
  {Kuper}}, \bibinfo {author} {\bibfnamefont {D.}~\bibnamefont {Mason}},
  \bibinfo {author} {\bibfnamefont {P.~T.}\ \bibnamefont {Mitchell}}, \bibinfo
  {author} {\bibfnamefont {J.~D.}\ \bibnamefont {Murphree}}, \bibinfo {author}
  {\bibfnamefont {N.~A.}\ \bibnamefont {Neff-Mallon}}, \bibinfo {author}
  {\bibfnamefont {T.~W.}\ \bibnamefont {Noel}}, \bibinfo {author}
  {\bibfnamefont {A.~G.}\ \bibnamefont {Radnaev}}, \bibinfo {author}
  {\bibfnamefont {I.~V.}\ \bibnamefont {Vinogradov}},\ and\ \bibinfo {author}
  {\bibfnamefont {M.}~\bibnamefont {Saffman}},\ }\href
  {https://doi.org/10.1103/pvjm-jxd2} {\bibfield  {journal} {\bibinfo
  {journal} {Phys. Rev. Lett.}\ }\textbf {\bibinfo {volume} {137}},\ \bibinfo
  {pages} {100601} (\bibinfo {year} {2026})}\BibitemShut {NoStop}%
\bibitem [{\citenamefont {Wang}\ \emph {et~al.}(2026)\citenamefont {Wang},
  \citenamefont {Cimmino}, \citenamefont {Wang}, \citenamefont {Lopez},
  \citenamefont {Li}, \citenamefont {Koh}, \citenamefont {Hallén},
  \citenamefont {Matthies}, \citenamefont {Yao},\ and\ \citenamefont
  {Ni}}]{Wang2026DualSpeciesStabilizerReadout}%
  \BibitemOpen
  \bibfield  {author} {\bibinfo {author} {\bibfnamefont {Y.}~\bibnamefont
  {Wang}}, \bibinfo {author} {\bibfnamefont {R.}~\bibnamefont {Cimmino}},
  \bibinfo {author} {\bibfnamefont {K.}~\bibnamefont {Wang}}, \bibinfo {author}
  {\bibfnamefont {S.}~\bibnamefont {Lopez}}, \bibinfo {author} {\bibfnamefont
  {J.}~\bibnamefont {Li}}, \bibinfo {author} {\bibfnamefont {J.~M.}\
  \bibnamefont {Koh}}, \bibinfo {author} {\bibfnamefont {J.~N.}\ \bibnamefont
  {Hallén}}, \bibinfo {author} {\bibfnamefont {A.}~\bibnamefont {Matthies}},
  \bibinfo {author} {\bibfnamefont {N.~Y.}\ \bibnamefont {Yao}},\ and\ \bibinfo
  {author} {\bibfnamefont {K.-K.}\ \bibnamefont {Ni}},\ }\href
  {https://arxiv.org/abs/2605.10924} {\  (\bibinfo {year} {2026})},\ \bibinfo
  {note} {arXiv:2605.10924},\ \Eprint {https://arxiv.org/abs/2605.10924}
  {arXiv:2605.10924 [quant-ph]} \BibitemShut {NoStop}%
\bibitem [{\citenamefont {Weber}\ \emph {et~al.}(2026)\citenamefont {Weber},
  \citenamefont {McMaster}, \citenamefont {Anderson}, \citenamefont {Tu},
  \citenamefont {Eustice}, \citenamefont {Schine}, \citenamefont {Spielman},
  \citenamefont {Porto}, \citenamefont {Rolston},\ and\ \citenamefont
  {Subhankar}}]{weber2026}%
  \BibitemOpen
  \bibfield  {author} {\bibinfo {author} {\bibfnamefont {K.}~\bibnamefont
  {Weber}}, \bibinfo {author} {\bibfnamefont {M.}~\bibnamefont {McMaster}},
  \bibinfo {author} {\bibfnamefont {M.}~\bibnamefont {Anderson}}, \bibinfo
  {author} {\bibfnamefont {J.}~\bibnamefont {Tu}}, \bibinfo {author}
  {\bibfnamefont {S.~E.}\ \bibnamefont {Eustice}}, \bibinfo {author}
  {\bibfnamefont {N.~A.}\ \bibnamefont {Schine}}, \bibinfo {author}
  {\bibfnamefont {I.~B.}\ \bibnamefont {Spielman}}, \bibinfo {author}
  {\bibfnamefont {J.~V.}\ \bibnamefont {Porto}}, \bibinfo {author}
  {\bibfnamefont {S.~L.}\ \bibnamefont {Rolston}},\ and\ \bibinfo {author}
  {\bibfnamefont {S.}~\bibnamefont {Subhankar}},\ }\href@noop {} {\  (\bibinfo
  {year} {2026})},\ \bibinfo {note} {arXiv:2608.13646},\ \Eprint
  {https://arxiv.org/abs/2608.13646} {arXiv:2608.13646 [physics.atom-ph]}
  \BibitemShut {NoStop}%
\bibitem [{\citenamefont {Jenkins}\ \emph {et~al.}(2022)\citenamefont
  {Jenkins}, \citenamefont {Lis}, \citenamefont {Senoo}, \citenamefont
  {McGrew},\ and\ \citenamefont {Kaufman}}]{Jenkins2022}%
  \BibitemOpen
  \bibfield  {author} {\bibinfo {author} {\bibfnamefont {A.}~\bibnamefont
  {Jenkins}}, \bibinfo {author} {\bibfnamefont {J.~W.}\ \bibnamefont {Lis}},
  \bibinfo {author} {\bibfnamefont {A.}~\bibnamefont {Senoo}}, \bibinfo
  {author} {\bibfnamefont {W.~F.}\ \bibnamefont {McGrew}},\ and\ \bibinfo
  {author} {\bibfnamefont {A.~M.}\ \bibnamefont {Kaufman}},\ }\href
  {https://doi.org/10.1103/PhysRevX.12.021027} {\bibfield  {journal} {\bibinfo
  {journal} {Phys. Rev. X}\ }\textbf {\bibinfo {volume} {12}},\ \bibinfo
  {pages} {021027} (\bibinfo {year} {2022})}\BibitemShut {NoStop}%
\bibitem [{\citenamefont {Ma}\ \emph {et~al.}(2022)\citenamefont {Ma},
  \citenamefont {Burgers}, \citenamefont {Liu}, \citenamefont {Wilson},
  \citenamefont {Zhang},\ and\ \citenamefont {Thompson}}]{ma2022universal}%
  \BibitemOpen
  \bibfield  {author} {\bibinfo {author} {\bibfnamefont {S.}~\bibnamefont
  {Ma}}, \bibinfo {author} {\bibfnamefont {A.~P.}\ \bibnamefont {Burgers}},
  \bibinfo {author} {\bibfnamefont {G.}~\bibnamefont {Liu}}, \bibinfo {author}
  {\bibfnamefont {J.}~\bibnamefont {Wilson}}, \bibinfo {author} {\bibfnamefont
  {B.}~\bibnamefont {Zhang}},\ and\ \bibinfo {author} {\bibfnamefont {J.~D.}\
  \bibnamefont {Thompson}},\ }\href
  {https://doi.org/10.1103/PhysRevX.12.021028} {\bibfield  {journal} {\bibinfo
  {journal} {Phys. Rev. X}\ }\textbf {\bibinfo {volume} {12}},\ \bibinfo
  {pages} {021028} (\bibinfo {year} {2022})}\BibitemShut {NoStop}%
\bibitem [{\citenamefont {Ludlow}\ \emph {et~al.}(2015)\citenamefont {Ludlow},
  \citenamefont {Boyd}, \citenamefont {Ye}, \citenamefont {Peik},\ and\
  \citenamefont {Schmidt}}]{Ludlow2015}%
  \BibitemOpen
  \bibfield  {author} {\bibinfo {author} {\bibfnamefont {A.~D.}\ \bibnamefont
  {Ludlow}}, \bibinfo {author} {\bibfnamefont {M.~M.}\ \bibnamefont {Boyd}},
  \bibinfo {author} {\bibfnamefont {J.}~\bibnamefont {Ye}}, \bibinfo {author}
  {\bibfnamefont {E.}~\bibnamefont {Peik}},\ and\ \bibinfo {author}
  {\bibfnamefont {P.~O.}\ \bibnamefont {Schmidt}},\ }\href
  {https://doi.org/10.1103/RevModPhys.87.637} {\bibfield  {journal} {\bibinfo
  {journal} {Rev. Mod. Phys.}\ }\textbf {\bibinfo {volume} {87}},\ \bibinfo
  {pages} {637} (\bibinfo {year} {2015})}\BibitemShut {NoStop}%
\bibitem [{\citenamefont {Pause}\ \emph {et~al.}(2024)\citenamefont {Pause},
  \citenamefont {Sturm}, \citenamefont {Mittenb{\"u}hler}, \citenamefont
  {Amann}, \citenamefont {Preuschoff}, \citenamefont {Sch{\"a}ffner},
  \citenamefont {Schlosser},\ and\ \citenamefont
  {Birkl}}]{Pause2024Supercharged}%
  \BibitemOpen
  \bibfield  {author} {\bibinfo {author} {\bibfnamefont {L.}~\bibnamefont
  {Pause}}, \bibinfo {author} {\bibfnamefont {L.}~\bibnamefont {Sturm}},
  \bibinfo {author} {\bibfnamefont {M.}~\bibnamefont {Mittenb{\"u}hler}},
  \bibinfo {author} {\bibfnamefont {S.}~\bibnamefont {Amann}}, \bibinfo
  {author} {\bibfnamefont {T.}~\bibnamefont {Preuschoff}}, \bibinfo {author}
  {\bibfnamefont {D.}~\bibnamefont {Sch{\"a}ffner}}, \bibinfo {author}
  {\bibfnamefont {M.}~\bibnamefont {Schlosser}},\ and\ \bibinfo {author}
  {\bibfnamefont {G.}~\bibnamefont {Birkl}},\ }\href
  {https://doi.org/10.1364/OPTICA.513551} {\bibfield  {journal} {\bibinfo
  {journal} {Optica}\ }\textbf {\bibinfo {volume} {11}},\ \bibinfo {pages}
  {222} (\bibinfo {year} {2024})}\BibitemShut {NoStop}%
\bibitem [{\citenamefont {Zeng}\ \emph {et~al.}(2026)\citenamefont {Zeng},
  \citenamefont {You}, \citenamefont {Wang}, \citenamefont {Li}, \citenamefont
  {Ji}, \citenamefont {An}, \citenamefont {Yu}, \citenamefont {Liu},
  \citenamefont {He}, \citenamefont {Gu}, \citenamefont {Mei}, \citenamefont
  {Cheng}, \citenamefont {Zhang}, \citenamefont {Lin}, \citenamefont {Wu},
  \citenamefont {Rui}, \citenamefont {Zhang}, \citenamefont {Chen},
  \citenamefont {Deng}, \citenamefont {Lu},\ and\ \citenamefont
  {Pan}}]{Zeng2026FNDR}%
  \BibitemOpen
  \bibfield  {author} {\bibinfo {author} {\bibfnamefont {X.-Z.-Q.}\
  \bibnamefont {Zeng}}, \bibinfo {author} {\bibfnamefont {C.}~\bibnamefont
  {You}}, \bibinfo {author} {\bibfnamefont {Q.-W.}\ \bibnamefont {Wang}},
  \bibinfo {author} {\bibfnamefont {Z.-F.}\ \bibnamefont {Li}}, \bibinfo
  {author} {\bibfnamefont {Y.}~\bibnamefont {Ji}}, \bibinfo {author}
  {\bibfnamefont {D.}~\bibnamefont {An}}, \bibinfo {author} {\bibfnamefont
  {C.}~\bibnamefont {Yu}}, \bibinfo {author} {\bibfnamefont {J.-R.}\
  \bibnamefont {Liu}}, \bibinfo {author} {\bibfnamefont {Z.-M.}\ \bibnamefont
  {He}}, \bibinfo {author} {\bibfnamefont {J.-R.}\ \bibnamefont {Gu}}, \bibinfo
  {author} {\bibfnamefont {Y.}~\bibnamefont {Mei}}, \bibinfo {author}
  {\bibfnamefont {H.-W.}\ \bibnamefont {Cheng}}, \bibinfo {author}
  {\bibfnamefont {Y.-C.}\ \bibnamefont {Zhang}}, \bibinfo {author}
  {\bibfnamefont {R.}~\bibnamefont {Lin}}, \bibinfo {author} {\bibfnamefont
  {Z.}~\bibnamefont {Wu}}, \bibinfo {author} {\bibfnamefont {J.}~\bibnamefont
  {Rui}}, \bibinfo {author} {\bibfnamefont {J.}~\bibnamefont {Zhang}}, \bibinfo
  {author} {\bibfnamefont {M.-C.}\ \bibnamefont {Chen}}, \bibinfo {author}
  {\bibfnamefont {Y.-H.}\ \bibnamefont {Deng}}, \bibinfo {author}
  {\bibfnamefont {C.-Y.}\ \bibnamefont {Lu}},\ and\ \bibinfo {author}
  {\bibfnamefont {J.-W.}\ \bibnamefont {Pan}},\ }\href@noop {} {\  (\bibinfo
  {year} {2026})},\ \bibinfo {note} {arXiv:2608.17189},\ \Eprint
  {https://arxiv.org/abs/2608.17189} {arXiv:2608.17189} \BibitemShut {NoStop}%
\bibitem [{\citenamefont {Chow}\ \emph {et~al.}(2024)\citenamefont {Chow},
  \citenamefont {Ng}, \citenamefont {Prakash},\ and\ \citenamefont
  {Kurtsiefer}}]{Chow2024EIT}%
  \BibitemOpen
  \bibfield  {author} {\bibinfo {author} {\bibfnamefont {C.~H.}\ \bibnamefont
  {Chow}}, \bibinfo {author} {\bibfnamefont {B.~L.}\ \bibnamefont {Ng}},
  \bibinfo {author} {\bibfnamefont {V.}~\bibnamefont {Prakash}},\ and\ \bibinfo
  {author} {\bibfnamefont {C.}~\bibnamefont {Kurtsiefer}},\ }\href
  {https://doi.org/10.1103/PhysRevResearch.6.023154} {\bibfield  {journal}
  {\bibinfo  {journal} {Phys. Rev. Res.}\ }\textbf {\bibinfo {volume} {6}},\
  \bibinfo {pages} {023154} (\bibinfo {year} {2024})}\BibitemShut {NoStop}%
\bibitem [{\citenamefont {Qiu}\ \emph {et~al.}(2026)\citenamefont {Qiu},
  \citenamefont {{\ifmmode \check{S}\else \v{S}\fi{}}umarac}, \citenamefont
  {Niu}, \citenamefont {Tsesses}, \citenamefont {Wassaf}, \citenamefont
  {Spierings}, \citenamefont {Chen}, \citenamefont {Uysal}, \citenamefont
  {Bartlett}, \citenamefont {Menssen}, \citenamefont {Lukin},\ and\
  \citenamefont {Vuleti{\ifmmode \acute{c}\else \'{c}\fi{}}}}]{Qiu2025EIT}%
  \BibitemOpen
  \bibfield  {author} {\bibinfo {author} {\bibfnamefont {E.~H.}\ \bibnamefont
  {Qiu}}, \bibinfo {author} {\bibfnamefont {T.}~\bibnamefont {{\ifmmode
  \check{S}\else \v{S}\fi{}}umarac}}, \bibinfo {author} {\bibfnamefont
  {P.}~\bibnamefont {Niu}}, \bibinfo {author} {\bibfnamefont {S.}~\bibnamefont
  {Tsesses}}, \bibinfo {author} {\bibfnamefont {F.}~\bibnamefont {Wassaf}},
  \bibinfo {author} {\bibfnamefont {D.~C.}\ \bibnamefont {Spierings}}, \bibinfo
  {author} {\bibfnamefont {M.-W.}\ \bibnamefont {Chen}}, \bibinfo {author}
  {\bibfnamefont {M.~T.}\ \bibnamefont {Uysal}}, \bibinfo {author}
  {\bibfnamefont {A.}~\bibnamefont {Bartlett}}, \bibinfo {author}
  {\bibfnamefont {A.~J.}\ \bibnamefont {Menssen}}, \bibinfo {author}
  {\bibfnamefont {M.~D.}\ \bibnamefont {Lukin}},\ and\ \bibinfo {author}
  {\bibfnamefont {V.}~\bibnamefont {Vuleti{\ifmmode \acute{c}\else
  \'{c}\fi{}}}},\ }\href {https://doi.org/10.1103/fd15-4g1n} {\bibfield
  {journal} {\bibinfo  {journal} {PRX Quantum}\ }\textbf {\bibinfo {volume}
  {7}},\ \bibinfo {pages} {020358} (\bibinfo {year} {2026})}\BibitemShut
  {NoStop}%
\bibitem [{\citenamefont {Kawasaki}\ \emph {et~al.}(2015)\citenamefont
  {Kawasaki}, \citenamefont {Braverman}, \citenamefont {Yu},\ and\
  \citenamefont {Vuleti{\'c}}}]{Kawasaki2015}%
  \BibitemOpen
  \bibfield  {author} {\bibinfo {author} {\bibfnamefont {A.}~\bibnamefont
  {Kawasaki}}, \bibinfo {author} {\bibfnamefont {B.}~\bibnamefont {Braverman}},
  \bibinfo {author} {\bibfnamefont {Q.}~\bibnamefont {Yu}},\ and\ \bibinfo
  {author} {\bibfnamefont {V.}~\bibnamefont {Vuleti{\'c}}},\ }\href
  {https://doi.org/10.1088/0953-4075/48/15/155302} {\bibfield  {journal}
  {\bibinfo  {journal} {J. Phys. B: At. Mol. Opt. Phys.}\ }\textbf {\bibinfo
  {volume} {48}},\ \bibinfo {pages} {155302} (\bibinfo {year}
  {2015})}\BibitemShut {NoStop}%
\bibitem [{\citenamefont {Klostermann}\ \emph {et~al.}(2022)\citenamefont
  {Klostermann}, \citenamefont {Cabrera}, \citenamefont {von Raven},
  \citenamefont {Wienand}, \citenamefont {Schweizer}, \citenamefont {Bloch},\
  and\ \citenamefont {Aidelsburger}}]{Klostermann2022}%
  \BibitemOpen
  \bibfield  {author} {\bibinfo {author} {\bibfnamefont {T.}~\bibnamefont
  {Klostermann}}, \bibinfo {author} {\bibfnamefont {C.~R.}\ \bibnamefont
  {Cabrera}}, \bibinfo {author} {\bibfnamefont {H.}~\bibnamefont {von Raven}},
  \bibinfo {author} {\bibfnamefont {J.~F.}\ \bibnamefont {Wienand}}, \bibinfo
  {author} {\bibfnamefont {C.}~\bibnamefont {Schweizer}}, \bibinfo {author}
  {\bibfnamefont {I.}~\bibnamefont {Bloch}},\ and\ \bibinfo {author}
  {\bibfnamefont {M.}~\bibnamefont {Aidelsburger}},\ }\href
  {https://doi.org/10.1103/PhysRevA.105.043319} {\bibfield  {journal} {\bibinfo
   {journal} {Phys. Rev. A}\ }\textbf {\bibinfo {volume} {105}},\ \bibinfo
  {pages} {043319} (\bibinfo {year} {2022})}\BibitemShut {NoStop}%
\bibitem [{Supplementary methods()}]{SM}%
  \BibitemOpen
  Supplementary methods,\ \href@noop {} {}\bibinfo {note} {Materials and
  methods are available as supplementary materials.}\BibitemShut {Stop}%
\bibitem [{\citenamefont {Song}\ \emph {et~al.}(2026)\citenamefont {Song},
  \citenamefont {Kim}, \citenamefont {Han}, \citenamefont {Oh},\ and\
  \citenamefont {Mun}}]{Song2026YbImaging}%
  \BibitemOpen
  \bibfield  {author} {\bibinfo {author} {\bibfnamefont {Y.}~\bibnamefont
  {Song}}, \bibinfo {author} {\bibfnamefont {K.}~\bibnamefont {Kim}}, \bibinfo
  {author} {\bibfnamefont {J.~H.}\ \bibnamefont {Han}}, \bibinfo {author}
  {\bibfnamefont {S.}~\bibnamefont {Oh}},\ and\ \bibinfo {author}
  {\bibfnamefont {J.}~\bibnamefont {Mun}},\ }\href
  {https://arxiv.org/abs/2603.27498} {\  (\bibinfo {year} {2026})},\ \bibinfo
  {note} {arXiv:2603.27498},\ \Eprint {https://arxiv.org/abs/2603.27498}
  {arXiv:2603.27498 [physics.atom-ph]} \BibitemShut {NoStop}%
\bibitem [{\citenamefont {Bluvstein}\ \emph {et~al.}(2026)\citenamefont
  {Bluvstein}, \citenamefont {Geim}, \citenamefont {Li}, \citenamefont
  {Evered}, \citenamefont {Bonilla~Ataides}, \citenamefont {Baranes},
  \citenamefont {Gu}, \citenamefont {Manovitz}, \citenamefont {Xu},
  \citenamefont {Kalinowski}, \citenamefont {Majidy}, \citenamefont {Kokail},
  \citenamefont {Maskara}, \citenamefont {Trapp}, \citenamefont {Stewart},
  \citenamefont {Hollerith}, \citenamefont {Zhou}, \citenamefont {Gullans},
  \citenamefont {Yelin}, \citenamefont {Greiner}, \citenamefont {Vuleti{\'c}},
  \citenamefont {Cain},\ and\ \citenamefont {Lukin}}]{Bluvstein2025}%
  \BibitemOpen
  \bibfield  {author} {\bibinfo {author} {\bibfnamefont {D.}~\bibnamefont
  {Bluvstein}}, \bibinfo {author} {\bibfnamefont {A.~A.}\ \bibnamefont {Geim}},
  \bibinfo {author} {\bibfnamefont {S.~H.}\ \bibnamefont {Li}}, \bibinfo
  {author} {\bibfnamefont {S.~J.}\ \bibnamefont {Evered}}, \bibinfo {author}
  {\bibfnamefont {J.~P.}\ \bibnamefont {Bonilla~Ataides}}, \bibinfo {author}
  {\bibfnamefont {G.}~\bibnamefont {Baranes}}, \bibinfo {author} {\bibfnamefont
  {A.}~\bibnamefont {Gu}}, \bibinfo {author} {\bibfnamefont {T.}~\bibnamefont
  {Manovitz}}, \bibinfo {author} {\bibfnamefont {M.}~\bibnamefont {Xu}},
  \bibinfo {author} {\bibfnamefont {M.}~\bibnamefont {Kalinowski}}, \bibinfo
  {author} {\bibfnamefont {S.}~\bibnamefont {Majidy}}, \bibinfo {author}
  {\bibfnamefont {C.}~\bibnamefont {Kokail}}, \bibinfo {author} {\bibfnamefont
  {N.}~\bibnamefont {Maskara}}, \bibinfo {author} {\bibfnamefont {E.~C.}\
  \bibnamefont {Trapp}}, \bibinfo {author} {\bibfnamefont {L.~M.}\ \bibnamefont
  {Stewart}}, \bibinfo {author} {\bibfnamefont {S.}~\bibnamefont {Hollerith}},
  \bibinfo {author} {\bibfnamefont {H.}~\bibnamefont {Zhou}}, \bibinfo {author}
  {\bibfnamefont {M.~J.}\ \bibnamefont {Gullans}}, \bibinfo {author}
  {\bibfnamefont {S.~F.}\ \bibnamefont {Yelin}}, \bibinfo {author}
  {\bibfnamefont {M.}~\bibnamefont {Greiner}}, \bibinfo {author} {\bibfnamefont
  {V.}~\bibnamefont {Vuleti{\'c}}}, \bibinfo {author} {\bibfnamefont
  {M.}~\bibnamefont {Cain}},\ and\ \bibinfo {author} {\bibfnamefont {M.~D.}\
  \bibnamefont {Lukin}},\ }\href {https://doi.org/10.1038/s41586-025-09848-5}
  {\bibfield  {journal} {\bibinfo  {journal} {Nature}\ }\textbf {\bibinfo
  {volume} {649}},\ \bibinfo {pages} {39} (\bibinfo {year} {2026})},\ \bibinfo
  {note} {arXiv:2506.20661},\ \Eprint {https://arxiv.org/abs/2506.20661}
  {arXiv:2506.20661} \BibitemShut {NoStop}%
\bibitem [{\citenamefont {Gr{\"u}nzweig}\ \emph {et~al.}(2010)\citenamefont
  {Gr{\"u}nzweig}, \citenamefont {Hilliard}, \citenamefont {McGovern},\ and\
  \citenamefont {Andersen}}]{Grunzweig2010}%
  \BibitemOpen
  \bibfield  {author} {\bibinfo {author} {\bibfnamefont {T.}~\bibnamefont
  {Gr{\"u}nzweig}}, \bibinfo {author} {\bibfnamefont {A.}~\bibnamefont
  {Hilliard}}, \bibinfo {author} {\bibfnamefont {M.}~\bibnamefont {McGovern}},\
  and\ \bibinfo {author} {\bibfnamefont {M.~F.}\ \bibnamefont {Andersen}},\
  }\href {https://doi.org/10.1038/nphys1778} {\bibfield  {journal} {\bibinfo
  {journal} {Nat. Phys.}\ }\textbf {\bibinfo {volume} {6}},\ \bibinfo {pages}
  {951} (\bibinfo {year} {2010})}\BibitemShut {NoStop}%
\bibitem [{\citenamefont {Brown}\ \emph {et~al.}(2019)\citenamefont {Brown},
  \citenamefont {Thiele}, \citenamefont {Kiehl}, \citenamefont {Hsu},\ and\
  \citenamefont {Regal}}]{Brown2019}%
  \BibitemOpen
  \bibfield  {author} {\bibinfo {author} {\bibfnamefont {M.~O.}\ \bibnamefont
  {Brown}}, \bibinfo {author} {\bibfnamefont {T.}~\bibnamefont {Thiele}},
  \bibinfo {author} {\bibfnamefont {C.}~\bibnamefont {Kiehl}}, \bibinfo
  {author} {\bibfnamefont {T.-W.}\ \bibnamefont {Hsu}},\ and\ \bibinfo {author}
  {\bibfnamefont {C.~A.}\ \bibnamefont {Regal}},\ }\href
  {https://doi.org/10.1103/PhysRevX.9.011057} {\bibfield  {journal} {\bibinfo
  {journal} {Phys. Rev. X}\ }\textbf {\bibinfo {volume} {9}},\ \bibinfo {pages}
  {011057} (\bibinfo {year} {2019})}\BibitemShut {NoStop}%
\bibitem [{\citenamefont {Morigi}\ \emph {et~al.}(2000)\citenamefont {Morigi},
  \citenamefont {Eschner},\ and\ \citenamefont {Keitel}}]{Morigi2000EIT}%
  \BibitemOpen
  \bibfield  {author} {\bibinfo {author} {\bibfnamefont {G.}~\bibnamefont
  {Morigi}}, \bibinfo {author} {\bibfnamefont {J.}~\bibnamefont {Eschner}},\
  and\ \bibinfo {author} {\bibfnamefont {C.~H.}\ \bibnamefont {Keitel}},\
  }\href {https://doi.org/10.1103/PhysRevLett.85.4458} {\bibfield  {journal}
  {\bibinfo  {journal} {Phys. Rev. Lett.}\ }\textbf {\bibinfo {volume} {85}},\
  \bibinfo {pages} {4458} (\bibinfo {year} {2000})}\BibitemShut {NoStop}%
\bibitem [{\citenamefont {Saffman}\ and\ \citenamefont
  {M{\o}lmer}(2009)}]{Saffman2009}%
  \BibitemOpen
  \bibfield  {author} {\bibinfo {author} {\bibfnamefont {M.}~\bibnamefont
  {Saffman}}\ and\ \bibinfo {author} {\bibfnamefont {K.}~\bibnamefont
  {M{\o}lmer}},\ }\href {https://doi.org/10.1103/PhysRevLett.102.240502}
  {\bibfield  {journal} {\bibinfo  {journal} {Phys. Rev. Lett.}\ }\textbf
  {\bibinfo {volume} {102}},\ \bibinfo {pages} {240502} (\bibinfo {year}
  {2009})}\BibitemShut {NoStop}%
\bibitem [{\citenamefont {Petrosyan}\ \emph {et~al.}(2024)\citenamefont
  {Petrosyan}, \citenamefont {Norrell}, \citenamefont {Poole},\ and\
  \citenamefont {Saffman}}]{Petrosyan2024DualSpecies}%
  \BibitemOpen
  \bibfield  {author} {\bibinfo {author} {\bibfnamefont {D.}~\bibnamefont
  {Petrosyan}}, \bibinfo {author} {\bibfnamefont {S.}~\bibnamefont {Norrell}},
  \bibinfo {author} {\bibfnamefont {C.}~\bibnamefont {Poole}},\ and\ \bibinfo
  {author} {\bibfnamefont {M.}~\bibnamefont {Saffman}},\ }\href
  {https://doi.org/10.1103/PhysRevA.110.042404} {\bibfield  {journal} {\bibinfo
   {journal} {Phys. Rev. A}\ }\textbf {\bibinfo {volume} {110}},\ \bibinfo
  {pages} {042404} (\bibinfo {year} {2024})}\BibitemShut {NoStop}%
\bibitem [{\citenamefont {Peper}\ \emph {et~al.}(2025)\citenamefont {Peper},
  \citenamefont {Li}, \citenamefont {Knapp}, \citenamefont {Bileska},
  \citenamefont {Ma}, \citenamefont {Liu}, \citenamefont {Peng}, \citenamefont
  {Zhang}, \citenamefont {Horvath}, \citenamefont {Burgers},\ and\
  \citenamefont {Thompson}}]{Peper2025}%
  \BibitemOpen
  \bibfield  {author} {\bibinfo {author} {\bibfnamefont {M.}~\bibnamefont
  {Peper}}, \bibinfo {author} {\bibfnamefont {Y.}~\bibnamefont {Li}}, \bibinfo
  {author} {\bibfnamefont {D.~Y.}\ \bibnamefont {Knapp}}, \bibinfo {author}
  {\bibfnamefont {M.}~\bibnamefont {Bileska}}, \bibinfo {author} {\bibfnamefont
  {S.}~\bibnamefont {Ma}}, \bibinfo {author} {\bibfnamefont {G.}~\bibnamefont
  {Liu}}, \bibinfo {author} {\bibfnamefont {P.}~\bibnamefont {Peng}}, \bibinfo
  {author} {\bibfnamefont {B.}~\bibnamefont {Zhang}}, \bibinfo {author}
  {\bibfnamefont {S.~P.}\ \bibnamefont {Horvath}}, \bibinfo {author}
  {\bibfnamefont {A.~P.}\ \bibnamefont {Burgers}},\ and\ \bibinfo {author}
  {\bibfnamefont {J.~D.}\ \bibnamefont {Thompson}},\ }\href
  {https://doi.org/10.1103/PhysRevX.15.011009} {\bibfield  {journal} {\bibinfo
  {journal} {Phys. Rev. X}\ }\textbf {\bibinfo {volume} {15}},\ \bibinfo
  {pages} {011009} (\bibinfo {year} {2025})}\BibitemShut {NoStop}%
\bibitem [{\citenamefont {Pecorari}\ \emph {et~al.}(2025)\citenamefont
  {Pecorari}, \citenamefont {Jandura},\ and\ \citenamefont
  {Pupillo}}]{Pecorari2025LowDepth}%
  \BibitemOpen
  \bibfield  {author} {\bibinfo {author} {\bibfnamefont {L.}~\bibnamefont
  {Pecorari}}, \bibinfo {author} {\bibfnamefont {S.}~\bibnamefont {Jandura}},\
  and\ \bibinfo {author} {\bibfnamefont {G.}~\bibnamefont {Pupillo}},\ }\href
  {https://doi.org/10.1103/yj1m-wj7f} {\bibfield  {journal} {\bibinfo
  {journal} {Phys. Rev. Lett.}\ }\textbf {\bibinfo {volume} {135}},\ \bibinfo
  {pages} {240602} (\bibinfo {year} {2025})}\BibitemShut {NoStop}%
\bibitem [{\citenamefont {Locher}\ \emph {et~al.}(2026)\citenamefont {Locher},
  \citenamefont {Old}, \citenamefont {Brechtelsbauer}, \citenamefont
  {Holschbach}, \citenamefont {B{\"u}chler}, \citenamefont {Weber},\ and\
  \citenamefont {M{\"u}ller}}]{Locher2026MultiqubitQEC}%
  \BibitemOpen
  \bibfield  {author} {\bibinfo {author} {\bibfnamefont {D.~F.}\ \bibnamefont
  {Locher}}, \bibinfo {author} {\bibfnamefont {J.}~\bibnamefont {Old}},
  \bibinfo {author} {\bibfnamefont {K.}~\bibnamefont {Brechtelsbauer}},
  \bibinfo {author} {\bibfnamefont {J.}~\bibnamefont {Holschbach}}, \bibinfo
  {author} {\bibfnamefont {H.~P.}\ \bibnamefont {B{\"u}chler}}, \bibinfo
  {author} {\bibfnamefont {S.}~\bibnamefont {Weber}},\ and\ \bibinfo {author}
  {\bibfnamefont {M.}~\bibnamefont {M{\"u}ller}},\ }\href
  {https://doi.org/10.1103/j8fm-24cf} {\bibfield  {journal} {\bibinfo
  {journal} {PRX Quantum}\ }\textbf {\bibinfo {volume} {7}},\ \bibinfo {pages}
  {020354} (\bibinfo {year} {2026})}\BibitemShut {NoStop}%
\bibitem [{\citenamefont {Breuckmann}\ and\ \citenamefont
  {Eberhardt}(2021)}]{Breuckmann2021}%
  \BibitemOpen
  \bibfield  {author} {\bibinfo {author} {\bibfnamefont {N.~P.}\ \bibnamefont
  {Breuckmann}}\ and\ \bibinfo {author} {\bibfnamefont {J.~N.}\ \bibnamefont
  {Eberhardt}},\ }\href {https://doi.org/10.1103/PRXQuantum.2.040101}
  {\bibfield  {journal} {\bibinfo  {journal} {PRX Quantum}\ }\textbf {\bibinfo
  {volume} {2}},\ \bibinfo {pages} {040101} (\bibinfo {year}
  {2021})}\BibitemShut {NoStop}%
\bibitem [{\citenamefont {Warman}\ \emph {et~al.}(2025)\citenamefont {Warman},
  \citenamefont {Yang}, \citenamefont {Tiwari}, \citenamefont {Pichler},\ and\
  \citenamefont {Sch{\"a}fer-Nameki}}]{Warman2025}%
  \BibitemOpen
  \bibfield  {author} {\bibinfo {author} {\bibfnamefont {A.}~\bibnamefont
  {Warman}}, \bibinfo {author} {\bibfnamefont {F.}~\bibnamefont {Yang}},
  \bibinfo {author} {\bibfnamefont {A.}~\bibnamefont {Tiwari}}, \bibinfo
  {author} {\bibfnamefont {H.}~\bibnamefont {Pichler}},\ and\ \bibinfo {author}
  {\bibfnamefont {S.}~\bibnamefont {Sch{\"a}fer-Nameki}},\ }\href
  {https://doi.org/10.1103/249m-m8wq} {\bibfield  {journal} {\bibinfo
  {journal} {Phys. Rev. Lett.}\ }\textbf {\bibinfo {volume} {135}},\ \bibinfo
  {pages} {206503} (\bibinfo {year} {2025})}\BibitemShut {NoStop}%
\bibitem [{\citenamefont {Rosenband}\ \emph {et~al.}(2008)\citenamefont
  {Rosenband}, \citenamefont {Hume}, \citenamefont {Schmidt}, \citenamefont
  {Chou}, \citenamefont {Brusch}, \citenamefont {Lorini}, \citenamefont
  {Oskay}, \citenamefont {Drullinger}, \citenamefont {Fortier}, \citenamefont
  {Stalnaker}, \citenamefont {Diddams}, \citenamefont {Swann}, \citenamefont
  {Newbury}, \citenamefont {Itano}, \citenamefont {Wineland},\ and\
  \citenamefont {Bergquist}}]{Rosenband2008}%
  \BibitemOpen
  \bibfield  {author} {\bibinfo {author} {\bibfnamefont {T.}~\bibnamefont
  {Rosenband}}, \bibinfo {author} {\bibfnamefont {D.~B.}\ \bibnamefont {Hume}},
  \bibinfo {author} {\bibfnamefont {P.~O.}\ \bibnamefont {Schmidt}}, \bibinfo
  {author} {\bibfnamefont {C.~W.}\ \bibnamefont {Chou}}, \bibinfo {author}
  {\bibfnamefont {A.}~\bibnamefont {Brusch}}, \bibinfo {author} {\bibfnamefont
  {L.}~\bibnamefont {Lorini}}, \bibinfo {author} {\bibfnamefont {W.~H.}\
  \bibnamefont {Oskay}}, \bibinfo {author} {\bibfnamefont {R.~E.}\ \bibnamefont
  {Drullinger}}, \bibinfo {author} {\bibfnamefont {T.~M.}\ \bibnamefont
  {Fortier}}, \bibinfo {author} {\bibfnamefont {J.~E.}\ \bibnamefont
  {Stalnaker}}, \bibinfo {author} {\bibfnamefont {S.~A.}\ \bibnamefont
  {Diddams}}, \bibinfo {author} {\bibfnamefont {W.~C.}\ \bibnamefont {Swann}},
  \bibinfo {author} {\bibfnamefont {N.~R.}\ \bibnamefont {Newbury}}, \bibinfo
  {author} {\bibfnamefont {W.~M.}\ \bibnamefont {Itano}}, \bibinfo {author}
  {\bibfnamefont {D.~J.}\ \bibnamefont {Wineland}},\ and\ \bibinfo {author}
  {\bibfnamefont {J.~C.}\ \bibnamefont {Bergquist}},\ }\href
  {https://doi.org/10.1126/science.1154622} {\bibfield  {journal} {\bibinfo
  {journal} {Science}\ }\textbf {\bibinfo {volume} {319}},\ \bibinfo {pages}
  {1808} (\bibinfo {year} {2008})}\BibitemShut {NoStop}%
\bibitem [{\citenamefont {Borregaard}\ and\ \citenamefont
  {S{\o}rensen}(2013)}]{Borregaard2013}%
  \BibitemOpen
  \bibfield  {author} {\bibinfo {author} {\bibfnamefont {J.}~\bibnamefont
  {Borregaard}}\ and\ \bibinfo {author} {\bibfnamefont {A.~S.}\ \bibnamefont
  {S{\o}rensen}},\ }\href {https://doi.org/10.1103/PhysRevLett.111.090802}
  {\bibfield  {journal} {\bibinfo  {journal} {Phys. Rev. Lett.}\ }\textbf
  {\bibinfo {volume} {111}},\ \bibinfo {pages} {090802} (\bibinfo {year}
  {2013})}\BibitemShut {NoStop}%
\bibitem [{\citenamefont {Shaw}\ \emph {et~al.}(2024)\citenamefont {Shaw},
  \citenamefont {Finkelstein}, \citenamefont {Tsai}, \citenamefont {Scholl},
  \citenamefont {Yoon}, \citenamefont {Choi},\ and\ \citenamefont
  {Endres}}]{Shaw2024MultiEnsemble}%
  \BibitemOpen
  \bibfield  {author} {\bibinfo {author} {\bibfnamefont {A.~L.}\ \bibnamefont
  {Shaw}}, \bibinfo {author} {\bibfnamefont {R.}~\bibnamefont {Finkelstein}},
  \bibinfo {author} {\bibfnamefont {R.~B.-S.}\ \bibnamefont {Tsai}}, \bibinfo
  {author} {\bibfnamefont {P.}~\bibnamefont {Scholl}}, \bibinfo {author}
  {\bibfnamefont {T.~H.}\ \bibnamefont {Yoon}}, \bibinfo {author}
  {\bibfnamefont {J.}~\bibnamefont {Choi}},\ and\ \bibinfo {author}
  {\bibfnamefont {M.}~\bibnamefont {Endres}},\ }\href
  {https://doi.org/10.1038/s41567-023-02323-w} {\bibfield  {journal} {\bibinfo
  {journal} {Nat. Phys.}\ }\textbf {\bibinfo {volume} {20}},\ \bibinfo {pages}
  {195} (\bibinfo {year} {2024})}\BibitemShut {NoStop}%
\bibitem [{\citenamefont {Schioppo}\ \emph {et~al.}(2017)\citenamefont
  {Schioppo}, \citenamefont {Brown}, \citenamefont {McGrew}, \citenamefont
  {Hinkley}, \citenamefont {Fasano}, \citenamefont {Beloy}, \citenamefont
  {Yoon}, \citenamefont {Milani}, \citenamefont {Nicolodi}, \citenamefont
  {Sherman}, \citenamefont {Phillips}, \citenamefont {Oates},\ and\
  \citenamefont {Ludlow}}]{Schioppo2017}%
  \BibitemOpen
  \bibfield  {author} {\bibinfo {author} {\bibfnamefont {M.}~\bibnamefont
  {Schioppo}}, \bibinfo {author} {\bibfnamefont {R.~C.}\ \bibnamefont {Brown}},
  \bibinfo {author} {\bibfnamefont {W.~F.}\ \bibnamefont {McGrew}}, \bibinfo
  {author} {\bibfnamefont {N.}~\bibnamefont {Hinkley}}, \bibinfo {author}
  {\bibfnamefont {R.~J.}\ \bibnamefont {Fasano}}, \bibinfo {author}
  {\bibfnamefont {K.}~\bibnamefont {Beloy}}, \bibinfo {author} {\bibfnamefont
  {T.~H.}\ \bibnamefont {Yoon}}, \bibinfo {author} {\bibfnamefont
  {G.}~\bibnamefont {Milani}}, \bibinfo {author} {\bibfnamefont
  {D.}~\bibnamefont {Nicolodi}}, \bibinfo {author} {\bibfnamefont {J.~A.}\
  \bibnamefont {Sherman}}, \bibinfo {author} {\bibfnamefont {N.~B.}\
  \bibnamefont {Phillips}}, \bibinfo {author} {\bibfnamefont {C.~W.}\
  \bibnamefont {Oates}},\ and\ \bibinfo {author} {\bibfnamefont {A.~D.}\
  \bibnamefont {Ludlow}},\ }\href {https://doi.org/10.1038/nphoton.2016.231}
  {\bibfield  {journal} {\bibinfo  {journal} {Nat. Photonics}\ }\textbf
  {\bibinfo {volume} {11}},\ \bibinfo {pages} {48} (\bibinfo {year}
  {2017})}\BibitemShut {NoStop}%
\bibitem [{\citenamefont {Kessler}\ \emph {et~al.}(2014)\citenamefont
  {Kessler}, \citenamefont {Lovchinsky}, \citenamefont {Sushkov},\ and\
  \citenamefont {Lukin}}]{Kessler2014QECMetrology}%
  \BibitemOpen
  \bibfield  {author} {\bibinfo {author} {\bibfnamefont {E.~M.}\ \bibnamefont
  {Kessler}}, \bibinfo {author} {\bibfnamefont {I.}~\bibnamefont {Lovchinsky}},
  \bibinfo {author} {\bibfnamefont {A.~O.}\ \bibnamefont {Sushkov}},\ and\
  \bibinfo {author} {\bibfnamefont {M.~D.}\ \bibnamefont {Lukin}},\ }\href
  {https://doi.org/10.1103/PhysRevLett.112.150802} {\bibfield  {journal}
  {\bibinfo  {journal} {Phys. Rev. Lett.}\ }\textbf {\bibinfo {volume} {112}},\
  \bibinfo {pages} {150802} (\bibinfo {year} {2014})}\BibitemShut {NoStop}%
\bibitem [{\citenamefont {Arrad}\ \emph {et~al.}(2014)\citenamefont {Arrad},
  \citenamefont {Vinkler}, \citenamefont {Aharonov},\ and\ \citenamefont
  {Retzker}}]{Arrad2014QECSensing}%
  \BibitemOpen
  \bibfield  {author} {\bibinfo {author} {\bibfnamefont {G.}~\bibnamefont
  {Arrad}}, \bibinfo {author} {\bibfnamefont {Y.}~\bibnamefont {Vinkler}},
  \bibinfo {author} {\bibfnamefont {D.}~\bibnamefont {Aharonov}},\ and\
  \bibinfo {author} {\bibfnamefont {A.}~\bibnamefont {Retzker}},\ }\href
  {https://doi.org/10.1103/PhysRevLett.112.150801} {\bibfield  {journal}
  {\bibinfo  {journal} {Phys. Rev. Lett.}\ }\textbf {\bibinfo {volume} {112}},\
  \bibinfo {pages} {150801} (\bibinfo {year} {2014})}\BibitemShut {NoStop}%
\bibitem [{\citenamefont {Cao}\ \emph {et~al.}(2024)\citenamefont {Cao},
  \citenamefont {Eckner}, \citenamefont {Yelin}, \citenamefont {Young},
  \citenamefont {Jandura}, \citenamefont {Yan}, \citenamefont {Kim},
  \citenamefont {Pupillo}, \citenamefont {Ye}, \citenamefont {Darkwah~Oppong},\
  and\ \citenamefont {Kaufman}}]{Cao2024CatClock}%
  \BibitemOpen
  \bibfield  {author} {\bibinfo {author} {\bibfnamefont {A.}~\bibnamefont
  {Cao}}, \bibinfo {author} {\bibfnamefont {W.~J.}\ \bibnamefont {Eckner}},
  \bibinfo {author} {\bibfnamefont {T.~L.}\ \bibnamefont {Yelin}}, \bibinfo
  {author} {\bibfnamefont {A.~W.}\ \bibnamefont {Young}}, \bibinfo {author}
  {\bibfnamefont {S.}~\bibnamefont {Jandura}}, \bibinfo {author} {\bibfnamefont
  {L.}~\bibnamefont {Yan}}, \bibinfo {author} {\bibfnamefont {K.}~\bibnamefont
  {Kim}}, \bibinfo {author} {\bibfnamefont {G.}~\bibnamefont {Pupillo}},
  \bibinfo {author} {\bibfnamefont {J.}~\bibnamefont {Ye}}, \bibinfo {author}
  {\bibfnamefont {N.}~\bibnamefont {Darkwah~Oppong}},\ and\ \bibinfo {author}
  {\bibfnamefont {A.~M.}\ \bibnamefont {Kaufman}},\ }\href
  {https://doi.org/10.1038/s41586-024-07913-z} {\bibfield  {journal} {\bibinfo
  {journal} {Nature}\ }\textbf {\bibinfo {volume} {634}},\ \bibinfo {pages}
  {315} (\bibinfo {year} {2024})}\BibitemShut {NoStop}%
\bibitem [{\citenamefont {Kaubruegger}\ \emph {et~al.}(2021)\citenamefont
  {Kaubruegger}, \citenamefont {Vasilyev}, \citenamefont {Schulte},
  \citenamefont {Hammerer},\ and\ \citenamefont
  {Zoller}}]{Kaubruegger2021VariationalClocks}%
  \BibitemOpen
  \bibfield  {author} {\bibinfo {author} {\bibfnamefont {R.}~\bibnamefont
  {Kaubruegger}}, \bibinfo {author} {\bibfnamefont {D.~V.}\ \bibnamefont
  {Vasilyev}}, \bibinfo {author} {\bibfnamefont {M.}~\bibnamefont {Schulte}},
  \bibinfo {author} {\bibfnamefont {K.}~\bibnamefont {Hammerer}},\ and\
  \bibinfo {author} {\bibfnamefont {P.}~\bibnamefont {Zoller}},\ }\href
  {https://doi.org/10.1103/PhysRevX.11.041045} {\bibfield  {journal} {\bibinfo
  {journal} {Phys. Rev. X}\ }\textbf {\bibinfo {volume} {11}},\ \bibinfo
  {pages} {041045} (\bibinfo {year} {2021})}\BibitemShut {NoStop}%
\bibitem [{\citenamefont {Allen}\ \emph {et~al.}(2025)\citenamefont {Allen},
  \citenamefont {Machado}, \citenamefont {Chuang}, \citenamefont {Huang},\ and\
  \citenamefont {Choi}}]{Allen2025QCSensing}%
  \BibitemOpen
  \bibfield  {author} {\bibinfo {author} {\bibfnamefont {R.~R.}\ \bibnamefont
  {Allen}}, \bibinfo {author} {\bibfnamefont {F.}~\bibnamefont {Machado}},
  \bibinfo {author} {\bibfnamefont {I.~L.}\ \bibnamefont {Chuang}}, \bibinfo
  {author} {\bibfnamefont {H.-Y.}\ \bibnamefont {Huang}},\ and\ \bibinfo
  {author} {\bibfnamefont {S.}~\bibnamefont {Choi}},\ }\href@noop {} {\
  (\bibinfo {year} {2025})},\ \bibinfo {note} {arXiv:2501.07625},\ \Eprint
  {https://arxiv.org/abs/2501.07625} {arXiv:2501.07625} \BibitemShut {NoStop}%
\bibitem [{\citenamefont {Matthies}\ \emph {et~al.}(2024)\citenamefont
  {Matthies}, \citenamefont {Mortlock}, \citenamefont {McArd}, \citenamefont
  {Raghuram}, \citenamefont {Innes}, \citenamefont {Gregory}, \citenamefont
  {Bromley},\ and\ \citenamefont {Cornish}}]{matthies2024}%
  \BibitemOpen
  \bibfield  {author} {\bibinfo {author} {\bibfnamefont {A.~J.}\ \bibnamefont
  {Matthies}}, \bibinfo {author} {\bibfnamefont {J.~M.}\ \bibnamefont
  {Mortlock}}, \bibinfo {author} {\bibfnamefont {L.~A.}\ \bibnamefont {McArd}},
  \bibinfo {author} {\bibfnamefont {A.~P.}\ \bibnamefont {Raghuram}}, \bibinfo
  {author} {\bibfnamefont {A.~D.}\ \bibnamefont {Innes}}, \bibinfo {author}
  {\bibfnamefont {P.~D.}\ \bibnamefont {Gregory}}, \bibinfo {author}
  {\bibfnamefont {S.~L.}\ \bibnamefont {Bromley}},\ and\ \bibinfo {author}
  {\bibfnamefont {S.~L.}\ \bibnamefont {Cornish}},\ }\href
  {https://doi.org/10.1103/PhysRevA.109.023321} {\bibfield  {journal} {\bibinfo
   {journal} {\pra}\ }\textbf {\bibinfo {volume} {109}},\ \bibinfo {pages}
  {023321} (\bibinfo {year} {2024})}\BibitemShut {NoStop}%
\bibitem [{\citenamefont {Christen}\ \emph {et~al.}(2025)\citenamefont
  {Christen}, \citenamefont {Panuski}, \citenamefont {Propson},\ and\
  \citenamefont {Englund}}]{christen2025}%
  \BibitemOpen
  \bibfield  {author} {\bibinfo {author} {\bibfnamefont {I.}~\bibnamefont
  {Christen}}, \bibinfo {author} {\bibfnamefont {C.}~\bibnamefont {Panuski}},
  \bibinfo {author} {\bibfnamefont {T.}~\bibnamefont {Propson}},\ and\ \bibinfo
  {author} {\bibfnamefont {D.}~\bibnamefont {Englund}},\ }\href@noop {} {\
  (\bibinfo {year} {2025})},\ \bibinfo {note} {arXiv:2505.08777},\ \Eprint
  {https://arxiv.org/abs/arXiv:2505.08777} {arXiv:2505.08777} \BibitemShut
  {NoStop}%
\bibitem [{\citenamefont {Hsu}\ \emph {et~al.}(2022)\citenamefont {Hsu},
  \citenamefont {Zhu}, \citenamefont {Thiele}, \citenamefont {Brown},
  \citenamefont {Papp}, \citenamefont {Agrawal},\ and\ \citenamefont
  {Regal}}]{Hsu2022Tweezer}%
  \BibitemOpen
  \bibfield  {author} {\bibinfo {author} {\bibfnamefont {T.-W.}\ \bibnamefont
  {Hsu}}, \bibinfo {author} {\bibfnamefont {W.}~\bibnamefont {Zhu}}, \bibinfo
  {author} {\bibfnamefont {T.}~\bibnamefont {Thiele}}, \bibinfo {author}
  {\bibfnamefont {M.~O.}\ \bibnamefont {Brown}}, \bibinfo {author}
  {\bibfnamefont {S.~B.}\ \bibnamefont {Papp}}, \bibinfo {author}
  {\bibfnamefont {A.}~\bibnamefont {Agrawal}},\ and\ \bibinfo {author}
  {\bibfnamefont {C.~A.}\ \bibnamefont {Regal}},\ }\href
  {https://doi.org/10.1103/PRXQuantum.3.030316} {\bibfield  {journal} {\bibinfo
   {journal} {PRX Quantum}\ }\textbf {\bibinfo {volume} {3}},\ \bibinfo {pages}
  {030316} (\bibinfo {year} {2022})}\BibitemShut {NoStop}%
\bibitem [{\citenamefont {Wilson}\ \emph {et~al.}(2021)\citenamefont {Wilson},
  \citenamefont {Guttridge}, \citenamefont {Segal},\ and\ \citenamefont
  {Cornish}}]{Wilson2021Polarizabilities}%
  \BibitemOpen
  \bibfield  {author} {\bibinfo {author} {\bibfnamefont {K.~E.}\ \bibnamefont
  {Wilson}}, \bibinfo {author} {\bibfnamefont {A.}~\bibnamefont {Guttridge}},
  \bibinfo {author} {\bibfnamefont {J.}~\bibnamefont {Segal}},\ and\ \bibinfo
  {author} {\bibfnamefont {S.~L.}\ \bibnamefont {Cornish}},\ }\href
  {https://doi.org/10.1103/PhysRevA.103.033306} {\bibfield  {journal} {\bibinfo
   {journal} {\pra}\ }\textbf {\bibinfo {volume} {103}},\ \bibinfo {pages}
  {033306} (\bibinfo {year} {2021})}\BibitemShut {NoStop}%
\bibitem [{\citenamefont {Kiruga}\ \emph {et~al.}(2026)\citenamefont {Kiruga},
  \citenamefont {Cheung}, \citenamefont {Filin}, \citenamefont {Barakhshan},
  \citenamefont {Bhosale}, \citenamefont {Badhan}, \citenamefont {Arora},
  \citenamefont {Eigenmann},\ and\ \citenamefont
  {Safronova}}]{Portal2025Polarizabilities}%
  \BibitemOpen
  \bibfield  {author} {\bibinfo {author} {\bibfnamefont {A.}~\bibnamefont
  {Kiruga}}, \bibinfo {author} {\bibfnamefont {C.}~\bibnamefont {Cheung}},
  \bibinfo {author} {\bibfnamefont {D.}~\bibnamefont {Filin}}, \bibinfo
  {author} {\bibfnamefont {P.}~\bibnamefont {Barakhshan}}, \bibinfo {author}
  {\bibfnamefont {A.}~\bibnamefont {Bhosale}}, \bibinfo {author} {\bibfnamefont
  {V.}~\bibnamefont {Badhan}}, \bibinfo {author} {\bibfnamefont
  {B.}~\bibnamefont {Arora}}, \bibinfo {author} {\bibfnamefont
  {R.}~\bibnamefont {Eigenmann}},\ and\ \bibinfo {author} {\bibfnamefont
  {M.~S.}\ \bibnamefont {Safronova}},\ }\href
  {https://doi.org/10.1016/j.cpc.2025.109951} {\bibfield  {journal} {\bibinfo
  {journal} {Comput. Phys. Commun.}\ }\textbf {\bibinfo {volume} {319}},\
  \bibinfo {pages} {109951} (\bibinfo {year} {2026})}\BibitemShut {NoStop}%
\bibitem [{\citenamefont {Dzuba}\ and\ \citenamefont
  {Derevianko}(2010)}]{Dzuba2010Polarizabilities}%
  \BibitemOpen
  \bibfield  {author} {\bibinfo {author} {\bibfnamefont {V.~A.}\ \bibnamefont
  {Dzuba}}\ and\ \bibinfo {author} {\bibfnamefont {A.}~\bibnamefont
  {Derevianko}},\ }\href {https://doi.org/10.1088/0953-4075/43/7/074011}
  {\bibfield  {journal} {\bibinfo  {journal} {J. Phys. B: At. Mol. Opt. Phys.}\
  }\textbf {\bibinfo {volume} {43}},\ \bibinfo {pages} {074011} (\bibinfo
  {year} {2010})}\BibitemShut {NoStop}%
\bibitem [{\citenamefont {Comparat}\ \emph {et~al.}(2006)\citenamefont
  {Comparat}, \citenamefont {Fioretti}, \citenamefont {Stern}, \citenamefont
  {Dimova}, \citenamefont {Tolra},\ and\ \citenamefont
  {Pillet}}]{comparat2006}%
  \BibitemOpen
  \bibfield  {author} {\bibinfo {author} {\bibfnamefont {D.}~\bibnamefont
  {Comparat}}, \bibinfo {author} {\bibfnamefont {A.}~\bibnamefont {Fioretti}},
  \bibinfo {author} {\bibfnamefont {G.}~\bibnamefont {Stern}}, \bibinfo
  {author} {\bibfnamefont {E.}~\bibnamefont {Dimova}}, \bibinfo {author}
  {\bibfnamefont {B.~L.}\ \bibnamefont {Tolra}},\ and\ \bibinfo {author}
  {\bibfnamefont {P.}~\bibnamefont {Pillet}},\ }\href
  {https://doi.org/10.1103/PhysRevA.73.043410} {\bibfield  {journal} {\bibinfo
  {journal} {\pra}\ }\textbf {\bibinfo {volume} {73}},\ \bibinfo {pages}
  {043410} (\bibinfo {year} {2006})}\BibitemShut {NoStop}%
\bibitem [{\citenamefont {Kitagawa}\ \emph {et~al.}(2008)\citenamefont
  {Kitagawa}, \citenamefont {Enomoto}, \citenamefont {Kasa}, \citenamefont
  {Takahashi}, \citenamefont {Ciury{\l}o}, \citenamefont {Naidon},\ and\
  \citenamefont {Julienne}}]{Kitagawa2008}%
  \BibitemOpen
  \bibfield  {author} {\bibinfo {author} {\bibfnamefont {M.}~\bibnamefont
  {Kitagawa}}, \bibinfo {author} {\bibfnamefont {K.}~\bibnamefont {Enomoto}},
  \bibinfo {author} {\bibfnamefont {K.}~\bibnamefont {Kasa}}, \bibinfo {author}
  {\bibfnamefont {Y.}~\bibnamefont {Takahashi}}, \bibinfo {author}
  {\bibfnamefont {R.}~\bibnamefont {Ciury{\l}o}}, \bibinfo {author}
  {\bibfnamefont {P.}~\bibnamefont {Naidon}},\ and\ \bibinfo {author}
  {\bibfnamefont {P.~S.}\ \bibnamefont {Julienne}},\ }\href
  {https://doi.org/10.1103/PhysRevA.77.012719} {\bibfield  {journal} {\bibinfo
  {journal} {\pra}\ }\textbf {\bibinfo {volume} {77}},\ \bibinfo {pages}
  {012719} (\bibinfo {year} {2008})}\BibitemShut {NoStop}%
\bibitem [{\citenamefont {Yamazaki}\ \emph {et~al.}(2013)\citenamefont
  {Yamazaki}, \citenamefont {Taie}, \citenamefont {Sugawa}, \citenamefont
  {Enomoto},\ and\ \citenamefont {Takahashi}}]{yamazaki2013}%
  \BibitemOpen
  \bibfield  {author} {\bibinfo {author} {\bibfnamefont {R.}~\bibnamefont
  {Yamazaki}}, \bibinfo {author} {\bibfnamefont {S.}~\bibnamefont {Taie}},
  \bibinfo {author} {\bibfnamefont {S.}~\bibnamefont {Sugawa}}, \bibinfo
  {author} {\bibfnamefont {K.}~\bibnamefont {Enomoto}},\ and\ \bibinfo {author}
  {\bibfnamefont {Y.}~\bibnamefont {Takahashi}},\ }\href
  {https://doi.org/10.1103/PhysRevA.87.010704} {\bibfield  {journal} {\bibinfo
  {journal} {Phys. Rev. A}\ }\textbf {\bibinfo {volume} {87}},\ \bibinfo
  {pages} {010704} (\bibinfo {year} {2013})}\BibitemShut {NoStop}%
\bibitem [{\citenamefont {Evered}\ \emph {et~al.}(2026)\citenamefont {Evered},
  \citenamefont {Xu}, \citenamefont {Li}, \citenamefont {Geim}, \citenamefont
  {Bonilla~Ataides}, \citenamefont {Kalinowski}, \citenamefont {Bluvstein},
  \citenamefont {Maskara}, \citenamefont {Kokail}, \citenamefont {Greiner},
  \citenamefont {Vuleti{\'c}},\ and\ \citenamefont {Lukin}}]{HFGates2026}%
  \BibitemOpen
  \bibfield  {author} {\bibinfo {author} {\bibfnamefont {S.~J.}\ \bibnamefont
  {Evered}}, \bibinfo {author} {\bibfnamefont {M.}~\bibnamefont {Xu}}, \bibinfo
  {author} {\bibfnamefont {S.~H.}\ \bibnamefont {Li}}, \bibinfo {author}
  {\bibfnamefont {A.~A.}\ \bibnamefont {Geim}}, \bibinfo {author}
  {\bibfnamefont {J.~P.}\ \bibnamefont {Bonilla~Ataides}}, \bibinfo {author}
  {\bibfnamefont {M.}~\bibnamefont {Kalinowski}}, \bibinfo {author}
  {\bibfnamefont {D.}~\bibnamefont {Bluvstein}}, \bibinfo {author}
  {\bibfnamefont {N.}~\bibnamefont {Maskara}}, \bibinfo {author} {\bibfnamefont
  {C.}~\bibnamefont {Kokail}}, \bibinfo {author} {\bibfnamefont
  {M.}~\bibnamefont {Greiner}}, \bibinfo {author} {\bibfnamefont
  {V.}~\bibnamefont {Vuleti{\'c}}},\ and\ \bibinfo {author} {\bibfnamefont
  {M.~D.}\ \bibnamefont {Lukin}},\ }\href
  {https://doi.org/10.1126/science.aei1312} {\bibfield  {journal} {\bibinfo
  {journal} {Science}\ }\textbf {\bibinfo {volume} {394}},\ \bibinfo {pages}
  {197} (\bibinfo {year} {2026})}\BibitemShut {NoStop}%
\bibitem [{\citenamefont {Muniz}\ \emph
  {et~al.}(2025{\natexlab{b}})\citenamefont {Muniz}, \citenamefont {Stone},
  \citenamefont {Stack}, \citenamefont {Jaffe}, \citenamefont {Kindem},
  \citenamefont {Wadleigh}, \citenamefont {Zalys-Geller}, \citenamefont
  {Zhang}, \citenamefont {Chen}, \citenamefont {Norcia}, \citenamefont
  {Epstein}, \citenamefont {Halperin}, \citenamefont {Hummel}, \citenamefont
  {Wilkason}, \citenamefont {Li}, \citenamefont {Barnes}, \citenamefont
  {Battaglino}, \citenamefont {Bohdanowicz}, \citenamefont {Booth},
  \citenamefont {Brown}, \citenamefont {Brown}, \citenamefont {Cairncross},
  \citenamefont {Cassella}, \citenamefont {Coxe}, \citenamefont {Crow},
  \citenamefont {Feldkamp}, \citenamefont {Griger}, \citenamefont {Heinz},
  \citenamefont {Jones}, \citenamefont {Kim}, \citenamefont {King},
  \citenamefont {Kotru}, \citenamefont {Lauigan}, \citenamefont {Marjanovic},
  \citenamefont {Megidish}, \citenamefont {Meredith}, \citenamefont {McDonald},
  \citenamefont {Morshead}, \citenamefont {Narayanaswami}, \citenamefont
  {Nishiguchi}, \citenamefont {Paule}, \citenamefont {Pawlak}, \citenamefont
  {Pudenz}, \citenamefont {{Rodr{\'i}guez P{\'e}rez}}, \citenamefont {Ryou},
  \citenamefont {Simon}, \citenamefont {Smull}, \citenamefont {Urbanek},
  \citenamefont {{van de Veerdonk}}, \citenamefont {Vendeiro}, \citenamefont
  {Wu}, \citenamefont {Xie},\ and\ \citenamefont {Bloom}}]{Muniz2025YbGates}%
  \BibitemOpen
  \bibfield  {author} {\bibinfo {author} {\bibfnamefont {J.~A.}\ \bibnamefont
  {Muniz}}, \bibinfo {author} {\bibfnamefont {M.}~\bibnamefont {Stone}},
  \bibinfo {author} {\bibfnamefont {D.~T.}\ \bibnamefont {Stack}}, \bibinfo
  {author} {\bibfnamefont {M.}~\bibnamefont {Jaffe}}, \bibinfo {author}
  {\bibfnamefont {J.~M.}\ \bibnamefont {Kindem}}, \bibinfo {author}
  {\bibfnamefont {L.}~\bibnamefont {Wadleigh}}, \bibinfo {author}
  {\bibfnamefont {E.}~\bibnamefont {Zalys-Geller}}, \bibinfo {author}
  {\bibfnamefont {X.}~\bibnamefont {Zhang}}, \bibinfo {author} {\bibfnamefont
  {C.-A.}\ \bibnamefont {Chen}}, \bibinfo {author} {\bibfnamefont {M.~A.}\
  \bibnamefont {Norcia}}, \bibinfo {author} {\bibfnamefont {J.}~\bibnamefont
  {Epstein}}, \bibinfo {author} {\bibfnamefont {E.}~\bibnamefont {Halperin}},
  \bibinfo {author} {\bibfnamefont {F.}~\bibnamefont {Hummel}}, \bibinfo
  {author} {\bibfnamefont {T.}~\bibnamefont {Wilkason}}, \bibinfo {author}
  {\bibfnamefont {M.}~\bibnamefont {Li}}, \bibinfo {author} {\bibfnamefont
  {K.}~\bibnamefont {Barnes}}, \bibinfo {author} {\bibfnamefont
  {P.}~\bibnamefont {Battaglino}}, \bibinfo {author} {\bibfnamefont {T.~C.}\
  \bibnamefont {Bohdanowicz}}, \bibinfo {author} {\bibfnamefont
  {G.}~\bibnamefont {Booth}}, \bibinfo {author} {\bibfnamefont
  {A.}~\bibnamefont {Brown}}, \bibinfo {author} {\bibfnamefont {M.~O.}\
  \bibnamefont {Brown}}, \bibinfo {author} {\bibfnamefont {W.~B.}\ \bibnamefont
  {Cairncross}}, \bibinfo {author} {\bibfnamefont {K.}~\bibnamefont
  {Cassella}}, \bibinfo {author} {\bibfnamefont {R.}~\bibnamefont {Coxe}},
  \bibinfo {author} {\bibfnamefont {D.}~\bibnamefont {Crow}}, \bibinfo {author}
  {\bibfnamefont {M.}~\bibnamefont {Feldkamp}}, \bibinfo {author}
  {\bibfnamefont {C.}~\bibnamefont {Griger}}, \bibinfo {author} {\bibfnamefont
  {A.}~\bibnamefont {Heinz}}, \bibinfo {author} {\bibfnamefont {A.~M.~W.}\
  \bibnamefont {Jones}}, \bibinfo {author} {\bibfnamefont {H.}~\bibnamefont
  {Kim}}, \bibinfo {author} {\bibfnamefont {J.}~\bibnamefont {King}}, \bibinfo
  {author} {\bibfnamefont {K.}~\bibnamefont {Kotru}}, \bibinfo {author}
  {\bibfnamefont {J.}~\bibnamefont {Lauigan}}, \bibinfo {author} {\bibfnamefont
  {J.}~\bibnamefont {Marjanovic}}, \bibinfo {author} {\bibfnamefont
  {E.}~\bibnamefont {Megidish}}, \bibinfo {author} {\bibfnamefont
  {M.}~\bibnamefont {Meredith}}, \bibinfo {author} {\bibfnamefont
  {M.}~\bibnamefont {McDonald}}, \bibinfo {author} {\bibfnamefont
  {R.}~\bibnamefont {Morshead}}, \bibinfo {author} {\bibfnamefont
  {S.}~\bibnamefont {Narayanaswami}}, \bibinfo {author} {\bibfnamefont
  {C.}~\bibnamefont {Nishiguchi}}, \bibinfo {author} {\bibfnamefont
  {T.}~\bibnamefont {Paule}}, \bibinfo {author} {\bibfnamefont {K.~A.}\
  \bibnamefont {Pawlak}}, \bibinfo {author} {\bibfnamefont {K.~L.}\
  \bibnamefont {Pudenz}}, \bibinfo {author} {\bibfnamefont {D.}~\bibnamefont
  {{Rodr{\'i}guez P{\'e}rez}}}, \bibinfo {author} {\bibfnamefont
  {A.}~\bibnamefont {Ryou}}, \bibinfo {author} {\bibfnamefont {J.}~\bibnamefont
  {Simon}}, \bibinfo {author} {\bibfnamefont {A.}~\bibnamefont {Smull}},
  \bibinfo {author} {\bibfnamefont {M.}~\bibnamefont {Urbanek}}, \bibinfo
  {author} {\bibfnamefont {R.~J.~M.}\ \bibnamefont {{van de Veerdonk}}},
  \bibinfo {author} {\bibfnamefont {Z.}~\bibnamefont {Vendeiro}}, \bibinfo
  {author} {\bibfnamefont {T.-Y.}\ \bibnamefont {Wu}}, \bibinfo {author}
  {\bibfnamefont {X.}~\bibnamefont {Xie}},\ and\ \bibinfo {author}
  {\bibfnamefont {B.~J.}\ \bibnamefont {Bloom}},\ }\href
  {https://doi.org/10.1103/PRXQuantum.6.020334} {\bibfield  {journal} {\bibinfo
   {journal} {PRX Quantum}\ }\textbf {\bibinfo {volume} {6}},\ \bibinfo {pages}
  {020334} (\bibinfo {year} {2025}{\natexlab{b}})}\BibitemShut {NoStop}%
\bibitem [{\citenamefont {{Google Quantum AI and
  Collaborators}}(2025)}]{GoogleBelowThreshold2025}%
  \BibitemOpen
  \bibfield  {author} {\bibinfo {author} {\bibnamefont {{Google Quantum AI and
  Collaborators}}},\ }\href {https://doi.org/10.1038/s41586-024-08449-y}
  {\bibfield  {journal} {\bibinfo  {journal} {Nature}\ }\textbf {\bibinfo
  {volume} {638}},\ \bibinfo {pages} {920} (\bibinfo {year} {2025})},\ \bibinfo
  {note} {arXiv:2408.13687},\ \Eprint {https://arxiv.org/abs/2408.13687}
  {arXiv:2408.13687} \BibitemShut {NoStop}%
\end{thebibliography}%
\let\addcontentsline\oldaddcontentsline

\clearpage

\clearpage
\onecolumngrid
\begin{center}
    \Large\bfseries Supplemental Materials
\end{center}

\vspace{1cm}

\twocolumngrid
\appendix

\section*{Vacuum System}
\label{app:vacuum}

The vacuum system consists of a custom titanium 3D MOT chamber (Limit Vacuum Technology) connected to a nano-textured octagonal glass cell (Precision Glassblowing, TelAztec RAR.M). The distance between the center of the 3D MOT chamber and the center of the glass cell is approximately 378 mm. The Rb 2D+ MOT source (Infleqtion) and the Yb oven, Zeeman slower, and 2D MOT source (AOSense) are attached to the 3D MOT chamber with a separation of 22 degrees and both atomic beams intersect at the center of the chamber. Differential pumping between the 2D MOT sources and the 3D MOT chamber is provided by the apertures of the respective sources. The vacuum assembly is mounted to the experiment table so that the transport axis between the 3D MOT chamber and glass cell is aligned with gravity. The pressure in the chamber remains below the detection threshold of the two ion pumps (SAES NEXTorr D500-Starcell). A set of homemade electrodes (not used in this work), consisting of gold and titanium-plated alumina rods are mounted with custom titanium fixtures and attached to a close-coupling flange between the 3D MOT chamber and the glass cell.

\begin{figure}[htbp]
    \centering
    \includegraphics[width=\columnwidth]{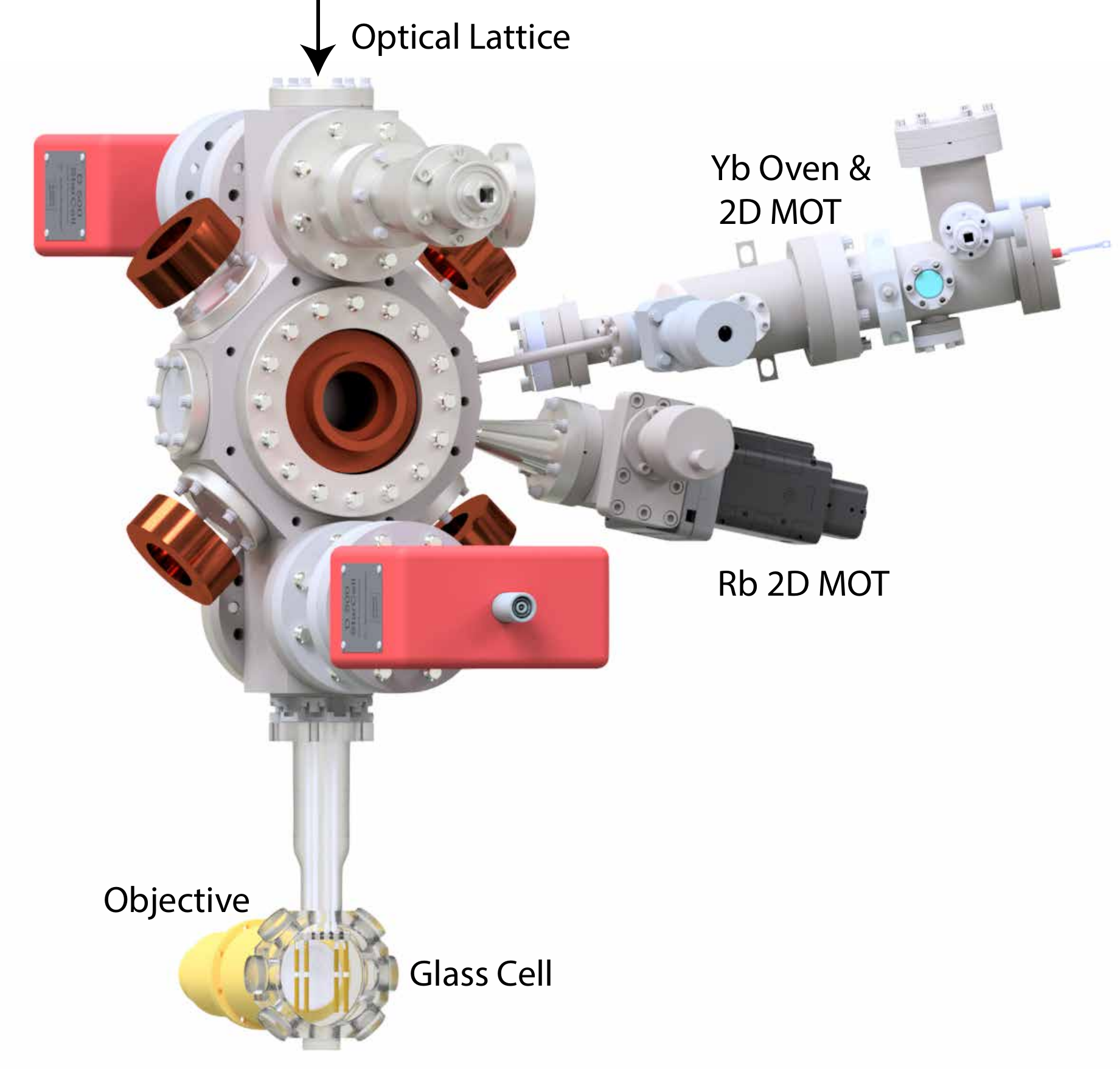}
    \caption{Model of the experiment apparatus. We omit the imaging-objective that sits opposite the tweezer-objective depicted.}
    \label{fig:S1}
\end{figure}

\section*{Dual-species 3D MOT and Lattice Loading}
\label{app:mot}

\begin{figure}[htbp]
    \centering
    \includegraphics[width=\columnwidth]{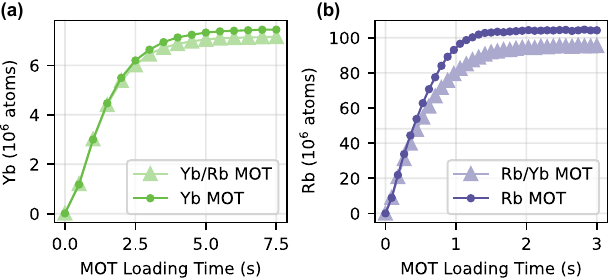}
    \caption{3D MOT loading curves for (a) Yb and (b) Rb. Circles show each species loaded alone; triangles show both species loaded simultaneously in the dual-species MOT. Atom numbers are estimated from fluorescence images acquired in the MOT chamber.}
    \label{fig:mot-loading}
\end{figure}

Both Rb and Yb (bichromatic) MOTs are formed at a common field gradient of 9.8~G/cm. Using the parameters in Table \ref{tab:sm_mot_params} we load approximately $5\times 10^6$ Yb atoms per second and $2\times 10^8$ Rb atoms per second. We note that the Rb and Yb 3D MOTs are not well overlapped spatially and that neither 3D MOT is overlapped with the lattice. We therefore find that the presence of either MOT has little effect on the other (Figure \ref{fig:mot-loading}), and that lattice movement also has an undetectable impact on 3D MOT loading.

\begin{figure}[htbp]
    \centering
    \includegraphics[width=\columnwidth]{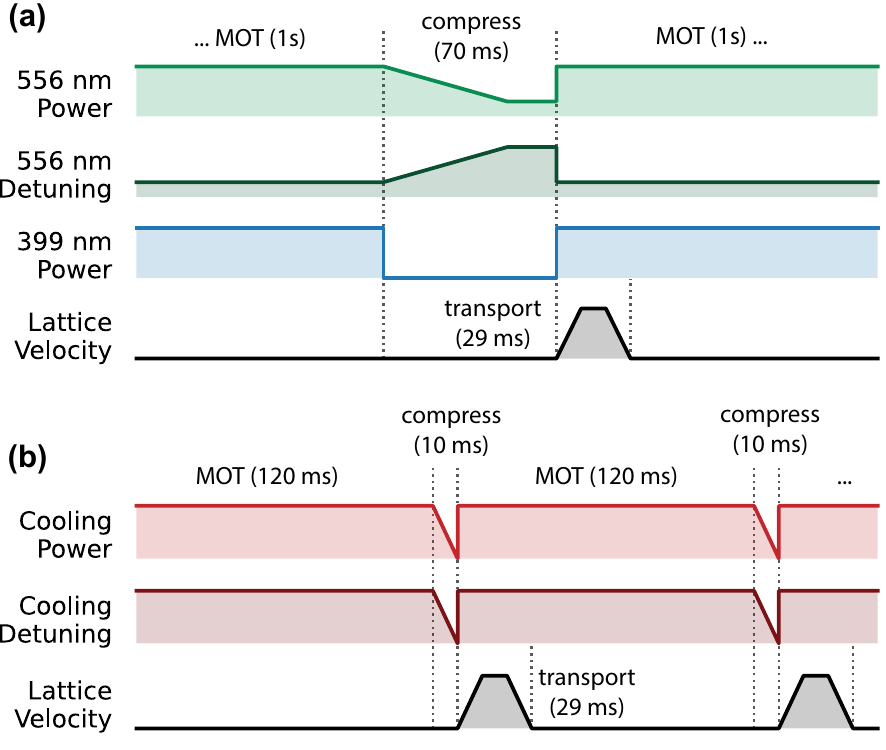}
    \caption{Sequence for (a) Yb and (b) Rb MOT compression. The Rb MOT beams are simply ramped over 10~ms. For Yb, we extinguish the blue MOT beams and ramp the green MOT beams over 50~ms. After this ramp, we hold the green MOT beams at this final condition for 20 ms before turning off the green light completely. The magnetic field gradient and lattice beams remain on throughout the entire sequence.}
    \label{fig:compression-seq}
\end{figure}

To load atoms into the lattice, we sequentially compress each MOT by ramping the detuning and intensity following the parameters listed in Table \ref{tab:sm_mot_params} (Fig. \ref{fig:compression-seq}). Compression shifts the position of each atomic cloud, and the Yb and Rb compressed MOTs both overlap with the lattice. Because of the spatial separation of the 3D MOTs and lattice/compressed-MOT, compression and transport of one species does not affect the 3D MOT of the other species, which can continue to load in the background. Furthermore, the magnetic-field gradient remains constant during compression, lattice transport, and all subsequent operations. 

We estimate the temperature of atoms in the compressed MOT and in the lattice using time-of-flight thermometry. The compressed MOT clouds have temperatures of about 11.2(1)~$\mu$K for Yb and 68(2)~$\mu$K for Rb. We measure the temperature of the atoms loaded in the lattice 75~ms after the end of each MOT compression, so that atoms not captured in the lattice may fall away, and find 8.0(1)~$\mu$K for Yb and 29.0(5)~$\mu$K for Rb. These temperatures differ from those of the compressed clouds because the finite lattice depth truncates the thermal distribution, possibly followed by rethermalization and evaporation in the lattice. After 1~s of Yb MOT formation, we record approximately $4.7\times 10^6$ Yb atoms in the compressed MOT and load approximately $1.2\times 10^6$ Yb atoms into the lattice. After 125~ms of Rb MOT formation, we record approximately $1.75\times 10^7$ Rb atoms in the compressed MOT and load greater than $1.3\times 10^6$ Rb atoms into the lattice.

\begin{table}[t]
\caption{Laser parameters during MOT loading and at the end of compression.
A dash indicates that the beam is off.}
\label{tab:sm_mot_params}
\begin{ruledtabular}
\setlength{\tabcolsep}{4pt}
\begin{tabular}{lccccc}
\noalign{\vskip 4pt}
& Units
& \shortstack{Rb\\Cooling}
& \shortstack{Rb\\Repump}
& \shortstack{Yb\\556\,nm}
& \shortstack{Yb\\399\,nm} \\
\noalign{\vskip 4pt}
\hline
\noalign{\vskip 4pt}
Diameter & mm & 10 & 10 & 5 & 10 \\
\noalign{\vskip 4pt}
\hline
\noalign{\vskip 4pt}
\multicolumn{6}{c}{\textbf{MOT loading}} \\
\noalign{\vskip 4pt}
\hline
\noalign{\vskip 4pt}
Power    & mW              & 32.6   & 11.0 & 38.0    & 35.0 \\
Detuning & $\Delta/\Gamma$ & $-2.8$ & 0    & $-22.5$ & $-0.92$ \\
\noalign{\vskip 4pt}
\hline
\noalign{\vskip 4pt}
\multicolumn{6}{c}{\textbf{MOT compression}} \\
\noalign{\vskip 4pt}
\hline
\noalign{\vskip 4pt}
Power    & mW              & 3.3    & 0 & 0.14   & -- \\
Detuning & $\Delta/\Gamma$ & $-7.2$ & 0 & $+0.7$ & -- \\
\noalign{\vskip 4pt}
\end{tabular}
\end{ruledtabular}
\end{table}

\section*{Optical Transport Lattice}
\label{app:lattice}

\begin{figure}[htbp]
    \centering
    \includegraphics[width=0.4\textwidth]{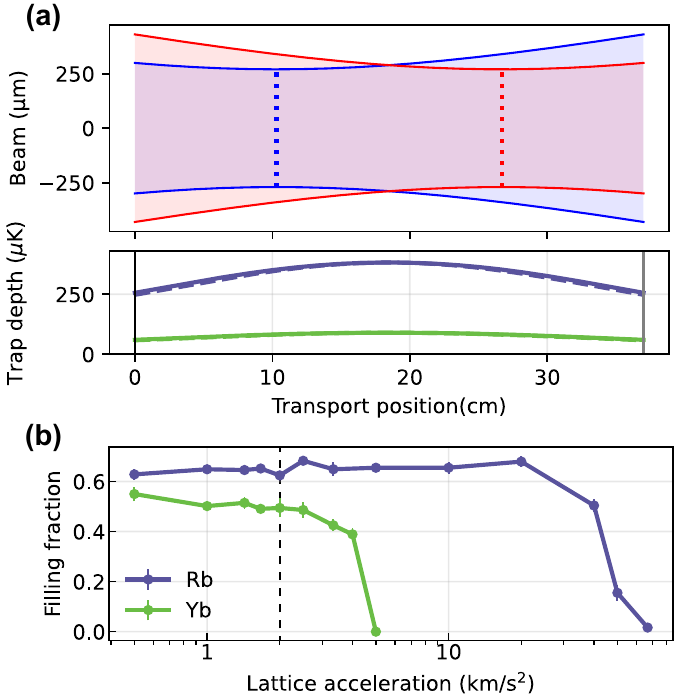}
    \caption{(a) Plot of the $1/e^2$ extent of each lattice beam along the transport range. For each position, we also plot the expected trap depth for Yb (green) and Rb (purple) along the axial (solid) and radial (dashed) directions. (b) Filling fraction in the species-selective tweezers after parity projection as a function of the acceleration during lattice transport. Both species are accelerated to a final transport speed of 10~m/s after loading the Rb (Yb) MOT for 200~ms (1.5~s).}
    \label{fig:S3-lattice}
\end{figure}

\textbf{Optical lattice.} The transport lattice is formed by two counter-propagating 1064~nm beams, each with a waist of 270~$\mu$m. Their foci are separated by approximately 16.4~cm to minimize variation in lattice depth along the transport region \cite{matthies2024} (Fig.~\ref{fig:S3-lattice}). A 1064~nm laser diode (RIO ORION) seeds a 200~mW fiber amplifier (Precilasers), whose output is split into two arms. Two consecutive double-pass AOMs produce a frequency offset $\Delta f$ in one arm, generating a moving lattice with velocity $v=\lambda\Delta f/2$. Each arm then seeds a separate 100~W fiber amplifier (Precilasers), followed by a quartz AOM (Thorlabs M16080) for intensity control. After passing through the vacuum chamber, each beam is separated from its forward path by an isolation stage comprising a high-power polarizing beam splitter (Thorlabs UFPBS103) and a Faraday isolator (PAVOS ULTRA, 4~mm aperture), and directed to a water-cooled beam dump. 
We orient the lattice vertically, so that its strong axial confinement, rather than the weak radial confinement, supports the atoms against gravity.
With both amplifiers at full power, we measure approximately 82~W per beam at the atoms. From these parameters, we estimate minimum lattice depths along the transport region of 58~$\mu$K for Yb and 248~$\mu$K for Rb, about 7 and 9 times the thermal energy of the atoms in the lattice. The corresponding axial (radial) harmonic trap frequencies are 71~kHz (51~Hz) for Yb and 205~kHz (148~Hz) for Rb. We also measure the atom lifetime at several positions along the transport path, obtaining approximately 210~ms for Yb and 65~ms for Rb.

\medskip
\textbf{Transport.} After loading atoms into the lattice, we linearly ramp the frequency offset $\Delta f$ over 10~ms, accelerating the lattice toward the glass cell at 2~km/$\mathrm{s}^2$ to a final speed of 20~m/s. We then traverse 18~cm at constant speed over 9~ms before applying the frequency ramp in reverse to decelerate the lattice at the glass cell. The lattice travels 10~cm during each ramp, giving a total transport distance of 38~cm and a transport time of 29~ms. Acceleration tilts the lattice potential and reduces its effective trap depth. Because Yb is heavier than Rb and experiences a shallower lattice potential, it is more susceptible to acceleration-induced loss. Currently we must use the same frequency ramp profile for both Yb and Rb, due to technical constraints. Therefore, even though we transport Yb and Rb separately, our choice of acceleration is limited by Yb (Fig.~\ref{fig:S3-lattice}b). To measure the round-trip transport efficiency, we move atoms from the 3D MOT chamber to the glass cell and then reverse the transport sequence to return them to the MOT chamber. Using the speed and acceleration given above, we measure raw round-trip efficiencies of 39\% (23\%) for Yb (Rb). After correcting for loss due to lattice lifetimes, the efficiencies are 44\% (49\%), respectively.

\section*{Optical Tweezers and Imaging System}
\label{app:optics}

\textbf{Microscope Objectives.} Two identical custom microscope objectives (Special Optics) face each other across the main windows of the glass cell. Each has a numerical aperture of 0.65, an effective focal length of 9.68~mm, and a 12.6~mm diameter back aperture. The bare objectives provide diffraction-limited performance over an 800~$\mu$m field of view at all tweezer and imaging wavelengths. The tweezer-objective projects all three optical tweezer arrays, while the imaging-objective collects atom fluorescence.

\begin{figure*}[htbp]
    \centering
    \includegraphics[width=\textwidth]
    {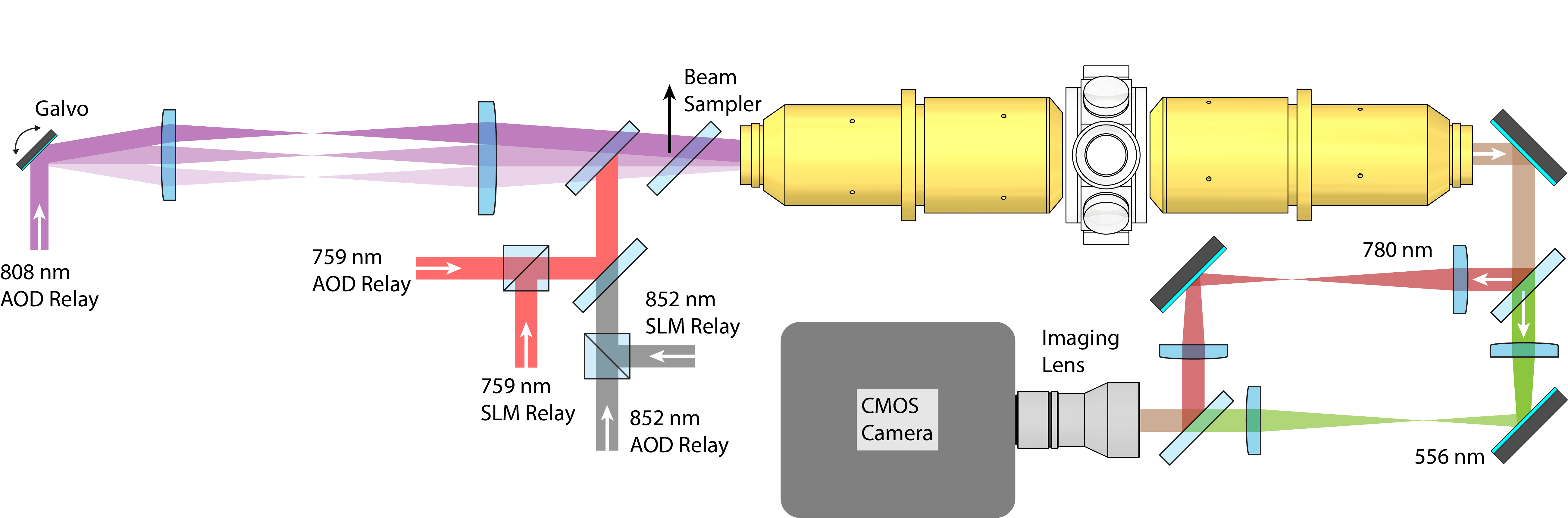}
    \caption{Tweezer and imaging optics (simplified, not to scale). Left: the 808-nm extraction array, generated by AODs, is reflected by the galvo and relayed onto the back focal plane of the tweezer objective. The 759- and 852-nm SLM arrays join the 808-nm path on dichroic mirrors; the AOD paths at these wavelengths are not used in this work. A beam sampler in front of the objective images all tweezer arrays to monitor relative alignment and tweezer homogeneity. Right: the imaging objective collects the fluorescence, which is split into 556-nm (Yb) and 780-nm (Rb) arms, recombined, and imaged onto a CMOS camera by a camera lens.}
    \label{fig:sm-optics}
\end{figure*}

\medskip
\textbf{Tweezer generation.} Figure~\ref{fig:sm-optics} shows the tweezer and imaging paths. The 808-nm extraction array is generated by two crossed AODs (AA Opto-Electronic DTSX-400) from a 2.5-W tapered amplifier (Toptica Eagleyard miniTA) seeded by a laser diode (IPS I0808S50135B). The species-selective arrays are generated by SLMs (Hamamatsu X15223-02) from a Ti:sapphire laser at 759~nm (Matisse CR pumped by a 25-W Millennia eV, up to 8~W) and an 852-nm fiber-amplifier system based on sum-frequency generation from 1544 and 1901~nm (Precilasers, up to 10~W). In the 808-nm path, a 4$f$ telescope images the AODs onto a galvanometer mirror (Scanlab dynAXIS 421), and a second one images both onto the back focal plane of the tweezer objective. A mechanical rotation of the galvo by 82.6~mrad translates the extraction array by 660~$\mu$m, from the lattice at one edge of the field of view to the species-selective arrays at the other. We homogenize the 808-nm tweezer intensities by adjusting the amplitudes of the AOD tones, with feedback from images taken through a beam sampler in front of the objective, and the SLM arrays with a weighted Gerchberg--Saxton algorithm (slmsuite~\cite{christen2025}). An arbitrary waveform generator (Spectrum Instrumentation M4i.6631-x8) switches between precompiled 808-nm patterns for Yb and Rb.

\medskip

\textbf{Imaging system.} For atom imaging, we first use a dichroic to split the Yb (556~nm) and Rb (780~nm) fluorescence immediately at the output of the imaging objective. In each imaging arm, we separately 4-f relay the Fourier plane of the imaging objective so that we can apply individual spectral and spatial filtering for each species. The final relay lens of the Yb imaging path is placed on a translation stage to adjust the relative focus between the two species. Finally, the Yb and Rb fluorescence is recombined on a dichroic and imaged using a camera lens (Thorlabs MVL75M23) mounted directly on a CMOS camera (Hamamatsu C15550-20UP). We employ further dichroic mirrors and spectral filters to remove tweezer light collected by the imaging objective.

\medskip

\textbf{Tweezer depths.} We estimate the species-selective SLM tweezer trap depths from differential light-shift measurements. For Yb in 759~nm tweezers, we measure the differential light shift of the $^1S_0,\,m_F=-1/2 \rightarrow {}^3P_1,\,m_F'=-3/2$ transition by scanning atoms loss from a $\sigma^-$-polarized blowout beam at several SLM tweezer intensities~\cite{Huie2023}. For Rb in 852~nm tweezers, we use a similar blowout method at zero magnetic field on the $5S_{1/2},\,F=2 \rightarrow 5P_{3/2},\,F'=3$ transition~\cite{Hsu2022Tweezer}. 

\begin{table}[h!]
\caption{Tweezer parameters. We measure the Yb (759~nm) and Rb (852~nm) trap depths as described above. At each wavelength, we estimate the trap depth of the other species by scaling the measured depth by the ratio of the other species' polarizability to that of the measured species. For the 808~nm tweezers, we calculate both trap depths using a nominal waist of 0.757~$\mu$m.}

\label{tab:sm_polarizabilities}
\begin{ruledtabular}
\begin{tabular}{c c c c}
Wavelength & Species & Trap Depth & Polarizability (a.u.) \\
\hline
808~nm & Yb & 432 $\mu$K & $\approx$180 \cite{Wilson2021Polarizabilities} \\
808~nm & Rb & 3.77 mK & 6289 \cite{Portal2025Polarizabilities} \\
759~nm & Yb & 558(20)~$\mu$K & 186 \cite{Dzuba2010Polarizabilities} \\
759~nm & Rb & -14~mK & -4656 \cite{Portal2025Polarizabilities} \\
852~nm & Rb & 930(65)~$\mu$K & 2080\cite{Portal2025Polarizabilities} \\
852~nm & Yb & 80~$\mu$K & $\approx$180 \cite{Wilson2021Polarizabilities} \\
\end{tabular}
\end{ruledtabular}
\end{table}

\section*{Loading 808~nm Tweezers from the Lattice}
\label{app:tweezer_load}

Without cooling light, we overlap the 808~nm extraction tweezers with the lattice for 0.5~ms to load Rb into a $7\times21$ array and for 3~ms to load Yb into a $6\times6$ array. We consider two mechanisms for loading tweezers in the dark~\cite{chiu2025continuous}. In stochastic loading, a tweezer captures atoms already within its volume when it is switched on, provided their total energy lies below the escape threshold. The mean number of atoms captured per tweezer is therefore proportional to the lattice density and the tweezer volume. In collisional loading, two untrapped atoms enter the same tweezer and exchange energy in a collision, allowing one or both of the atoms to become trapped, as in the loading of dimple traps from a reservoir~\cite{comparat2006}. The two mechanisms can be distinguished by how the loading yield depends on the overlap time. Stochastic loading occurs when the tweezers are switched on, whereas collisional loading can continue for as long as the tweezers overlap with the lattice cloud.

For Rb, the yield does not increase with overlap time (Fig.~\ref{fig:reloading}b). Stochastic loading is therefore sufficient to explain the observed yield, and we find no evidence of collisional loading.
For Yb, the yield increases with overlap time up to about 10~ms (Fig.~\ref{fig:reloading}c), which stochastic loading alone cannot explain. To assess whether collisions could account for this increase, we estimate the probability of a collision within a tweezer of volume $V$ during an overlap time $\delta t$. For a lattice density $n$, this probability scales as~\cite{chiu2025continuous}
\begin{equation}
    P_\mathrm{col} \propto n^2 \sigma v_\mathrm{rel} V \delta t,
\end{equation}
where $\sigma = 4\pi a^2$ is the $s$-wave scattering cross section and $v_\mathrm{rel} = 4\sqrt{k_\mathrm{B}T/(\pi m)}$ is the mean relative speed of the Yb atoms at temperature $T$. From absorption imaging on the Yb singlet transition, we estimate a lattice density of $n = 2\times10^{10}~\mathrm{cm}^{-3}$. Using this density, a lattice temperature of $8~\mu\mathrm{K}$, and a scattering length of $a = -0.15~\mathrm{nm}$~\cite{Kitagawa2008}, we estimate a collision probability of approximately $10^{-8}$ per tweezer during 1~ms of overlap.

However, as Yb atoms fall into the 808~nm tweezer potential ($U/k_\mathrm{B} = 432~\mu\mathrm{K}$), their density and characteristic relative speed at the tweezer center exceed the corresponding lattice values by factors of $2\sqrt{U/(\pi k_\mathrm{B}T)} \approx 8$ and $\sqrt{U/(k_\mathrm{B}T)} \approx 7$, respectively. Even if we apply these peak values throughout the tweezer, the estimated $s$-wave collision probability remains below $10^{-5}$ per tweezer during 1~ms of overlap, too small to account for the observed loading.

Higher partial waves may also contribute to Yb collisions inside the tweezer. Using the ground-state Yb--Yb van der Waals coefficient of $C_6 = 1932$~a.u.~\cite{Kitagawa2008, yamazaki2013}, we estimate $p$- and $d$-wave scattering to have centrifugal barrier heights of $45~\mu\mathrm{K}$ and $234~\mu\mathrm{K}$, respectively. Atoms falling into the tweezer can reach relative collision energies above both barriers. Therefore, a more detailed analysis of the Yb scattering dynamics is needed to determine whether collisions can explain the observed increase in yield with overlap time.

\section*{Yb Imaging and Single-Qubit Control at 18.7 G}
\label{app:yb_imaging}

\textbf{Fluorescence imaging and cooling.} We image Yb on the narrow-line $^1S_0$--$^3P_1$ transition with a single beam oriented at an angle $\theta = 45^\circ$ in the transverse plane and $\varphi = 50^\circ$ to the tweezer axis (Fig.~\ref{fig:imaging}a). The imaging beam has $\pi$ and $\sigma^\pm$ polarization components and contains two tones that address transitions to the excited $|m_F'|=1/2$ sublevels. Their detunings are $\Delta_1=-5.1~\Gamma$ and $\Delta_2=-4~\Gamma$ (Fig.~\ref{fig:imaging}b). We estimate an intensity of approximately $40I_\mathrm{sat}$ in each of the $\pi$ and $\sigma^\pm$ components. We empirically tune the polarization of the 759~nm SLM tweezer light to reduce the differential light shifts between the ground state and the excited $|m_F'|=1/2$ sublevels below the natural linewidth of the imaging transition~\cite{Lis2023}. 

For each tweezer, we average the counts over a $5\times5$-pixel region of interest and classify the site as occupied if the average exceeds the threshold in Fig.~\ref{fig:imaging}d. We fit the imaging histogram to two Gaussians and define the discrimination fidelity as $\mathcal{F}=1-(\epsilon_0+\epsilon_1)/2$, where $\epsilon_0$ and $\epsilon_1$ are the fractions of the fitted empty- and occupied-site distributions, respectively, that fall on the wrong side of the threshold. For a 20~ms image, we obtain $\mathcal{F}=99.86\pm0.03\%$. To measure imaging survival, we acquire multiple images and determine the probability that a site occupied in the first image remains occupied in the final image. Without correcting for vacuum-limited loss between images, we find a survival probability of $99.45\pm0.01\%$.

\begin{figure}[htbp]
    \centering
    \includegraphics[width=\columnwidth]
    {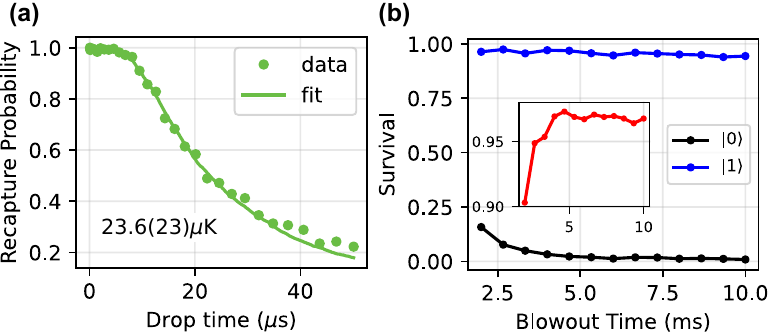}
    \caption{(a) Survival probability of a Yb drop-recapture measurement in 759~nm SLM tweezers. A temperature estimate of 23.6(23)~$\mu$K is obtained by fitting with Monte Carlo simulations. (b) Survival probability after a blowout pulse for atoms initialized in $\ket{0}$ (black) or $\ket{1}$ (blue), denoted $S_0$ and $S_1$, respectively. Inset: initialization and readout fidelity, defined as $\bigl[(1-S_0)+S_1\bigr]/2$ (red).}
    \label{fig:S6}
\end{figure}

Following 20~ms of light-assisted collisions induced by the cooling light at the same imaging parameters above, we use the drop-and-recapture method to estimate a temperature of 23.6(23)~$\mu$K in 759-nm tweezers (Fig.\ref{fig:S6}a).

\medskip

\textbf{Single-qubit control and spin-selective readout.}
We define $\ket{0}\equiv\ket{^1S_0,m_F=-1/2}$ and $\ket{1}\equiv\ket{^1S_0,m_F=1/2}$. To prepare $\ket{0}$, we optically pump for 3~ms using a $\sigma^-$-polarized beam that propagates horizontally along the bias field and is resonant with the $\ket{1}\rightarrow\ket{^3P_1,m_F'=-1/2}$ transition. For spin-selective readout, we tune the same beam to the $\ket{0}\rightarrow\ket{^3P_1,m_F'=-3/2}$ transition and use it to blow out atoms in $\ket{0}$ before imaging the surviving atoms. During the blowout pulse, we reduce the depth of the 759~nm SLM tweezers by a factor of 6, then restore deeper tweezers for fluorescence imaging. We use an intensity of approximately 5~$I_\mathrm{sat}$ for both optical pumping and blowout. We drive coherent rotations of the nuclear-spin qubit with an RF magnetic field resonant with the 14.06(1)~kHz qubit splitting. The field is generated by a shim coil that is also used to null the magnetic field near the glass cell. A home-built high-power bias tee combines the output of an audio amplifier (Parasound 2125 V2) with that of a DC power supply, allowing us to drive RF rotations while maintaining the coil's DC shim current. At the amplifier's maximum gain, we achieve a Rabi frequency of $\Omega=2\pi\,\times$~835(1)~Hz. To characterize initialization and readout, we prepare atoms in $\ket{0}$ or $\ket{1}$ and apply a 7~ms spin-selective blowout pulse (Fig.\ref{fig:S6}b). The measured survival probabilities are 1.8\% and 96.0\%, respectively, corresponding to an average initialization and readout fidelity of 97.1(3)\%.

For the Ramsey coherence measurement presented in Fig. \ref{fig:coherence}c, adjacent $\pi$ pulses in the XY8 dynamical-decoupling sequence are separated by free-evolution intervals of 6.25~ms. The free-evolution time $\tau$ is the sum of these intervals and excludes the 604-$\mu$s long $\pi$ pulses, which lengthen each sequence by about 10\%. 

\section*{Rb Cooling and Imaging at 18.7 G}
\label{app:rb_imaging}

\begin{figure}[htbp]
    \centering
    \includegraphics[width=\columnwidth]
    {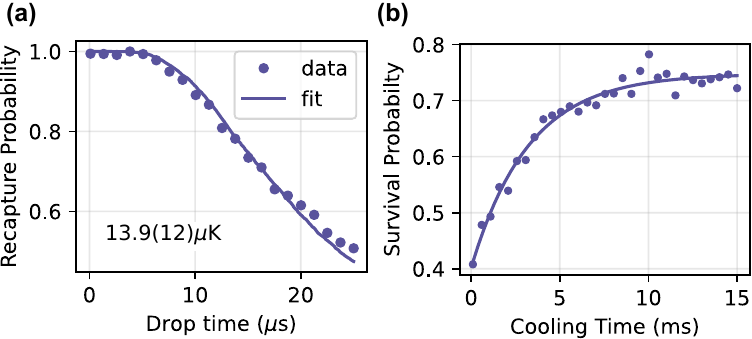}
    \caption{(a) Survival probability of a Rb drop-recapture measurement in 852~nm SLM tweezers. A temperature estimate of 13.9(12)~$\mu$K is obtained by fitting Monte Carlo simulations. (b) Survival probability after EIT cooling at a fixed release time of 13~$\mu$s, as a function of the cooling pulse duration. The atoms start at a temperature of 80~$\mu$K. Higher survival probability indicates a lower temperature.}
    \label{fig:rb_cool}
\end{figure}

\textbf{EIT cooling.} We use a common set of EIT parameters for Rb parity projection, cooling, and imaging \cite{Chow2024EIT}. The coupling beam propagates along the bias field with $\sigma^-$ polarization, while a weaker probe beam enters at a compound angle of $\theta=45^\circ$ in the transverse plane and $\varphi=50^\circ$ relative to the tweezer axis, giving it components that drive $\pi$ and $\sigma^\pm$ transitions (Fig.~\ref{fig:imaging}a). The beams differ in frequency by 26~MHz, twice the splitting between adjacent $F=2$ ground-state Zeeman sublevels at our 18.7~G bias field. We therefore attribute the cooling to a $\Lambda$ system driven by the $\sigma^-$ coupling beam and the $\sigma^+$ component of the probe beam. Both beams are blue-detuned from their respective $F=2\rightarrow F'=2$ transitions on the D2 line by $\Delta_c=\Delta_p=2\pi\times102.1~\mathrm{MHz}$ (Fig. \ref{fig:imaging}c). We measure a coupling-beam intensity of approximately $3.5I_\mathrm{sat}$ and estimate an upper bound of $1.4I_\mathrm{sat}$ for the probe-beam intensity projected onto the $\sigma^+$ transition. We report only an upper bound because the probe-beam polarization is not precisely known and its geometry makes the intensity on the atoms difficult to determine. Two repump beams, co- and counter-propagating with the coupling beam, drive the $F=1\rightarrow F'=2$ transitions to return population from the $F=1$ ground-state manifold. Starting from an initial temperature of 80~$\mu$K, EIT cooling saturates in approximately 15~ms (Fig.\ref{fig:rb_cool}b). After a 20~ms cooling pulse and subsequently ramping down the tweezer depth by a factor of three to $\approx 6.5$~MHz over 30~ms, we perform drop-recapture thermometry and estimate the temperature of the atoms to be 13.9(12)~$\mu$K (Fig.\ref{fig:rb_cool}a). Using the same EIT cooling conditions, we can drive light-assisted collisions which reduce tweezers to at most one atom within 10~ms.

\medskip
\textbf{Fluorescence imaging.} We perform fluorescence imaging using the same beam parameters as for EIT cooling. We average camera counts over a $5\times5$-pixel region of interest and classify a site as occupied when the average exceeds the threshold in Fig.~\ref{fig:imaging}e. Using the definitions introduced above for Yb, we obtain an imaging fidelity of $\mathcal{F}=99.82\pm0.03\%$ and a survival probability of $99.97\pm0.01$\% with a 20~ms imaging pulse.

\begin{table}[h]
\caption{Parameters of the interleaved schedule (Fig.~\ref{fig:reloading}a).}
\label{tab:sm_schedule}

\begingroup
\small
\setlength{\fboxsep}{2pt}
\setlength{\parskip}{0pt}

\newcommand{\schedrow}[5]{%
  \noindent
  \colorbox{#1}{%
    \makebox[\dimexpr\columnwidth-2\fboxsep\relax][l]{%
      \parbox[c]{0.40\columnwidth}{\raggedright\strut #2\strut}%
      \hfill
      \parbox[c]{0.15\columnwidth}{\centering #3}%
      \hfill
      \parbox[c]{0.22\columnwidth}{\centering #4}%
      \hfill
      \parbox[c]{0.18\columnwidth}{\centering #5}%
    }%
  }%
  \par\nointerlineskip
}

\hrule
\schedrow{white}
  {\textbf{Parameter}}{\textbf{Symbol}}{\textbf{Rb}}{\textbf{Yb}}
\hrule

\schedrow{gray!12}
  {MOT loading}
  {$t_\mathrm{MOT}$}{120~ms}{1.1~s}

\schedrow{white}
  {Compression and\\lattice loading}
  {$t_\mathrm{C}$}{10~ms}{70~ms}

\schedrow{gray!12}
  {Transport}
  {$\Delta T$}{29~ms}{29~ms}

\schedrow{white}
  {Overlap, galvo move,\\transfer, return (ms)}
  {--}{0.5, 5, 1.5, 1}{3, 5, 2, 1}

\schedrow{gray!12}
  {Extraction cycle}
  {$t_\mathrm{ext}$}{8~ms}{11~ms}

\schedrow{white}
  {Extractions per cloud}
  {$K$}{13}{7}

\schedrow{gray!12}
  {Clouds per\\repeating unit}
  {--}{$M=8$}{1}

\schedrow{white}
  {LAC duration}
  {--}{10~ms}{20~ms}

\schedrow{gray!12}
  {Extraction sites}
  {--}{$7\times21$}{$6\times6$}

\schedrow{white}
  {Cum. yield per cloud}
  {--}{3.0}{1.6}

\hrule
\endgroup
\end{table}

\section{Reloading sequence and replacement rates}
\label{app:rates}

In this section, we describe how we choose the durations and numbers of extractions of the interleaved schedule, derive the resulting delivery rates of both species, and compare them with the replacement rates estimated for an example application, a surface code with mid-circuit readout of the ancillas. Table~\ref{tab:sm_schedule} lists the parameters of the schedule (Fig.~\ref{fig:reloading}a).

\begin{figure}[h]
\centering
\includegraphics[width=0.7\columnwidth]{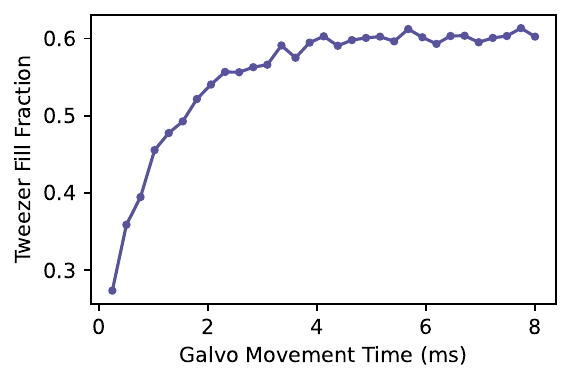}
\caption{Single-atom filling fraction of the 852-nm array after one Rb extraction, as a function of the duration of the galvo move out.} 
\label{fig:sm_galvo}
\end{figure}

\medskip
\noindent \textbf{Galvo move.}
Figure~\ref{fig:sm_galvo} shows the filling fraction of the 852-nm array after one Rb extraction cycle as a function of the duration of the galvo move. To make the measurement sensitive to losses during the move, we load the 808-nm tweezers with overlap time with the lattice turned down to 0.01~ms and the MOT loading time to 100~ms, so that each tweezer holds closer to one atom and light-assisted collisions in the species-selective array do not mask the losses. We also transfer the atoms into the 852-nm array adiabatically, in 15~ms, so that the transfer adds no loss. The filling fraction saturates for moves longer than about 4~ms, and we use 5~ms for both species.

\begin{figure}[t]
\centering
\includegraphics[width=0.9\columnwidth]{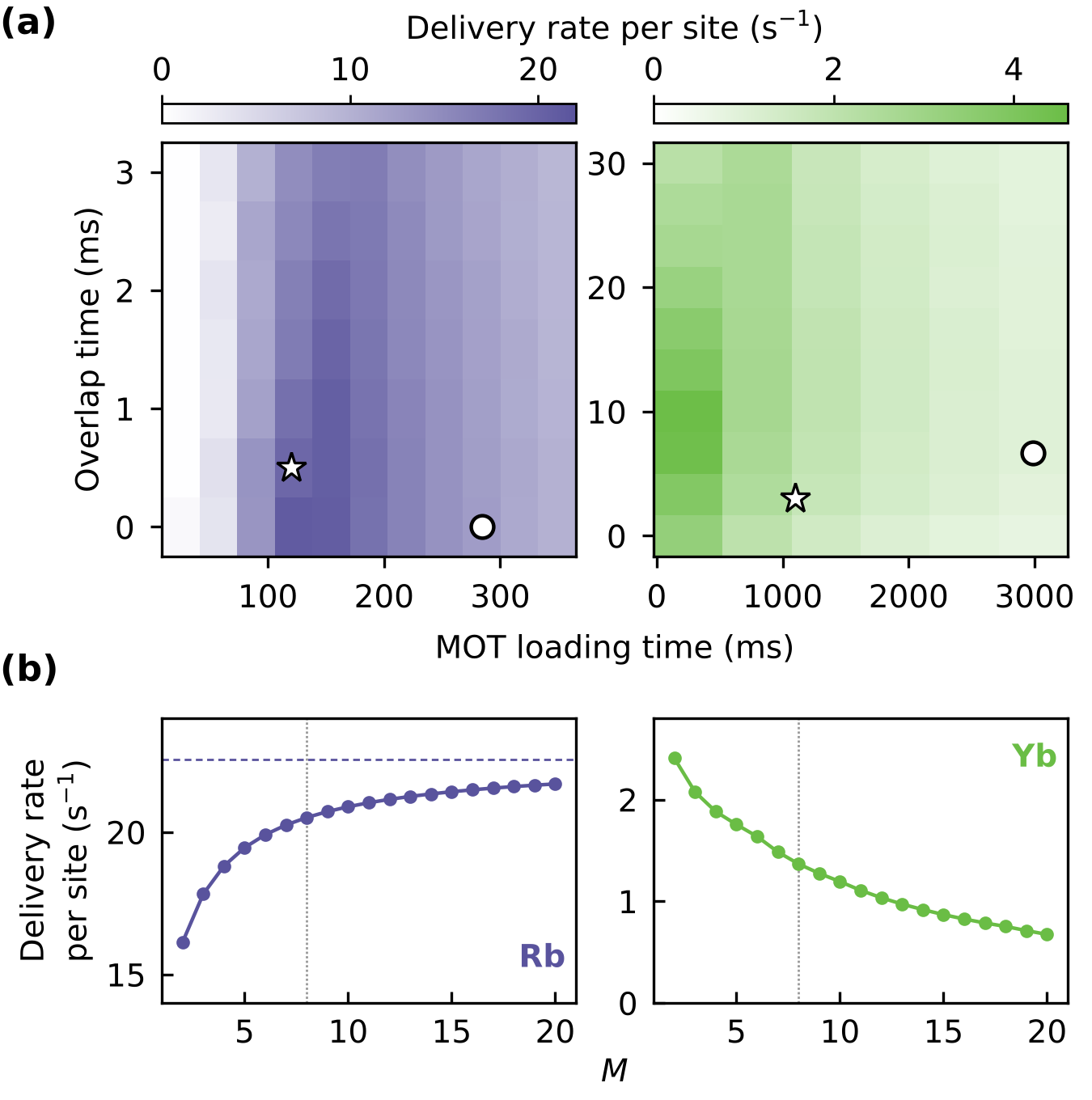}
\caption{(a)~Rb (left) and Yb (right) delivery rates estimated from Fig.~\ref{fig:reloading}b,c, for clouds of one species delivered back to back with 15 extractions each, as a function of the MOT loading time and the overlap time. Stars: schedule of Table~\ref{tab:sm_schedule}. Circles: maximum cumulative yield per cloud. (b)~Rb and Yb delivery rates of the interleaved schedule as a function of $M$, from Eqs.~(\ref{eq:sm_unit}) and (\ref{eq:sm_supply}). Dashed line: Rb delivery rate without Yb insertions. Dotted lines: $M = 8$.}
\label{fig:sm_supply}
\end{figure}

\medskip
\noindent \textbf{Rb extractions.}
For each point of Fig.~\ref{fig:reloading}b, we estimate the Rb delivery rate by dividing the cumulative yield per cloud by the time between successive clouds,
\begin{equation}
P_\mathrm{Rb} = \max\left(t_\mathrm{MOT}^{\mathrm{Rb}} + t_\mathrm{C}^{\mathrm{Rb}},\; \Delta T + K_{\mathrm{Rb}} t_\mathrm{ext}^{\mathrm{Rb}}\right).
\label{eq:sm_period}
\end{equation}
Here, $t_\mathrm{MOT} + t_\mathrm{C}$ is the time to load and compress the next MOT, which starts loading when the previous cloud leaves the MOT chamber, and $\Delta T + K t_\mathrm{ext}$ is the time to transport the previous cloud and perform $K$ extractions from it. The next cloud departs only once both are complete, since moving the lattice also displaces the cloud in the glass cell. We use $K = 15$, as in Fig.~\ref{fig:reloading}b, and $t_\mathrm{ext} = t_\mathrm{ov} + 7.5$~ms (Table~\ref{tab:sm_schedule}) for an overlap time $t_\mathrm{ov}$. Figure~\ref{fig:sm_supply}a shows the result. The delivery rate peaks at a shorter MOT loading time than the cumulative yield, because longer MOT loading lengthens $P_\mathrm{Rb}$ more than it raises the yield. Near the peak, the delivery depends only weakly on the overlap time up to 0.5~ms. In the interleaved schedule, we use $K_\mathrm{Rb}=13$, for which the two terms in Eq.~\ref{eq:sm_period} are nearly equal, 130 and 133~ms, so that a Rb cloud arrives every 133~ms.

\medskip
\noindent \textbf{Yb extractions.}
Figure~\ref{fig:sm_supply}a shows the Yb delivery rate estimated in the same way from Fig.~\ref{fig:reloading}c, with the Yb parameters of Table~\ref{tab:sm_schedule} and $t_\mathrm{ext} = t_\mathrm{ov} + 8$~ms. Delivered on its own, Yb would reach its highest delivery rate at the shortest MOT loading times we measured and at overlap times near 10~ms. In the interleaved schedule, however, a shorter Yb MOT loading time requires more frequent Yb insertions, and a longer overlap lengthens each insertion by $K_\mathrm{Yb}$ times the added overlap. Both interrupt the Rb supply, so we use a longer MOT loading time and a shorter overlap. For the same reason, we limit each Yb insertion to $K_\mathrm{Yb} = 7$ extractions, so that it pauses the Rb delivery for only about 0.1~s.
Transporting the Yb cloud together with a Rb cloud would save one transport per repeating unit, but the species extracted second would wait 104~ms (Yb) or 77~ms (Rb) in the lattice and lose about 40\% (Yb) or 70\% (Rb) of its atoms.

\medskip
\noindent \textbf{Delivery rates.}
Each Yb insertion interrupts the Rb delivery for $\Delta T + K_\mathrm{Yb} t_\mathrm{ext}^\mathrm{Yb}$. A repeating unit of $M$ Rb clouds and one Yb cloud therefore lasts
\begin{equation}
T = M P_\mathrm{Rb} + \Delta T + K_\mathrm{Yb}\, t_\mathrm{ext}^\mathrm{Yb},
\label{eq:sm_unit}
\end{equation}
the Yb MOT loads for $T - t_\mathrm{C}^\mathrm{Yb}$, and the delivery rate of each species is
\begin{equation}
\phi_\mathrm{Rb} = \frac{M Y_\mathrm{Rb}}{T}, \qquad \phi_\mathrm{Yb} = \frac{Y_\mathrm{Yb}}{T},
\label{eq:sm_supply}
\end{equation}
where $Y_\mathrm{Rb}$ and $Y_\mathrm{Yb}$ are the cumulative yields per cloud (all calculated per extraction site).
Figure~\ref{fig:sm_supply}b shows both delivery rates as a function of $M$. We take the yields per cloud at $M = 8$ from Fig.~\ref{fig:reloading}f, keep $Y_\mathrm{Rb}$ fixed, and, because $M$ sets the Yb MOT loading time, scale $Y_\mathrm{Yb}$ with the dependence on the MOT loading time in Fig.~\ref{fig:reloading}c (15 extractions, overlap time of 3~ms). As $M$ grows, the Rb delivery rate approaches its value without Yb insertions (dashed line), whereas the Yb delivery rate decreases, because the Yb yield grows more slowly than $T$. With $M = 8$, the Rb delivery rate is within 10\% of this limit. Between $M = 2$ and 20, the ratio of the two delivery rates varies from about 7 to 30.

\medskip
\noindent \textbf{Estimates for replacement rates.}
We estimate how often atoms must be replaced in the primary and auxiliary registers of a dual-species processor, and compare the result with our delivery rates. As an example, we consider quantum error correction in a surface code with mid-circuit readout of the ancillas~\cite{Bluvstein2024LogicalProcessor,Bluvstein2025}.

During an error-correction round, atoms are lost mainly in entangling gates, through decay from the Rydberg state, in moves, and in readout. Losses from background collisions and parametric heating are more than an order of magnitude smaller, and we neglect them. In a dual-species architecture, entangling gates between data qubits are mediated by the ancillas~\cite{SaffmanRbCsDualSpeciesGates,Wang2026DualSpeciesStabilizerReadout}, so that both undergo about the same number $n_\mathrm{g}$ of entangling gates per round. For a loss $\ell$ per gate and rounds of duration $t_\mathrm{r}$, data qubits must be replaced at a rate $r_\mathrm{d} = n_\mathrm{g}\ell/t_\mathrm{r}$. We assume that only the ancillas move to change the connectivity between layers of gates, while the data qubits, which hold the information over many rounds, stay in place. The ancillas then differ from the data qubits in two ways: they move, with a loss $\ell_\mathrm{mv}$ per move, and they are measured at the end of each round, after which an ancilla must be replaced with a probability $L_\mathrm{m}$. With one move per gate, and to first order in the losses per gate and per move, they must be replaced at a rate $r_\mathrm{a}$ given by
\begin{equation}
\frac{r_\mathrm{a}}{r_\mathrm{d}} = \left(1 - L_\mathrm{m}\right)\left(1 + \frac{\ell_\mathrm{mv}}{\ell}\right) + \frac{L_\mathrm{m}}{n_\mathrm{g}\ell}.
\label{eq:sm_fractions}
\end{equation}

In a surface-code round with one syndrome extraction and 0--3 logical gates, each qubit undergoes $n_\mathrm{g} = 4$--10 entangling gates, four for the syndrome extraction and two for each logical gate, and the round lasts $t_\mathrm{r} = 3$--6~ms, increasing with $n_\mathrm{g}$. These durations are comparable to the 4.45-ms rounds and 0.66~ms per transversal CNOT of Ref.~\cite{Bluvstein2025} and exclude the ancilla readout, which we assume runs in parallel with the gates of the next round. Demonstrated losses are about 0.06\% per atom and gate (0.054\% for Rb~\cite{HFGates2026} and 0.12\% per atom pair for Yb~\cite{Muniz2025YbGates}) and below 0.03\% per move~\cite{HFGates2026}, and we assume that interspecies gates~\cite{Anand2024,SaffmanRbCsDualSpeciesGates,Wang2026DualSpeciesStabilizerReadout} will match the losses of single-species gates. Data qubits are then replaced about once per second, and moves raise the ancilla rate by at most half of the data-qubit rate. The ratio between the two roles is therefore set by $L_\mathrm{m}$ relative to the gate loss per round, $n_\mathrm{g}\ell = 0.24$--0.6\%, and $L_\mathrm{m}$ depends strongly on the readout scheme, ranging from below 1\% to 1. Table~\ref{tab:sm_replacement} summarizes the estimated rates.

At one extreme, a loss-resolving readout keeps the ancillas and distinguishes $|0\rangle$, $|1\rangle$, and loss~\cite{Bluvstein2025}, so that $L_\mathrm{m}$ is only the readout loss. Ancillas are then replaced only a few times more often than data qubits. At the other extreme, a destructive readout requires a fresh ancilla after every round, $L_\mathrm{m} = 1$, and ancillas are replaced a few hundred times more often than data qubits.

An intermediate case is state-selective blowout, which pushes ancillas in one qubit state out of the trap~\cite{Bluvstein2024LogicalProcessor,SaffmanRbCsDualSpeciesGates}. Unlike loss-resolving readout, it needs no additional potential to separate the two states, and it is faster. If each ancilla is flipped before readout according to the previous outcome of its stabilizer, which requires real-time feed-forward~\cite{Bluvstein2024LogicalProcessor}, the removed state signals a detection event (an error). An ancilla is then lost only at a detection event or through the readout loss, which we take to be the same as for loss-resolving readout. For detection probabilities of 5--10\% (current surface-code experiments report about 9\% per stabilizer and round~\cite{GoogleBelowThreshold2025,Bluvstein2025}), ancillas are replaced at 10--40~s$^{-1}$, 10--50 times more often than data qubits.

\begin{table}[t]
\caption{Replacement rate per qubit $r$, its ratio to the data-qubit rate, and number of qubits that one extraction site sustains at the present delivery rates $\phi$ of 20.5 Rb and 1.4 Yb atoms per site per second, for the surface-code example. All rows assume rounds of 3--6~ms with 4--10 entangling gates per qubit (more gates in longer rounds), a loss of 0.06\% per atom and gate~\cite{HFGates2026,Muniz2025YbGates}, and one ancilla move per gate with a loss below 0.03\%~\cite{HFGates2026}. $L_\mathrm{m}$ from Refs.~\cite{Bluvstein2025,HFGates2026} (loss-resolving) and \cite{GoogleBelowThreshold2025,Bluvstein2025} (blowout).}
\label{tab:sm_replacement}
\setlength{\tabcolsep}{3pt}
\begin{ruledtabular}
\begin{tabular}{l c c c c}
 & $L_\mathrm{m}$ & $r$ (s$^{-1}$) & $r_\mathrm{a}/r_\mathrm{d}$ & $\phi/r$ \\
\hline
Yb data qubits & -- & 0.8--1.0 & -- & 1.4--1.7 \\
\multicolumn{5}{l}{Rb ancillas} \\
\quad loss-resolving & 0.24--0.69\% & 1.4--3.5 & 1.4--4.4 & 6--15 \\
\quad blowout & 5.2--10.6\% & 10--37 & 10--46 & 0.6--2.1 \\
\quad destructive & 100\% & 170--330 & 170--420 & 0.06--0.12 \\
\end{tabular}
\end{ruledtabular}
\end{table}

\medskip
\noindent \textbf{Comparison with the delivery rates.}
For continuous operation, we consider each species-selective array divided into a science array, which holds the qubits in use, and a reservoir, which collects the atoms delivered by the extraction array and from which lost qubits are replaced. The extraction array, the science array, and the reservoir can be sized independently. On average, a science array of $N_\mathrm{s}$ qubits, each replaced at a rate $r$, is replenished fast enough for uninterrupted operation if $N_\mathrm{s} r \le N_\mathrm{ext}\phi$, where $N_\mathrm{ext}$ is the number of extraction sites. The last column of Table~\ref{tab:sm_replacement} gives the largest ratio $N_\mathrm{s}/N_\mathrm{ext} = \phi/r$, that is, the number of qubits that one extraction site sustains. With blowout readout, for example, one extraction site sustains about one Rb ancilla and 1--2 Yb data qubits, so that science arrays with as many qubits of each species as extraction sites are matched by the present delivery rates. With loss-resolving readout, one site would sustain several ancillas, whereas destructive readout would require about ten extraction sites per ancilla.

\begin{figure}[!htbp]
\centering
\includegraphics[width=0.9\columnwidth]{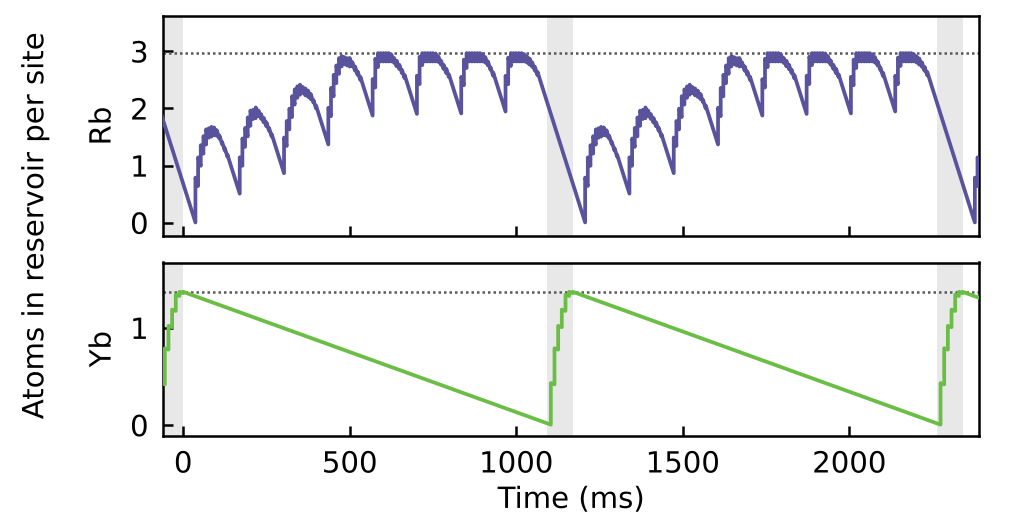}
\caption{Number of atoms per extraction site in the Rb and Yb reservoirs, for the deliveries of Fig.~\ref{fig:reloading}f and a science array with one qubit per extraction site, replaced at 90\% of the delivery rate. Dotted lines: smallest capacity for which the reservoir never empties. Gray bands: Yb extraction windows, as in Fig.~\ref{fig:reloading}f.}
\label{fig:sm_reservoir}
\end{figure}

This condition holds on average only. The atoms arrive in bursts (Fig.~\ref{fig:reloading}f), and the reservoir must hold enough atoms to bridge the pauses between them. We simulate the number of atoms in the reservoir for these deliveries and a science array with one qubit per extraction site, replaced at a constant rate $r$, discarding atoms delivered to a full reservoir (Fig.~\ref{fig:sm_reservoir}). We use $r = 18.5$~s$^{-1}$ for Rb, within the blowout range of Table~\ref{tab:sm_replacement}, and $r = 1.2$~s$^{-1}$ for Yb, just above the data-qubit range, both 90\% of the present delivery rates. The reservoir is drawn down mainly during the longest pauses: each Yb insertion for Rb, and the time between Yb insertions for Yb. The smallest reservoir that never empties (dotted lines) holds about 3 Rb and 1.4 Yb atoms per extraction site. For half these replacement rates, the required reservoir is about halved. Separate extraction arrays for the two species, which would remove the pauses in Rb delivery during Yb insertions, would also reduce the required Rb reservoir.

\end{document}